\pdfoutput=1

\documentclass[11pt,fleqn]{article}
\usepackage{xcolor}

\usepackage[english]{babel}
\usepackage[utf8]{inputenc}
\usepackage[T1]{fontenc}
\usepackage{lmodern}
\usepackage{amssymb}
\usepackage{mathtools}
\usepackage[lmargin=1in,rmargin=1in,bottom=1in,top=1in,twoside=False]{geometry}
\usepackage{amsfonts}
\usepackage{amsmath}
\usepackage{amsthm}
\usepackage{mathrsfs}
\usepackage{graphics}
\usepackage{amsfonts,amssymb} 
\usepackage{url}              
\usepackage[pagewise]{lineno}
\usepackage{microtype}
\IfFileExists{nowidow.sty}{\usepackage[defaultlines=4,all]{nowidow}}{%
  \clubpenalties 4 10000 10000 10000 0
  \widowpenalties 4 10000 10000 10000 0
  \displaywidowpenalties 4 10000 10000 10000 0
}
\usepackage{xspace}
\usepackage{pifont}
\usepackage{bm}
\usepackage{tabularx}
\usepackage{afterpage}
\usepackage[hidelinks]{hyperref}
\usepackage{float}
\usepackage{xspace}
\usepackage{subcaption}
\usepackage{graphicx}
\usepackage{booktabs}
\usepackage{longtable}

\definecolor{myPurple}{RGB}{230,230,255}
\definecolor{interesting}{RGB}{140,0,60}
\definecolor{brown}{RGB}{210,180,140}

\renewcommand{\epsilon}{\varepsilon}
\renewcommand{\phi}{\varphi}

\newtheorem{theorem}{Theorem}[section]
\newtheorem{corollary}{Corollary}[section]

\newtheorem{lemma}{Lemma}[section]
\newtheorem{proposition}{Proposition}[section]

\newtheorem{conjecture}{Conjecture}[section]

\newtheorem*{result*}{}
\newtheorem*{remark*}{Remark}

\providecommand{\Aut}{\operatorname{Aut}}
\providecommand{\E}{}
\renewcommand{\E}{\mathbb E}
\providecommand{\Prb}{\mathbb P}
\providecommand{\one}{\mathbf{1}}
\providecommand{\supp}{\operatorname{supp}}
\providecommand{\topic}[1]{\par\smallskip\noindent\textbf{#1}\enspace}
\numberwithin{equation}{section}

\begin{document}

\title{Probing the Symmetries of Strongly Regular Graphs and a Resolution of Two Conjectures of Babai}
\author{Rana Dbouk$^{1,2}$, Joe Germany$^{1,3,*}$, Amer E. Mouawad$^{1,2,*}$ and Sara Najem$^{1,4,*}$ \\ 
\normalsize $^1$Complexity and Network Science Cluster, CAMS, American University of Beirut, Lebanon \\
\normalsize $^2$Department of Computer Science, American University of Beirut, Lebanon \\
\normalsize $^3$Department of Mathematics, American University of Beirut, Lebanon \\
\normalsize $^4$Department of Physics, American University of Beirut, Lebanon \\
\normalsize $^*$jmg15@mail.aub.edu, aa368@aub.edu.lb, sn62@aub.edu.lb}
\date{December 15, 2026}
\maketitle
\begin{abstract}
    We give a proof of two classic structural conjectures about strongly regular graphs, Conjectures 1.1 and 1.2 of Babai's \textit{On the automorphism groups of strongly regular graphs II} \cite{BABAI2015560}. We prove that the automorphism group of every nontrivial, nongraphic (that is, not the triangular graphs, the square lattice, and their complements) strongly regular graph on $n$ vertices admits a base of size $O(\log n)$ and hence at most $2^{O((\log n)^2)}$ automorphisms. We provide an example of a graph family that attains both bounds in order of magnitude.

    We further show that $O(\log n)$-dimensional Weisfeiler--Leman refinement identifies every strongly regular graph, including the exceptional families listed above. This improves the best previously known upper bound of $\widetilde O(n^{9/37})$ on the Weisfeiler--Leman dimension, implicit in the work of Chen, Sun and Teng \cite[Section~VIII]{babai2013faster}, which in turn improved the bound of $O(n^{1/3}\log n)$ implicit in Spielman's work \cite{spielman1996faster}. Here the tilde hides a polylogarithmic factor. As a consequence, we obtain a purely combinatorial deterministic isomorphism test running in time $n^{O(\log n)}$, matching the recent bound of Hajiaghayi and JafariRaviz \cite{hajiaghayi2026deterministic} for general graphs.

    Our approach for nontrivial, nongraphic strongly regular graphs is to distinguish every vertex by its relation to a small set of prescribed vertices. A natural first attempt is to count walks of various lengths to each of these vertices. For a vertex outside the prescribed set, however, these counts reveal only which prescribed vertices are its neighbors. Motivated by the probes of Germany et al. \cite{germany2026hierarchy}, we instead count walks subject to restrictions on their intermediate vertices. The main difficulty is to show that a single set of $O(\log n)$ prescribed vertices suffices, even though the restrictions needed to distinguish different pairs of vertices may vary.

    One might expect that fewer dimensions would suffice to identify strongly regular graphs with few automorphisms. We show that the logarithmic bound is sharp in order of magnitude even for rigid graphs, that is, graphs whose only automorphism is the identity. For every sufficiently large $m$, we construct a family of pairwise nonisomorphic strongly regular graphs on $n = 2^{2m}$ vertices with the same parameters, each having Weisfeiler--Leman dimension $(\frac{1}{4} + o(1)) \log_2 n$. Nevertheless, isomorphism within this family can be decided in polynomial time by solving a system of linear equations over $\mathbb F_2$.

    Finally, we answer in the negative a related question of Babai concerning the number of fixed points of elements of large permutation groups. Specifically, we construct $2$-closed elementary abelian permutation groups of degree $n$ and order $\exp(\Theta(n^{1/4}\log n))$ in which every nonidentity element fixes at most $O(n^{3/4}\log n)$ points, disproving the bound proposed in Problem~7.1 of \cite{BABAI2015560}.
\end{abstract}

\section{Introduction}
\label{sec:introduction}

We start with an age-old question: How much of the apparent symmetry of a graph is genuine?

One may begin collecting information about two vertices of a graph and find that they have the same degree, belong to the same number of triangles, and are the starting points of the same number of closed walks of every length. One may go further and find that even the solutions to the heat and wave equations, with Kronecker delta initial data supported at the respective vertices, agree up to a permutation of the vertices at every instant in time. Yet there may be no automorphism of the graph mapping one vertex to the other. How much structural information must we collect before we can conclude that the two vertices are interchangeable under an automorphism?

Our investigation began with a further study of the vertex signatures of Germany, Al Sayed, Dbouk, Mouawad and Najem \cite{germany2026hierarchy}. In that work, we approached this question through diffusion and wave processes on graphs and their higher-order constructions. A succession of counterexamples, each exposing a limitation of the preceding signature, led us to develop a hierarchy of increasingly expressive vertex signatures.

What can one do when two vertices in different orbits remain indistinguishable under these signatures? Two vertices that behave identically in the original graph may respond quite differently to a perturbation. This observation led us to introduce what we called \emph{probes}. We temporarily modified the graph, for instance by deleting vertices, deleting their neighborhoods, or identifying several vertices, and recomputed the signatures in the resulting graph.

The success of these probes in recovering the vertex-orbit partitions of several families of graphs raised two questions. Can one devise probes guaranteed to distinguish any two vertices in different orbits? How many vertices of the graph must one involve in the probing procedure?

Let $G=(V,E)$ be a graph on $n$ vertices. Suppose that we prescribe $r$ distinct vertices $p_1,\ldots,p_r$ of $G$ and associate with each vertex $u$ a signature $\sigma(u;p_1,\ldots,p_r)$. For the time being, we need not concern ourselves with the particular nature of the probe. We require only that, for every $\varphi\in\operatorname{Aut}(G)$,
\begin{equation}
    \label{eq:probe_equivariance}
    \sigma(u;p_1,\ldots,p_r)=\sigma(\varphi(u);\varphi(p_1),\ldots,\varphi(p_r)).
\end{equation}
In other words, performing the same experiment at the images of the vertices under an automorphism must produce the same outcome.

There is a subtlety here. Suppose that for some choice of the prescribed vertices we find that
\[
    \sigma(u;p_1,\ldots,p_r)\neq\sigma(v;p_1,\ldots,p_r).
\]
Can we conclude that $u$ and $v$ belong to different orbits? Clearly, we cannot. An automorphism mapping $u$ to $v$ need not fix $p_1,\ldots,p_r$. For this reason, in \cite{germany2026hierarchy} we associated with each vertex the multiset of signatures obtained over all admissible choices of the prescribed vertices. An automorphism merely permutes these choices.

There is, however, another way of exploiting \eqref{eq:probe_equivariance}, and it is this observation that led us to the present investigation.

Suppose that we could find \emph{one} choice of $p_1,\ldots,p_r$ for which the signatures
\[
    \sigma(u;p_1,\ldots,p_r),\qquad u\in V,
\]
are pairwise distinct. What would this tell us about the automorphisms of $G$?

Consider an arbitrary automorphism $\varphi$ and suppose that we are given the images of $p_1,\ldots,p_r$ under $\varphi$. By \eqref{eq:probe_equivariance}, the image of each $u\in V$ is the unique vertex $v$ satisfying
\[
    \sigma(u;p_1,\ldots,p_r)=\sigma(v;\varphi(p_1),\ldots,\varphi(p_r)).
\]
Thus, knowing the images of $r$ vertices suffices to determine the images of all the remaining $n-r$ vertices. By trying the possible images of the prescribed vertices and checking whether the resulting correspondences preserve adjacency, we can recover every automorphism of $G$ and hence its vertex-orbit partition.

How small can we make this $r$?

We may use a different probe for each pair of vertices, provided that all probes draw their prescribed vertices from the same set $S=\{p_1,\ldots,p_r\}$. If together they distinguish every pair, any automorphism fixing $S$ pointwise must fix every vertex of $G$.

In the terminology of permutation groups, such a set $S$ is a \emph{base} for $\operatorname{Aut}(G)$, the group of adjacency-preserving permutations of $V$. Equivalently, the \emph{pointwise stabilizer} of $S$,
\[
    \operatorname{Aut}(G)_{(S)}=\{\varphi\in\operatorname{Aut}(G):\varphi(v)=v\text{ for every }v\in S\},
\]
is trivial. Write $b(G)$ for the minimum size of a base. Since an automorphism is determined by its restriction to any base, we have
\begin{equation}
    \label{eq:base_order}
    |\operatorname{Aut}(G)|\leq n^{b(G)}\leq n^{|S|}.
\end{equation}

We have thus arrived, through an investigation of vertex signatures, at a classical problem in algebraic graph theory. How large can the automorphism group of a graph be, and how many vertices must one fix in order to fix the graph pointwise?

For the complete graph the answers are $n!$ and $n-1$, respectively, since any two vertices left unfixed can be interchanged. Our interest lies in a class of graphs for which the distinction between apparent and genuine symmetry is particularly pronounced, namely, \emph{strongly regular graphs}.

\subsection{Strongly regular graphs and two conjectures of Babai}
\label{sec:babai_conjectures}

A graph $G=(V,E)$ on $n$ vertices is said to be \emph{strongly regular} with parameters $(n,k,\lambda,\mu)$ if every vertex has exactly $k$ neighbors, every pair of adjacent vertices has exactly $\lambda$ common neighbors, and every pair of distinct nonadjacent vertices has exactly $\mu$ common neighbors.

To what extent is this uniformity reflected in the symmetries of the graph?

Consider a disjoint union of cliques of equal size. One may permute the vertices within each clique independently, as well as permute the cliques themselves. Following Babai \cite{BABAI2015560}, we call these graphs and their complements \emph{trivial}. A strongly regular graph on at least two vertices is nontrivial precisely when both it and its complement are connected.

Two further families illustrate how large the automorphism group of a nontrivial strongly regular graph can be.

The \emph{triangular graph} $T(m)$ is the graph whose vertices are the two-element subsets of $\{1,\ldots,m\}$, with two distinct vertices adjacent whenever they have a nonempty intersection. Equivalently, $T(m)$ is the line graph of the complete graph $K_m$. It is strongly regular with parameters
\[
    \left(\binom{m}{2},\,2(m-2),\,m-2,\,4\right).
\]
Every permutation of the underlying $m$ elements induces an automorphism of $T(m)$. Moreover, prescribing $r$ vertices of $T(m)$ involves at most $2r$ of these elements. As long as two elements remain unaccounted for, they may be interchanged while fixing all the prescribed vertices. Consequently, for $m\geq 5$,
\[
    |\operatorname{Aut}(T(m))|\geq m!
    \qquad\text{and}\qquad
    b(T(m))\geq \frac{m-1}{2}.
\]

The \emph{square lattice graph} $L_2(m)$ is obtained by arranging $m^2$ vertices on an $m\times m$ grid and joining two distinct vertices whenever they lie in the same row or column. Equivalently, $L_2(m)$ is the line graph of the complete bipartite graph $K_{m,m}$. It is strongly regular with parameters
\[
    \left(m^2,\,2(m-1),\,m-2,\,2\right).
\]
Here, one may independently permute the rows and columns of the grid. Furthermore, if fewer than $m-1$ vertices are prescribed, at least two rows contain no prescribed vertex and may therefore be interchanged. Hence,
\[
    |\operatorname{Aut}(L_2(m))|\geq (m!)^2
    \qquad\text{and}\qquad
    b(L_2(m))\geq m-1.
\]

Following Babai \cite{BABAI2015560}, we call these graphs and their complements \emph{graphic}. Since complementation preserves the automorphism group, all four families have at least $\exp(\Omega(\sqrt n\log n))$ automorphisms and require bases of size $\Omega(\sqrt n)$.

Are there any other families of nontrivial strongly regular graphs exhibiting this degree of symmetry? In \emph{On the automorphism groups of strongly regular graphs II}, Babai conjectured the following.

\begin{conjecture}[Babai {\cite[Conjecture~1.1]{BABAI2015560}}]
    \label{conj:babai1}
    There exists an absolute constant $C$ such that every nontrivial, nongraphic strongly regular graph $G$ on $n$ vertices satisfies
    \[
        |\operatorname{Aut}(G)|\leq \exp\bigl((\log n)^C\bigr).
    \]
\end{conjecture}

Babai observed that Conjecture~\ref{conj:babai1} admits an equivalent formulation involving only \emph{elementary abelian} groups, that is, additive groups of finite-dimensional vector spaces over $\mathbb{F}_p$ for primes $p$.

\begin{conjecture}[Babai {\cite[Conjecture~1.2]{BABAI2015560}}]
    \label{conj:babai2}
    There exists an absolute constant $C$ such that, for every nontrivial, nongraphic strongly regular graph $G$ on $n$ vertices and every elementary abelian subgroup $H$ of $\operatorname{Aut}(G)$,
    \[
        |H|\leq \exp\bigl((\log n)^C\bigr).
    \]
\end{conjecture}

We resolve both conjectures by bounding the size of a base.

\begin{theorem}
    \label{thm:logarithmic_base}
    There exists an absolute constant $C$ such that every nontrivial, nongraphic strongly regular graph $G$ on $n$ vertices admits a base of size at most $C\log_2 n$. Consequently,
    \begin{equation}
        \label{eq:main_automorphism_bound}
        |\operatorname{Aut}(G)|\leq 2^{C(\log_2 n)^2}.
    \end{equation}
\end{theorem}

The order bound follows from \eqref{eq:base_order}. Both bounds are best possible in order of magnitude. Indeed, the symplectic graphs over $\mathbb{F}_2$ satisfy (Section~\ref{sharp})
\[
    b(G)=\log_2(n+1)
    \qquad\text{and}\qquad
    \log_2|\operatorname{Aut}(G)|
    =
    \left(\frac{1}{2}+o(1)\right)(\log_2 n)^2.
\]

Babai's original bound, obtained in 1978 and published in 1980, applies to all nontrivial strongly regular graphs and is sharp up to a logarithmic factor for the graphic families. For nontrivial, nongraphic strongly regular graphs, the successive bounds on $\log|\operatorname{Aut}(G)|$ are as follows, where $\widetilde O$ suppresses polylogarithmic factors.
\[
    \begin{array}{lll}
        O(n^{1/2}\log^2 n) & \text{Babai \cite{babai1980complexity}} & (1980),\\[3pt]
        O(n^{1/3}\log^2 n) & \text{Spielman \cite{spielman1996faster}} & (1996),\\[3pt]
        \widetilde O(n^{9/37}) & \text{Chen, Sun and Teng \cite[Section~VIII]{babai2013faster}} & (2013),\\[3pt]
        O(\log^2 n) & \text{Theorem~\ref{thm:logarithmic_base}}. &
    \end{array}
\]

A quasipolynomial bound was already known under an additional hypothesis on the group action. Using a theorem of Mar\'oti \cite{maroti2002orders}, Babai \cite[Theorem~1.11]{BABAI2015560} showed that if $H\leq\operatorname{Aut}(G)$ acts primitively on the vertices of such a graph, then $|H|\leq n^{1+\log_2 n}$ for all sufficiently large $n$. Theorem~\ref{thm:logarithmic_base} does not even require transitivity.

\subsection{From adjacency to restricted walks}
\label{sec:restricted_walks_intro}

Let us return to the question that motivated our investigation. How much information about a vertex can we extract from its relation to a small set of prescribed vertices?

Let $G$ be a nontrivial strongly regular graph with parameters $(n,k,\lambda,\mu)$ and adjacency matrix $A$. Passing to the complement if necessary, we may assume that $k\leq(n-1)/2$.

Consider the simplest possible signature. Given a vertex $u$ and a prescribed vertex $p$, we ask whether $u$ is adjacent to $p$. Thus $\sigma(u;p)=A_{up}$. If $p$ is chosen uniformly at random from $V$, then the probability that $p$ distinguishes two distinct vertices $u$ and $v$ is
\begin{equation}
    \label{eq:adjacency_probability}
    \mathbb{P}\bigl(\sigma(u;p)\neq\sigma(v;p)\bigr)
    =
    \frac{|N(u)\triangle N(v)|}{n}
    =
    \begin{cases}
        \dfrac{2(k-\lambda)}{n}, & u\sim v,\\[6pt]
        \dfrac{2(k-\mu)}{n}, & u\not\sim v.
    \end{cases}
\end{equation}

By a bound of Babai \cite{babai1980complexity} (see also \cite[Theorem~2.1]{BABAI2015560}), $\operatorname{Aut}(G)$ admits a base $S$ of size
\begin{equation}
    \label{eq:babai_original_base}
    |S|\leq 2\frac{n}{k}\ln n.
\end{equation}
Since $k\geq\sqrt{n-1}$, this gives $b(G)=O(\sqrt n\log n)$. When $k=\Omega(n)$, it already gives the logarithmic bound of Theorem~\ref{thm:logarithmic_base}.

Can we find a set of comparable size that distinguishes all vertices outside it by adjacency alone? By Lemma~\ref{lem:distance}, more than $k/2$ vertices distinguish any given pair. Thus, if we choose $\lceil 4(n/k)\ln n\rceil$ vertices independently and uniformly at random, the probability that none distinguishes a given pair is at most $n^{-2}$. A union bound over the $\binom n2$ pairs shows that some choice distinguishes every pair.

What goes wrong when $k$ is small? Of the $n-r$ vertices outside a prescribed set of size $r$, at most $rk$ have a neighbor in the set. If adjacency alone is to distinguish them, at most one can have no such neighbor. Thus $n-r-rk\leq 1$, or equivalently,
\begin{equation}
    \label{eq:adjacency_obstruction}
    r\geq\frac{n-1}{k+1}.
\end{equation}
When $k=\Theta(\sqrt n)$, for instance, we must prescribe $\Omega(\sqrt n)$ vertices if we restrict ourselves to adjacency information.

Can we do better by counting walks of greater length from $u$ to $p$? Strong regularity gives
\begin{equation}
    \label{eq:srg_adjacency_identity}
    A^2=(k-\mu)I+(\lambda-\mu)A+\mu J,
\end{equation}
where $I$ is the identity matrix and $J$ the all-ones matrix. Since $AJ=JA=kJ$, it follows by induction that
\begin{equation}
    \label{eq:srg_adjacency_powers}
    A^\ell=\alpha_\ell I+\beta_\ell A+\gamma_\ell J,
\end{equation}
with coefficients depending only on $\ell$ and the parameters. For $u\neq p$, the number of walks of length $\ell$ from $u$ to $p$ is therefore $\beta_\ell A_{up}+\gamma_\ell$. Thus, even if we count walks of every length to every prescribed vertex, all vertices outside the prescribed set with the same neighbors in it remain indistinguishable.

This also explains the difficulty encountered by the diffusion signatures of \cite{germany2026hierarchy} on the graph itself. Writing $L=kI-A$, we have
\[
    e^{-tL}=e^{-kt}\sum_{\ell=0}^{\infty}\frac{t^\ell}{\ell!}A^\ell
    \in\operatorname{span}\{I,A,J\}
\]
for every $t\geq 0$. In particular, every row of the heat kernel contains precisely the same multiset of entries, regardless of the orbit to which the corresponding vertex belongs.

What happens if we restrict where the walks are allowed to pass?

Let us return to one of the probes that motivated our investigation. Given three distinct vertices $u,p,q$, we apply the neighborhood deletion probe of \cite{germany2026hierarchy} to the complement $\overline G$, with $u$ as the root. Deleting the closed neighborhoods of $u,p$ and $q$ leaves precisely the vertices in
\[
    V\setminus\bigl(N_{\overline{G}}[u]\cup N_{\overline{G}}[p]\cup N_{\overline{G}}[q]\bigr)
    =
    N_G(u)\cap N_G(p)\cap N_G(q).
\]
Reintroducing $u$ and joining it to every remaining vertex, as prescribed by the probe, we obtain a graph in which the degree of $u$ is
\begin{equation}
    \label{eq:triple_probe}
    \sigma(u;p,q)=|N_G(u)\cap N_G(p)\cap N_G(q)|.
\end{equation}

There is a particularly simple way of obtaining the same quantity without modifying the graph. Of all walks of length two from $u$ to $p$, we count only those whose intermediate vertex is adjacent to $q$. Although strong regularity determines the total number of walks of length two from $u$ to $p$, it does not, in general, determine how many of them pass through a neighbor of $q$.

Let $D_S$ denote the diagonal matrix with the indicator of $S\subseteq V$ on its diagonal. We may then write
\begin{equation}
    \label{eq:restricted_walk_example}
    \sigma(u;p,q)=\sum_{x\in N(q)}A_{ux}A_{xp}=(AD_{N(q)}A)_{up}.
\end{equation}
Unlike $A^2$, the matrix $AD_{N(q)}A$ need not belong to $\operatorname{span}\{I,A,J\}$.

More generally, given sets $S_1,\ldots,S_{\ell-1}\subseteq V$, the quantity
\begin{equation}
    \label{eq:general_restricted_walk}
    \left(AD_{S_1}AD_{S_2}\cdots AD_{S_{\ell-1}}A\right)_{up}
\end{equation}
counts the walks $u=x_0\sim x_1\sim\cdots\sim x_\ell=p$ with $x_i\in S_i$ for $1\leq i<\ell$.

The question now is how to choose these sets. If we were free to prescribe arbitrary subsets of $V$ at every step, we could introduce as much information as we wished. How can we obtain sufficiently many useful restrictions from a small set of prescribed vertices? The length of the walk and the restrictions may depend on the pair we wish to distinguish. The prescribed vertices must be common to all pairs.

\subsection{Individualization and color refinement}
\label{sec:individualization}

We \emph{individualize} the vertices of $S$ by assigning each a distinct color and all remaining vertices a common color. In each round of \emph{color refinement}, the new color of a vertex records its current color and the number of neighbors it has in each color class. We stop when no class splits further. The resulting coloring is called \emph{stable}. A coloring is \emph{discrete} if every vertex has a different color.

Suppose that we individualize $p$ and $q$. After one round, $N(p)\cap N(q)$ is a union of color classes. After a second round, the color of $u$ tells us how many neighbors it has in this union. This is precisely the signature in \eqref{eq:triple_probe}.

The same observation extends to walks of arbitrary length.

\begin{lemma}
    \label{lem:restricted_walk_refinement}
    Suppose that the vertices of $S\subseteq V$ have been individualized and let $\mathcal{P}$ be the resulting stable partition under color refinement. Let $S_1,\ldots,S_{\ell-1}$ be arbitrary unions of classes of $\mathcal{P}$ and let $p\in S$. If
    \[
        \left(AD_{S_1}A\cdots D_{S_{\ell-1}}A\right)_{up}
        \neq
        \left(AD_{S_1}A\cdots D_{S_{\ell-1}}A\right)_{vp},
    \]
    then $u$ and $v$ belong to distinct classes of $\mathcal{P}$.
\end{lemma}

\begin{proof}
    Let $W$ be the vector space of real-valued functions on $V$ that are constant on each class of $\mathcal{P}$. Since $\mathcal{P}$ is stable, any two vertices belonging to the same class have the same number of neighbors in every class. It follows that $AW\subseteq W$. Moreover, $D_{S_i}W\subseteq W$ for every $i$, since each $S_i$ is a union of classes of $\mathcal{P}$. Finally, the indicator vector $e_p$ belongs to $W$, since $p$ was individualized. Consequently,
    \[
        AD_{S_1}A\cdots D_{S_{\ell-1}}Ae_p\in W,
    \]
    proving the assertion.
\end{proof}

Thus we may restrict a walk to any color class obtained in the course of refinement without having to individualize any of its members. Spielman \cite[Lemma~14]{spielman1996faster} exploits a configuration that can be interpreted as a restricted walk of length two, and Chen, Sun and Teng \cite[Lemma~VIII.2]{babai2013faster} use a related configuration of length three.

In several ranges of the parameters, we show that individualizing $O(\log n)$ vertices suffices to make color refinement discrete. For the remaining cases, we require a more general means of specifying the sets through which our walks may pass.

\subsection{The Weisfeiler--Leman dimension of strongly regular graphs}
\label{sec:wl_dimension}

If we individualize a base for $\operatorname{Aut}(G)$, must color refinement distinguish every pair of vertices? Consider a regular graph whose only automorphism is the identity. The empty set is already a base, yet color refinement starting from the uniform coloring fails to distinguish even a single pair.

This distinction between fixing the graph pointwise and distinguishing its vertices by a prescribed procedure is central to our next result.

We recall the $d$-dimensional Weisfeiler--Leman algorithm ($d$-WL). For $d\geq 2$, it initially colors ordered $d$-tuples according to the equality and adjacency relations among their coordinates. For each vertex $x$, we record the ordered list of $d$ colors obtained by replacing each coordinate in turn by $x$. The new color of the tuple records its old color and the multiset of these lists over all $x$. We repeat until the partition stabilizes.

We say that $d$-WL distinguishes two graphs if their stable multisets of tuple colors differ. It \emph{identifies} $G$ if it distinguishes $G$ from every graph nonisomorphic to it. The least such $d$ is the \emph{Weisfeiler--Leman dimension} $\dim_{\mathrm{WL}}(G)$, with $1$-WL denoting ordinary color refinement.

In a strongly regular graph, $2$-WL initially distinguishes three types of ordered pairs, according to whether their entries are equal, adjacent, or distinct and nonadjacent. The type of $(u,v)$ and the parameters of the graph already determine how many vertices $x$ give each possible combination of types for $(x,v)$ and $(u,x)$. Thus the initial partition is stable, and $2$-WL cannot distinguish strongly regular graphs with the same parameters.

How large must $d$ be before $d$-WL identifies every strongly regular graph on $n$ vertices?

By the correspondence of Cai, F\"urer and Immerman \cite{cfi}, two graphs are distinguished by $d$-WL precisely when they are distinguished by a sentence of first-order logic with counting using at most $d+1$ variable names. These names may be reused. For example, if we treat the prescribed vertices $p$ and $q$ as constants, the assertion that $\sigma(u;p,q)=r$ in \eqref{eq:triple_probe} requires only the two names $u$ and $x$,
\[
    \exists^{=r}x\,\bigl(E(u,x)\land E(p,x)\land E(q,x)\bigr).
\]
Here $E$ denotes adjacency and $\exists^{=r}$ means that exactly $r$ vertices satisfy the indicated condition. We shall call the prescribed vertices \emph{pins}.

\begin{theorem}
    \label{universal}
    There exist absolute constants $C$ and $w$ such that, for every nontrivial, nongraphic strongly regular graph $G$ on $n$ vertices, one can prescribe at most $C\log_2 n$ vertices so that every vertex of $G$ is the unique solution of a first-order formula with counting using at most $w$ distinct variable names in addition to the prescribed vertices as constants.
\end{theorem}

The formula used to define a vertex may depend on the vertex itself. The pins, however, are common to all the formulas.

An automorphism fixing the pins must preserve the unique solution of each formula, proving Theorem~\ref{thm:logarithmic_base}. We can also specify that the formulas define distinct vertices exhausting the graph and prescribe adjacency and nonadjacency between every pair. Existentially quantifying the pins then gives a sentence identifying $G$ with only $O(\log n)$ variable names. The trivial and graphic families admit identification with a bounded number of variables (Appendix~\ref{logic}).

\begin{corollary}
    \label{wlall}
    Every strongly regular graph $G$ on $n\geq 2$ vertices satisfies
    \[
        \dim_{\mathrm{WL}}(G)=O(\log n).
    \]
    Consequently, isomorphism of strongly regular graphs can be decided by a purely combinatorial deterministic algorithm in time $n^{O(\log n)}$.
\end{corollary}

The individualization and refinement arguments of Spielman \cite{spielman1996faster} and Chen, Sun and Teng \cite[Section~VIII]{babai2013faster} yield dimension bounds of $O(n^{1/3}\log n)$ and $\widetilde O(n^{9/37})$, respectively (Appendix~\ref{comparison}).

For comparison, Babai, Chen, Sun, Teng and Wilmes \cite{babai2013faster} combined combinatorial and group-theoretic methods to compute canonical forms of strongly regular graphs in time $\exp(\widetilde O(n^{1/5}))$. For general graphs, Babai \cite{gi} gave a quasipolynomial-time isomorphism algorithm, and a recent preprint of Hajiaghayi and JafariRaviz \cite{hajiaghayi2026deterministic} gives a deterministic running time of $n^{O(\log n)}$.

Running-time bounds alone imply no comparable bound on Weisfeiler--Leman dimension. Indeed, isomorphism of bounded-degree graphs is decidable in polynomial time by Luks's algorithm \cite{luks}, yet some such graphs require linearly many dimensions to distinguish \cite{cfi}.

\subsection{How much of the apparent symmetry is genuine?}
\label{intro:rigid}

One might suspect that the difficulty in distinguishing vertices of a strongly regular graph is largely attributable to its automorphisms. After all, no automorphism-invariant signature can distinguish two vertices in the same orbit. What if every orbit consists of a single vertex? Such a graph is called \emph{rigid}. In this case even the empty set is a base. Can we then hope to identify the graph with fewer dimensions?

\begin{theorem}
    \label{rigid:intro}
    For every sufficiently large integer $m$, there exist $2^{\Omega(m^2)}$ pairwise nonisomorphic rigid, nontrivial strongly regular graphs on $n=2^{2m}$ vertices with the same parameters and with $\lambda=\mu$. These graphs are indistinguishable by $(\frac14-o(1))\log_2 n$-dimensional Weisfeiler--Leman refinement. Moreover, every graph $G$ in this family satisfies
    \begin{equation}
        \label{eq:rigid_dimension}
        \dim_{\mathrm{WL}}(G)=\left(\frac14+o(1)\right)\log_2 n.
    \end{equation}
\end{theorem}

For every fixed $w$, defining all vertices of one of these graphs as in Theorem~\ref{universal} requires at least $(\frac14-o(1))\log_2 n$ pins. Indeed, $r$ such pins would give an identifying sentence with $r+O_w(1)$ variable names. Thus the logarithmic bound of Corollary~\ref{wlall} is sharp in order of magnitude even in the absence of nontrivial automorphisms.

Nevertheless, isomorphism within this family can be decided in polynomial time. Each graph admits a partition into $2^m$ affine spaces of size $2^m$ over $\mathbb F_2$. An isomorphism must align these spaces consistently with the adjacencies between them. We can test consistency by solving a system of linear equations over $\mathbb F_2$, whereas Weisfeiler--Leman refinement may detect an inconsistency only when sufficiently many spaces are considered simultaneously.

The proof of Theorem~\ref{rigid:intro} in Section~\ref{rigid} is independent of our general upper bound.

\subsection{A related question of Babai}
\label{sec:babai_fixed_points}

In the paper in which he formulated Conjectures~\ref{conj:babai1} and~\ref{conj:babai2}, Babai \cite{BABAI2015560} proposed an approach to proving the weaker bound $|\operatorname{Aut}(G)|=\exp(n^{o(1)})$ for nontrivial, nongraphic strongly regular graphs. This led him to ask whether every sufficiently large group of a certain kind contains a nonidentity element fixing many points.

Let $H$ be a nontrivial permutation group acting on a finite set $\Omega$. The \emph{fixity} of $H$ is defined by
\[
    \operatorname{fix}(H)
    =
    \max_{\substack{\varphi\in H\\ \varphi\neq\mathrm{id}}}
    |\{x\in\Omega:\varphi(x)=x\}|.
\]
We say that $H$ is \emph{$2$-closed} if every permutation of $\Omega$ preserving each orbit of $H$ on ordered pairs belongs to $H$. In particular, the automorphism group of any graph is $2$-closed, since the adjacency relation is a union of orbits on ordered pairs.

\begin{quote}
    \textbf{Problem 7.1 of Babai \cite{BABAI2015560}.} Is it true that, for every $\varepsilon>0$ and all sufficiently large $n$, every $2$-closed elementary abelian permutation group $H$ of degree $n$ satisfies
    \[
        |H|\geq\exp(n^\varepsilon)
        \quad\Longrightarrow\quad
        \operatorname{fix}(H)\geq n^{1-\varepsilon}?
    \]
\end{quote}

We answer this question in the negative.

\begin{theorem}
    \label{thm:fixity_intro}
    There exist $2$-closed elementary abelian $2$-groups $H$ of arbitrarily large degree $n$ satisfying
    \[
        |H|=\exp\bigl(\Theta(n^{1/4}\log n)\bigr)
        \qquad\text{and}\qquad
        \operatorname{fix}(H)=\Theta(n^{3/4}\log n).
    \]
\end{theorem}

In particular, these groups provide counterexamples to Babai's proposed bound for every fixed $0<\varepsilon<1/4$ and all sufficiently large members of the family.

Thus the proposed implication fails even though the bound it was intended to establish follows from Theorem~\ref{thm:logarithmic_base}. In Section~\ref{fixity}, we also explain why these groups cannot act by automorphisms on a nontrivial strongly regular graph on the same vertex set.

\subsection{Outline of the proofs}
\label{outline}

Suppose that we wish to distinguish two vertices $u$ and $v$ of a strongly regular graph $G$ with adjacency matrix $A$. It suffices to keep track of the \emph{difference} between the walk counts originating at $u$ and $v$. Let $e_u$ and $e_v$ denote the corresponding standard basis vectors and put
\[
    f_0=e_u-e_v.
\]
After one multiplication by $A$, we obtain
\[
    (Af_0)(x)=
    \begin{cases}
        1, & x\in N(u)\setminus N(v),\\
        -1, & x\in N(v)\setminus N(u),\\
        0, & \text{otherwise}.
    \end{cases}
\]
Thus, the support of $Af_0$ consists precisely of the vertices that distinguish $u$ from $v$ by adjacency, as in \eqref{eq:adjacency_probability}.

We now allow ourselves to alternate between two operations,
\[
    f\longmapsto Af
    \qquad\text{and}\qquad
    f\longmapsto D_Sf,
\]
where $S$ is a suitably chosen subset of vertices obtainable from the prescribed pins. The first operation propagates the signed walk counts to neighboring vertices, while the second retains only those walks passing through $S$ at the corresponding step. Our objective is to obtain a nonzero entry at a prescribed vertex, thereby distinguishing $u$ from $v$.

There are two competing difficulties. Walks from $u$ and $v$ arriving at the same vertex may cancel one another's contributions. A restriction that prevents cancellation may discard so many walks that few vertices can detect the difference.

To see how these difficulties interact, put $h=n/k$ and suppose that at some stage the signed vector $f$ has support $T$. For a uniformly chosen vertex $p$,
\[
    \mathbb{E}|N(p)\cap T|=\frac{k|T|}{n}=\frac{|T|}{h}.
\]
When $|T|$ is of order $h$, the expected number of neighbors of $p$ in $T$ is of constant order. What we would like is for $p$ to have \emph{exactly one} neighbor in $T$ with probability bounded away from zero. Indeed, in this event,
\[
    (Af)(p)=\sum_{x\in N(p)\cap T}f(x)\neq 0,
\]
since no cancellation is possible in a sum consisting of a single nonzero term.

The expectation alone gives us no such guarantee. For instance, if most vertices of $T$ share many of their neighbors, a random vertex may have several neighbors in $T$ or none at all. Much of the proof of Theorem~\ref{universal} is devoted to controlling both the size of $T$ and the distribution of its vertices, while keeping the number of pins small.

How does a bound for one pair yield a single set of pins for all pairs? Suppose that, under a common distribution on tuples of bounded length, the probability of distinguishing any given pair is at least a constant $c>0$. After $t$ independent trials the probability that some pair remains indistinguishable is at most
\[
    \binom{n}{2}(1-c)^t.
\]
Taking $t=\lceil(2/c)\ln n\rceil$ makes this bound less than one. Thus there is a choice of $O(\log n)$ pins that works for all pairs, even though different pairs may be distinguished in different trials.

In Sections~\ref{sam:parameters}--\ref{walks}, we develop the sampling estimates and signed walk arguments needed to carry out this program in several ranges of the parameters. In these cases, ordinary color refinement supplies the sets required to restrict the walks. Section~\ref{geometry} treats the geometric cases by recovering the underlying incidence structures.

The remaining ranges of the parameters require greater freedom in the choice of restrictions. In Section~\ref{new}, we establish sufficient moment conditions on random functions of a bounded number of pins whose level sets may be used to restrict the walks. We then show how to obtain a single collection of $O(\log n)$ pins that suffices to distinguish all pairs of vertices. Sections~\ref{produce} and~\ref{struct} are devoted to constructing these functions and completing the proof of Theorem~\ref{universal}.

Let us return to the neighborhood deletion probe of \cite{germany2026hierarchy}. In \eqref{eq:restricted_walk_example} we interpreted the degree of the reintroduced root as a count of walks of length two. We now use this count to decide where longer walks may pass. Choose $p,q$ independently and uniformly from $V$, allowing repetitions, and put
\[
    W_u=\frac{n^2}{k^3}|N(u)\cap N(p)\cap N(q)|.
\]
Each of the $k$ neighbors of $u$ belongs to both $N(p)$ and $N(q)$ with probability $(k/n)^2$, so $\mathbb E W_u=1$. In the two-pin case of Lemma~\ref{mom:single}, we estimate $\mathbb E W_u^2$ and $\mathbb E[W_uW_v]$ for $u\ne v$. These estimates allow us, via Lemma~\ref{usable}, to group vertices with comparable counts and use the resulting sets to restrict the walks.

Finally, Section~\ref{sharp} establishes the sharpness of the bounds on the base size and the order of the automorphism group. Sections~\ref{rigid} and~\ref{fixity} contain the constructions establishing Theorems~\ref{rigid:intro} and~\ref{thm:fixity_intro}, respectively.

Appendix~\ref{logic} gives the identification and canonization arguments, including the exceptional families. Appendix~\ref{directgeo} gives a direct proof of the geometric reduction in Section~\ref{geometry}. Appendix~\ref{comparison} derives the earlier dimension bounds from the corresponding refinement estimates.

\section{Preliminaries and the strategy of the proof}\label{sam:parameters}

We prove Theorems~\ref{thm:logarithmic_base} and~\ref{universal} together. In both problems we have to choose a single set of pins and distinguish every pair of vertices. The difference lies in what we ask of the sets through which the walks are allowed to pass. For Theorem~\ref{thm:logarithmic_base} it suffices that each set be preserved by every automorphism fixing the pins pointwise. For Theorem~\ref{universal} we shall also keep track of how many variables we use to define it.

\subsection{When does a pin distinguish two vertices?}

Let $G=(V,E)$ be a nontrivial strongly regular graph with parameters $(n,k,\lambda,\mu)$ and adjacency matrix $A$. We use \emph{primitive} as a synonym for nontrivial in this setting. This imposes no primitivity assumption on the action of $\Aut(G)$. We pass to the complement, if necessary, so that $k\le (n-1)/2$, and put $h=n/k$. Complementation preserves the group and the stable partition after individualization. Indeed the number of nonneighbors of a vertex in a cell is determined by its number of neighbors there, the size of the cell and whether it belongs to the cell. In a formula we can replace adjacency by distinctness and nonadjacency without introducing a variable.

Return to the last step of the walk in Section~\ref{outline}. If $T=\supp f$ and $p$ has just one neighbor $x$ in $T$, then $(Af)(p)=f(x)\ne0$. How much can we say about the probability of this event from the size of $T$ alone?

Write $\one_S$ for the indicator vector of $S$ and $\one=\one_V$. Put
\[
 d_S=A\one_S,\qquad N(S)=\{x:d_S(x)>0\},\qquad
 e(X,Y)=\one_X^{\mathsf T}A\one_Y,\qquad e(X)=e(X,X).
\]
Thus $e(X)$ counts each internal edge twice. Choose $p$ uniformly in $V$ and put $Y=d_T(p)$. Each vertex of $T$ contributes $k$ choices of $p$ to the first moment. Each ordered pair of distinct vertices contributes $\lambda$ or $\mu$ choices to the second factorial moment, according to whether the two vertices are adjacent. Consequently, writing $s=|T|$, we have
\begin{equation}\label{first:two}
 \E Y=\frac{s}{h},\qquad
 \E[Y(Y-1)]=\frac{\mu s(s-1)+(\lambda-\mu)e(T)}{n}.
\end{equation}
Since $\one_{\{j=1\}}\ge j-j(j-1)$ for every nonnegative integer $j$, we obtain
\begin{equation}\label{first:one}
 \Prb(Y=1)\ge\frac{s}{h}-\frac{\mu s(s-1)+(\lambda-\mu)e(T)}{n}.
\end{equation}

For instance, suppose that $\max(\lambda,\mu)\le Ck/h$ and that $\delta h\le s\le 2\delta h$, where $0<\delta\le 1/(4C)$. The second term is at most $C(s/h)^2$, so a random pin detects the difference with probability at least $\delta/2$. In this case we need only control the size of $T$. When $\lambda$ is much larger than $k/h$, the same estimate may be useless if $T$ contains many edges. This is why we shall repeatedly estimate the number of edges induced by a sample as well as its cardinality.

\subsection{What can we use without prescribing more vertices?}\label{sec:available}

Fix a tuple $P$ of pins, and call a set \emph{available} if it is a union of cells of the stable partition after individualizing $P$. For an available set $S$, the function $d_S$ is constant on every cell. Consequently $N(S)$, every level set of $d_S$, and all Boolean combinations of these sets are available. They remain so when we add pins. Most of the proof in Sections~\ref{coarse} and~\ref{walks} consists of finding useful sets by iterating these operations.

There is a simple reason why we may choose a different sequence of restrictions for every pair. We record it in a form that also applies when the restrictions come from a finer partition.

\begin{lemma}\label{intro:commute}
Let $M$ be a product of copies of $A$ and diagonal indicators of sets preserved by every automorphism fixing $P$ pointwise. If such an automorphism takes $u$ to $v$, then
\[
 \one^{\mathsf T}M(e_u-e_v)=0
 \quad\text{and}\quad e_p^{\mathsf T}M(e_u-e_v)=0\quad(p\in P).
\]
\end{lemma}
\begin{proof}
The permutation matrix $\Pi$ of the automorphism commutes with every factor of $M$. Hence $M(e_u-e_v)=(I-\Pi)Me_u$. Both row vectors in the assertion annihilate $I-\Pi$.
\end{proof}

In particular, we need no rule for selecting $M$ that is itself invariant under the automorphism. Once a product witnesses a difference, an automorphism fixing the pins cannot carry one vertex to the other.

For the logical assertion we allow the pins as constants. Let $w(G,P)$ be the least number of additional variable names sufficient to define each vertex by a unary counting formula, with value $\infty$ if this is impossible. A different formula may be used for each vertex. We write
\[
 \mathcal B(G)=\min_P\max\left\{\frac{|P|}{\log_2 n},\,w(G,P)\right\}.
\]
This number is finite since we may prescribe every vertex. The assertion of Theorem~\ref{universal} is precisely that $\mathcal B(G)$ is bounded on the class in question. For the base bound alone we may throughout replace it by $b(G)/\log_2 n$.

If refinement is discrete, then $w(G,P)\le2$. Indeed, the initial classes are defined by equality and inequality to the pins. If $\psi(y)$ defines one of the current classes, then
\[
 \exists^{=a}y\,\bigl(E(x,y)\land\psi(y)\bigr)
\]
specifies the number of neighbors in that class. Conjoining these conditions with the old color defines the new color. Inside $\psi$ we may reuse $x$ as a bound variable. The same induction works if we start with additional unary predicates defined using a bounded number of names, allowing a bounded number of extra names in the conclusion.

\subsection{A common list of pins}

The argument at the end of Section~\ref{outline} assumed that a successful trial distinguished the pair under consideration. We shall often be able to do less. A successful trial may merely produce a new signed vector from which we can continue the walk. If a trial fails, we keep the preceding vector. Restarting the walk after each failure could cost us the logarithmic bound.

\begin{lemma}[Sharing trials among pairs]\label{common:trials}
Suppose we draw independent blocks of at most $a$ pins each from a common law. Each of at most $n^2$ tasks reads the same sequence of blocks in order. Until a task is complete, its conditional probability of making progress at the next block, given the preceding blocks, is at least $p>0$. Suppose that at most $L$ successful steps suffice for each task. With positive probability all tasks finish within
\[
 N=\left\lceil p^{-1}\max\{2L,24\ln n\}\right\rceil
\]
blocks. In particular, if $a$ and $p^{-1}$ are bounded and $L=O(\log n)$, the union of the blocks contains only $O(\log n)$ pins.
\end{lemma}
\begin{proof}
Fix one task and count every block after completion as a success. If $X_i$ indicates success on block $i$, then, conditional on the past, $\E[2^{-X_i}]\le 1-p/2$. Iterating conditional expectations and applying Markov's inequality gives
\[
 \Prb\left(\sum_{i=1}^N X_i<L\right)
 \le 2^L(1-p/2)^N
 \le \exp\bigl(-(1-\ln 2)pN/2\bigr)\le n^{-3}.
\]
Take a union bound. The tasks need not be independent of one another.
\end{proof}

Two pairs may use entirely different subsequences of the same list. This flexibility will be important both in Section~\ref{walks} and in Section~\ref{shared}.

\subsection{Two intermediate results}

The first result specifies when ordinary color refinement will suffice for our argument.

\begin{theorem}\label{ir}
Let $G$ be a primitive strongly regular graph. Take the parameters of $G$ or its complement so that $k\le(n-1)/2$, and put $h=n/k$. For fixed $C\ge1$, the individualization of $O_C(\log n)$ vertices makes ordinary color refinement discrete under any one of the following conditions.
\begin{align}
 &\lambda\le Ck/h, \tag{A}\label{A}\\
 &k\le h^3,\qquad \lambda\le C\min(k^{2/3},k/\sqrt h), \tag{B}\label{B}\\
 & C^{-1}h^{21/5}\le k\le h^5. \tag{C}\label{C}
\end{align}
In particular, the automorphism group then has order at most $n^{O_C(\log n)}$, and a canonical form can be computed in that time.
\end{theorem}

To compute a canonical form, try ordered tuples of pins in increasing order of length. At the first length for which some tuple gives a discrete coloring, consider all such tuples of that length. For each, order the vertices by their color histories, using the order of the pins to distinguish their initial colors. Take the lexicographically least resulting adjacency matrix.

In case A the calculation in \eqref{first:one} already explains the advantage of obtaining a support of the right size. Cases B and C allow more common neighbors on edges. We shall see exactly where the exponents in those cases enter when we estimate the number of edges surviving an intersection of several neighborhoods.

For small $k$ the hypothesis on $\lambda$ in case B leaves open the possibility that two adjacent vertices have many more common neighbors. In Section~\ref{geometry} we use the structure imposed by this condition to obtain the following result.

\begin{theorem}\label{main}
Let $G$ be a nontrivial, nongraphic strongly regular graph on $n$ vertices, and let $k$ be the smaller of the degrees of $G$ and its complement. For each fixed $C\ge1$, the quantity $\mathcal B(G)$ is bounded in terms of $C$ alone whenever
\[
                  k\le C n^{3/5}\qquad\text{or}\qquad k\ge C^{-1}n^{21/26}.
\]
\end{theorem}

To see the relation between the two statements, substitute $n=kh$. At the sparse end $k=O(n^{3/5})$ becomes $k=O(h^{3/2})$, so $k/\sqrt h=O(k^{2/3})$. At the other end $k=\Omega(n^{21/26})$ becomes $k=\Omega(h^{21/5})$. The part of the proof that requires more general restrictions will therefore concern the interval between these powers of $h$.

The two parts of the proof share a question. Can we restrict a walk so that a further step is likely to reveal a difference? In Sections~\ref{coarse} and~\ref{walks} we use unions of stable cells and intersections of neighborhoods. In Section~\ref{new} we ask which properties of these intersections were actually needed. This lets us replace them by sets constructed in Sections~\ref{produce} and~\ref{struct}.

\subsection{Elementary estimates}

Let $\rho$ denote the operator norm of $A$ on the orthogonal complement of $\one$. Since $G$ is connected and noncomplete, some two vertices are at distance two. Hence $\mu>0$ and every pair is at distance at most two. In particular $n\le 1+k^2$, so $k\ge h-1$.

For ease of reference we collect the identities and inequalities used below. The first identity is \eqref{eq:srg_adjacency_identity}. The second follows by taking row sums.
\begin{align}
 A^2&=(k-\mu)I+(\lambda-\mu)A+\mu J,\qquad
 \mu(n-k-1)=k(k-\lambda-1), \label{basic}\\
 e(X)&\le |X|(|X|/h+\rho),\qquad
 \rho\le\sqrt{k}+|\lambda-\mu|. \label{mix}
\end{align}

For the first estimate in \eqref{mix}, write $\one_X=(|X|/n)\one+v$ with $v\perp\one$ and use $|v^{\mathsf T}Av|\le\rho\|v\|^2$. For the second, solve the quadratic satisfied by $A$ on $\one^\perp$.

\begin{lemma}[Absolute bound]\label{sam:absolute}
If a restricted eigenvalue $\theta$ has multiplicity $f$, then $n\le(f+1)(f+2)/2$. In particular,
\begin{equation}\label{abs}
 \rho=O(n^{1/4}\sqrt{k}),\qquad
 \lambda,\mu=k^2/n+O(\rho+1).
\end{equation}
\end{lemma}
\begin{proof}
There are two distinct restricted eigenvalues, since otherwise $A$ would lie in the span of $I$ and $J$. Write $\theta'$ for the second. The columns $v_x$ of the orthogonal projector
\[
 Q=\frac{A-\theta'I-(k-\theta')J/n}{\theta-\theta'}
\]
lie in an $f$-dimensional space and have Gram matrix $Q$. Their squared norms are $f/n$ and the inner products for distinct indices take two values $a,b$. Neither can equal $f/n$. Indeed, equality would force the columns to coincide along all edges or along all nonedges, hence everywhere by connectivity of $G$ and $\overline G$. This contradicts $Q\one=0$ and $Q\ne0$.

Evaluating the polynomials $(\langle v_x,z\rangle-a)(\langle v_x,z\rangle-b)$ at the $v_y$ gives a diagonal matrix with nonzero diagonal. Thus the $n$ polynomials are independent, and the dimension of the space of polynomials of degree at most two gives the claimed bound. Now $f=\Omega(\sqrt n)$ and $f\theta^2\le\operatorname{tr}A^2=nk$. For the last assertion use $\lambda-\mu=\theta+\theta'$ and observe that the weighted mean of $\lambda,\mu$ with weights $k,n-k-1$ is $k(k-1)/(n-1)$.
\end{proof}

\subsection{The three parameter ranges}

Suppose that Theorem~\ref{ir} fails for a fixed $C$. Choose a sequence of graphs for which the minimum number of pins making refinement discrete, divided by $\log n$, tends to infinity. A bound by any fixed constant on an infinite subsequence will contradict this choice. If $h$ stays bounded on a subsequence then $k=\Omega(n)$ there and the adjacency argument following \eqref{eq:babai_original_base} gives the desired bound. We may therefore assume $h\to\infty$.

If $\lambda h/k$ is bounded on a subsequence, use case A, enlarging $C$ if needed. Otherwise $\lambda h/k\to\infty$ and we may pass to a subsequence in case B or C. Write $X\asymp Y$ for two-sided bounds by positive constant multiples and $X\gtrsim Y$ for the corresponding lower bound. Constants may depend on the fixed bounds of the case under consideration. The following notation will be used through Section~\ref{walks}. The quantity $z$ bounds $\lambda/k$ up to a constant factor, and $q$ specifies a minimum number of neighborhoods to intersect in cases B and C.
\[
\begin{array}{ccll}
\toprule
\text{Case}& q & z &\text{additional information}\\
\midrule
\text{A}& - &1/h&\\
\text{B}&1&\min(k^{-1/3},h^{-1/2})& k=o(h^3)\\
\text{C}&4&(h/k)^{1/4}& k=o(h^5),\quad k\gtrsim h^{21/5}\\
\bottomrule
\end{array}
\]

The additional little-oh conditions follow on the branch $\lambda h/k\to\infty$. In B the ratio is $O(h/k^{1/3})$. In C it is $O(1+h^{5/4}/k^{1/4})$ by \eqref{abs}. In particular, in B we will use
\[
          kz/h^2\le (k/h^3)^{2/3}=o(1).
\]
This last limit uses the ratio $k/h^3$ itself, since the limiting logarithm to base $h$ of $k$ can still equal three.

In all cases $\lambda,\mu=O(kz)$, $\mu\sim k/h$, $z=O(h^{-1/2})$ and $\rho=O(k/\sqrt h)$. In B and C we also have $\rho=O(kz)$. For C use \eqref{abs}, and in A retain the $\sqrt{k}$ term of \eqref{mix}, which is $O(k/\sqrt h)$ since $k\ge h-1$. In B and C put $d=1/z$. The estimates we need are
\begin{equation}\label{bounds}
 h^q z^{q+1}=O(1),\qquad kz^{q+2}=O(1),\qquad
 kz/h^{q+1}=o(1).
\end{equation}
In C the middle expression is $h^{3/2}/\sqrt{k}=o(1)$, and the first is $h^{21/4}/k^{5/4}$. This last expression gives the exponent $21/26$ after substituting $h=n/k$. In B the middle expression can stay bounded away from zero. This is why the proof keeps track of signs.

\subsection{Sampling by common neighborhoods}

The use of neighborhood intersections in refinement goes back to the arguments of Babai, Chen, Sun, Teng and Wilmes \cite[Sections~VI--VII]{babai2013faster}. We shall need estimates that apply simultaneously to a set and to a partition of that set. The second estimate will allow us to test different parts of a signed vector separately.

Choose $b$ pins independently and uniformly, with replacement. Write $R_b$ for the intersection of their open neighborhoods, $R_0=V$. Given a fixed set $X$ and a partition into sets $X_i$, put
\[
 p=h^{-b},\quad Y=|X\cap R_b|,\quad m=p|X|,\qquad Y_i=|X_i\cap R_b|,\quad m_i=p|X_i|.
\]
In case A let $1\le b\le\log_h k+O(1)$ with a fixed additive constant. In cases B and C let $q\le b\le6$.

\begin{lemma}[Sampling a set and its parts]\label{sample}
If $|X|\ge ck$ for a fixed $c>0$, then $\E Y=m$ and $\E Y^2\le K_c(m+m^2)$. For the following partition estimate assume $m\asymp h$ in every case. If $b=q$ in B or C, also assume $k=O(h^{q+1})$. Then $\max_i m_i\le\xi m$ implies
\[
          \E\sum_i Y_i^2\le (O_c(\xi)+o(1))m^2.
\]
The same constants work for any number of parts.
\end{lemma}
\begin{proof}
For any $W\subseteq X$ write $u=p|W|$. An ordered pair of distinct vertices survives precisely when all $b$ pins belong to its common neighborhood. Thus
\begin{equation}\label{sam:raw}
 \E |W\cap R_b|^2=u+(\lambda/n)^b e(W)+(\mu/n)^b\bigl(|W|(|W|-1)-e(W)\bigr).
\end{equation}
For bounded $b$ the nonedge contribution is $O(u^2)$ since $\mu h/k\sim1$. The same applies to the edges in A. Here $b$ is bounded if $k\le n^{9/10}$. For $k>n^{9/10}$, \eqref{abs} gives $(\rho+1)n/k^2=O(n^{-1/10})$, so both off-diagonal survival probabilities are $p^2(1+O(bn^{-1/20}))$ even for $b=O(\log n)$.

In the remaining cases bound the edge term divided by $p|W|$ by
\begin{equation}\label{edge}
       O\left(z^b\min\{k, |W|/h+\rho\}\right).
\end{equation}

For $b=q,q+1$, the contribution of $|W|/h$ is $O(u)$ since $h^{b-1}z^b=O(1)$ by \eqref{bounds} and $hz\ge1$. That of $\rho$ is $O(kz^{b+1})$. For $b\ge q+2$ we use $kz^b=O(1)$. Hence, with $F=kz^{q+1}$ when $b=q$ in B or C and $F=0$ otherwise,
\[
 \E|W\cap R_b|^2=O(u^2+u+Fu).
\]
For $W=X$ we have $F=O(k/h^q)=O_c(m)$ whenever $F\ne0$. For the partition estimate we need $F=o(h)$. In B this follows from $kz^2\le k^{1/3}=o(h)$ and in C from $kz^5=h^{5/4}k^{-1/4}=o(h)$. Summing over $W=X_i$ gives $O(\xi m^2+(1+F)m)$, as required.
\end{proof}

The lower bound $ck$ is imposed on $X$ alone. Notice also that \eqref{sam:raw} includes outcomes in which the pins coincide. For $X=V$ and $b=2$, coincidence alone contributes $k^2/n$ to the second moment.

\subsection{Counting distinct neighbors}

To pass from incidences to distinct vertices we shall use the following consequence of \eqref{first:two}. Write
\begin{equation}\label{pairs}
 P(S)=\sum_x d_S(x)(d_S(x)-1)=\mu |S|(|S|-1)+(\lambda-\mu)e(S)\le\mu |S|^2+\lambda e(S).
\end{equation}

\begin{lemma}[Distinct neighbors]\label{sam:neighbors}
Suppose $|S|\le4h$. In cases B and C assume in addition that $e(S)\le Dd|S|$ for some fixed $D$. Then $\sum_x d_S(x)^2=O_D(k|S|)$. If $e(S,U)\ge\alpha k|S|$ for a fixed $\alpha>0$, then $|N(S)\cap U|=\Omega_{\alpha,D}(k|S|)$.
\end{lemma}
\begin{proof}
The sum of squares is $k|S|+P(S)$. In \eqref{pairs} use $\mu=O(k/h)$ and, in A, $\lambda=O(k/h)$. In B and C use $\lambda d=O(k)$. Finally, $e(S,U)^2\le|N(S)\cap U|\sum_x d_S(x)^2$ by Cauchy--Schwarz.
\end{proof}
\section{Breaking large color classes}\label{coarse}

Why should it help to split a class if we cannot yet distinguish its members? Suppose two walks make opposite contributions at a common endpoint. If at the preceding step they visited different color classes, we can test those classes separately. To use this observation we first need a partition in which no one class receives too large a share of the walks.

\begin{lemma}\label{small}
In cases A, B and C, for every fixed $\eta>0$, there are $O_\eta(\log n)$ pins after whose individualization every stable color class has at most $\eta n$ vertices.
\end{lemma}

\subsection{How to split one class}

Assume $0<\eta<1$, and let $U$ be a cell of the current stable partition with $|U|>\eta n$. Suppose we could find an available set $M$ such that a positive fraction of $U$ has a neighbor in $M$ and a positive fraction has none. A single question would then split $U$ into two large parts. How large should $M$ be?

Each vertex of $M$ can account for at most $k$ neighbors, so we need at least a constant multiple of $n/k=h$ vertices. On the other hand, if $|M|\le 2\delta h$ for a small constant $\delta$, then at most $2\delta n$ vertices have a neighbor in $M$. This takes care of the second part of the split. For the first part we want each vertex of $M$ to have many neighbors in $U$, with sufficiently little overlap among these neighborhoods.

We first remove the few vertices that have too few neighbors in $U$. Later we shall grow $M$ by taking neighbors, so we also need the vertices we keep to have many neighbors among themselves. The following observation allows us to impose both conditions.

\begin{lemma}[Successive deletions]\label{sam:deletion}
Starting with an available set $R$ of deleted vertices, repeatedly delete all vertices with more than $ak$ neighbors already deleted. If $2|R|/n+\rho/k<a$, the final deleted set is available and has size at most $2|R|$.
\end{lemma}
\begin{proof}
Availability follows at each round from equitability. For the count, order the deletions within each round arbitrarily. If $|R|>0$ and the first $2|R|$ deleted vertices form $T$, each of the last $|R|$ supplies more than $ak$ edges to earlier vertices. Hence $e(T)/|T|>ak$, contrary to \eqref{mix}. If $R$ is empty there is nothing to delete.
\end{proof}

We now find an available set $D_0$ of size $(1-o(1))n$ such that for all $x\in D_0$,
\begin{equation}\label{sam:core}
 d_U(x)\ge\eta k/2,\qquad d_{D_0}(x)\ge k/2 .
\end{equation}
Indeed, delete the set $R$ of vertices failing the first inequality. Then
\[
 |R|(\eta k/2)^2
 \le\|A(\one_U-|U|\one/n)\|^2
 \le \rho^2 |U|=O(k^2 n/h).
\]
Apply Lemma~\ref{sam:deletion} with $a=1/2$ and take $D_0$ to be the remaining set.

Fix $0<\delta<\eta/8$. In B and C we shall maintain the condition
\begin{equation}\label{sam:cap}
 \max_{x\in M}d_M(x)\le Dd
\end{equation}
for a fixed $D\ge1$ to be chosen. In A omit this condition and all deletions made to enforce it.

\begin{proposition}[A set of size comparable to $h$]\label{sam:growth}
There are constants $D$ and $0<c_*\le\delta$ such that with $O_\eta(\log n)$ additional pins we can obtain an available set $M\subseteq D_0$ satisfying \eqref{sam:cap} and $c_*h\le |M|\le 2\delta h$.
\end{proposition}

\begin{proof}[Proof of Lemma~\ref{small} assuming Proposition~\ref{sam:growth}]
By \eqref{sam:core} at least $\eta k|M|/2$ incidences go from $M$ into $U$. Lemma~\ref{sam:neighbors} and $kh=n$ give
\[
 c' n\le |N(M)\cap U|\le k|M|\le 2\delta n
\]
with $c'>0$ fixed. Hence both $U\cap N(M)$ and $U\setminus N(M)$ have size at least $c''n$ for a fixed $c''>0$. Each is a union of new cells. The sum of $(|B|/n)^2$ over current cells $B$ is at most one and drops by at least $2(c'')^2$ at each such split. The constants are uniform in $U$ and the starting coloring, so a bounded number of splits suffices.
\end{proof}

\subsection{Growing several pieces at once}

Starting with one pin, we can take all its neighbors at no further cost. But the neighborhood may already be too large. If we cut it down by intersecting it with other pin neighborhoods, we may end up with very few vertices again. How can we be sure of making progress?

We keep $M$ as a union of disjoint nonempty pieces. From each piece we try to obtain several new ones. We shall either reach the desired size or double the \emph{number of pieces}. In the second case it does not matter if their total size decreases. Since every piece contains a vertex, the number of doublings is at most logarithmic in $h$.

There is one difficulty with growing the pieces simultaneously. A vertex may be a neighbor of several of them. We first distribute the neighbors so that each is used at most once.

Suppose $M\subseteq D_0$ satisfies \eqref{sam:cap}, $|M|<\delta h$, and $M$ is the disjoint union of $t$ nonempty available sets $C_i$, of sizes $s_i$. For now $D$ is arbitrary.

\begin{lemma}[Disjoint sets of neighbors]\label{sam:allocation}
For at least $c_D t$ indices there are pairwise disjoint available sets $W_i$ such that
\begin{equation}\label{alloc}
 W_i\subseteq N(C_i)\cap(D_0\setminus M),\qquad
 c_Dks_i\le |W_i|\le ks_i,\qquad d_M|_{W_i}\le H ,
\end{equation}
where $c_D>0$ and $H$ are constants.
\end{lemma}
\begin{proof}
By \eqref{basic},
\[
 \sum_x d_{C_i}(x)d_M(x)
 \le ks_i+\mu s_i|M|+\lambda e(C_i,M)\le K_Dks_i .
\]
Here $e(C_i,M)\le Dd s_i$ in B and C, and in A we use $e(C_i,M)\le s_i|M|$. By \eqref{sam:core} each point of $C_i$ sends at least $k/2-|M|\ge k/3$ edges into $D_0\setminus M$ for large $h$. Exclude candidates $x$ with $d_M(x)>H$, where $H$ is an integer at least $12K_D$. At most $K_Dks_i/H$ incidences are lost. The remaining $ks_i/4$ or more incidences have at least $ks_i/(4H)$ distinct ends.

Order the pieces uniformly at random and assign each remaining candidate to the first piece it meets. The assigned sets $W_i$ are available, since an assignment uses only neighborhood tests in this order. Each candidate meeting $C_i$ goes to it with probability at least $1/H$. Thus
\[
 \E\sum_i\frac{|W_i|}{ks_i}\ge \frac{t}{4H^2}.
\]
Fix an order attaining this bound. Each summand is at most one, so at least $c_Dt$ summands are at least $c_D=1/(8H^2)$.
\end{proof}

\subsection{Selecting the number of pins}

Take $0<\delta'<\min(\delta,c_D/2)$. We shall make $\delta'$ smaller after fixing $D$. For each index in \eqref{alloc} choose the least integer $b_i\ge1$ for which $m_i=|W_i|h^{-b_i}\le\delta'h$. Then
\[
 \delta'\le m_i\le\delta'h.
\]
The lower bound follows by minimality if $b_i>1$ and from $|W_i|\ge c_D k$ if $b_i=1$. In A, $|W_i|\le k\delta h$ gives $b_i\le\log_h k+2$ for large $h$. In B and C, $q\le b_i\le6$. Indeed in C already $|W_i|/h^3>\delta'h$ since $|W_i|\ge c_Dk$ and $k/h^4\to\infty$, and in both cases $k\le h^5$.

The choices of $b_i$ may depend on the piece. If we used fresh pins for each piece, doubling their number would quickly exhaust our supply of pins. We therefore group together pieces for which the same intersection can be used.

The ratio of the largest to the smallest $|W_i|$ is at most $\delta h/c_D<h^2$ eventually. Thus at most three different $b_i$ occur. Keep a largest group of indices with common value $b$. Make one of the following choices.
\begin{itemize}
\item If $\sum_i m_i\ge\delta'h$, take indices in any order up to the first sum at least $\delta'h$. Give index $i$ weight $m_i$. We call this the stopping case.
\item Otherwise keep the whole group and give each index weight one. We call this the doubling case.
\end{itemize}
In either case the union $W$ of the selected $W_i$ satisfies
\begin{equation}\label{sam:union}
 |W|\le 2\delta' h^{b+1}.
\end{equation}

The weights record what we need to preserve. In the stopping case a single large piece might account for most of the required vertices, so we keep track of the expected total size. In the doubling case even a singleton counts as a new piece. There we need many indices to survive.

\subsection{Controlling the degree after sampling}

To restore \eqref{sam:cap} after sampling we need an estimate for the average degree from each $W_i$ into $W$. At $b=q$ the dependence of $c_D$ and $H$ on $D$ could make the choice of $D$ circular. We can afford to lose a fraction of the weight depending on $D$.

\begin{lemma}\label{sam:thinning}
In B and C with $b=q$, a subcollection of at least a fixed positive fraction of the weight can be chosen so that, writing $W$ for its union,
\begin{equation}\label{thin}
 \frac{e(W_i,W)}{|W_i|}\le K(\rho+h^q)
\end{equation}
for each remaining index. The fraction may depend on $D$, while $K$ is independent of $D,\delta,\delta'$.
\end{lemma}
\begin{proof}
Use $W$ first for the union before this choice. By \eqref{mix} and \eqref{sam:union}, $e(W_i)/|W_i|\le \rho+2h^q$. To estimate the other contributions let $M'$ be the union of the corresponding $C_i$. For $x\in W$, every neighbor of $x$ in $W$ is a common neighbor of $x$ and some point of $M'$. Since $x\notin M'$,
\[
 d_W(x)\le H\lambda+\mu |M'|\le K'_D(\rho+h^q).
\]
Indeed $1\le |M'|\le |W|/(c_D k)$, so $\mu |M'|=O_D(h^q)$, and $\lambda\le\mu+2\rho$.

Retain each index independently with probability $\pi=\min(1,1/K'_D)$. Conditional on retaining $i$, the expected average degree from $W_i$ into the other retained sets is at most $\pi K'_D(\rho+h^q)$. Drop indices for which this average exceeds $2(\rho+h^q)$. Each index survives with probability at least $\pi/2$. By linearity of expectation some outcome retains at least $\pi/2$ of the weight. Deletions only decrease degrees, so $K=4$ suffices.
\end{proof}

Perform this selection when applicable. Thus for some $\alpha_D>0$ independent of $\delta'$ we retain total mean at least $\alpha_D\delta'h$ in the stopping case, or at least $\alpha_Dt$ indices in the doubling case. All retained sets are still available.

\subsection{Sampling and pruning}

Take $B_0$ independent copies $R^{(j)}$ of $R_b$ with the same sets $W_i$ in every copy. Put
\[
 T_{ij}=W_i\cap R^{(j)},\qquad T_j=W\cap R^{(j)},\qquad
 T=\bigcup_{j=1}^{B_0}T_j .
\]
Delete every point in two or more copies. In B and C delete also every point $x$ with $d_T(x)>Dd$. Discard the whole of $T_{ij}$ whenever its original size exceeds $\delta h$. Write $Z_{ij}$ for the remaining size. The remaining pieces are disjoint and available after the pins have been named. Every union of them satisfies \eqref{sam:cap}.

We need two estimates on $Z_{ij}$, one for each choice of weight. The first will let us stop. The second will let us double the number of pieces by taking sufficiently many copies.

\begin{lemma}[What survives the deletions]\label{sam:prune}
One can fix $D$ and then $\delta'>0$ so that for every fixed positive integer $B_0$ and all sufficiently large $h$,
\[
 \E Z_{ij}\ge m_i/2,\qquad
 \Prb(Z_{ij}>0)\ge
 \frac{\delta'}{4K_{c_D}(1+\delta')} .
\]
Here $K_{c_D}$ is the constant of Lemma~\ref{sample}.
\end{lemma}
\begin{proof}
First consider degree deletions in B and C. Put $u_i=e(W_i,W)/|W_i|$. Counting ordered adjacent pairs gives
\begin{align*}
 \frac{1}{m_i}\E\sum_{x\in T_{ij}}d_{T_j}(x)
    &=(\lambda/k)^b u_i,\\
 \frac{1}{m_i}\E\sum_{x\in T_{ij}}d_{T_\ell}(x)
    &=h^{-b}u_i\qquad(\ell\ne j).
\end{align*}
Indeed the two endpoints survive with probability $(\lambda/n)^b$ in one copy and $h^{-2b}$ in independent copies.

The first expression is at most $K_0'd$ for a constant $K_0'$ independent of $D,\delta,\delta'$. To see this, multiply it by $z=1/d$. When $b=q$, \eqref{thin} and \eqref{bounds} give
\[
 O\bigl(z^{q+1}(\rho+h^q)\bigr)
 =O(kz^{q+2}+h^qz^{q+1})=O(1).
\]
When $b>q$ use $u_i\le k$ and $kz^{q+2}=O(1)$.

The second expression is $o(d)$. For $b>q$ this follows from $kz/h^{q+1}=o(1)$. At $b=q$ multiply again by $z$ and use \eqref{thin} to get $O(z+kz^2/h^q)$. In B, $kz^2/h\le k^{1/3}/h=o(1)$. In C, $kz^2/h^4\le hz^2=o(1)$.

Since $d_T\le\sum_\ell d_{T_\ell}$, the expected number lost from $T_{ij}$ by the degree test is at most
\[
 \frac{m_i}{D}\bigl(K_0'+(B_0-1)o(1)\bigr).
\]
Choose $D\ge\max(1,8K_0')$. In A simply take $D=1$.

In every case Lemma~\ref{sample} bounds the expected loss from discarding an oversized piece by
\[
 \frac{\E|T_{ij}|^2}{\delta h}
 \le \frac{K_{c_D}(1+m_i)}{\delta h}\,m_i .
\]
Now fix $\delta'$ so small that $K_{c_D}\delta'/\delta<1/16$. The last loss is at most $m_i/8$ for large $h$. Given membership in $T_{ij}$, a point belongs to each other copy with probability $h^{-b}$. The expected duplicate loss is at most $(B_0-1)m_i/h$. For any fixed $B_0$ the two losses involving other copies total at most $m_i/4$ eventually. This proves the first inequality. For the second use Cauchy--Schwarz and $Z_{ij}\le |T_{ij}|$ to obtain
\[
 \Prb(Z_{ij}>0)\ge
 \frac{(\E Z_{ij})^2}{\E Z_{ij}^2}
 \ge\frac{m_i}{4K_{c_D}(1+m_i)} .
\]
\end{proof}

\begin{proof}[Proof of Proposition~\ref{sam:growth}]
Start with one pin in $D_0$ as the only piece. At each stage apply the preceding construction. Set $c_*=\min(\delta,\alpha_D\delta'/2)$.

In the stopping case take $B_0=1$. The expected surviving size is at least $c_*h$. Choose an outcome attaining at least this size and take whole surviving pieces up to the first sum at least $c_*h$. No piece has size greater than $\delta h$, so the sum is at most $2\delta h$.

In the doubling case let $p_*$ be the positive lower bound in Lemma~\ref{sam:prune}. Fix $B_0$ so that $B_0\alpha_Dp_*\ge2$. The expected number of nonempty surviving pieces is at least $2t$. Choose an outcome with at least this many. If their union has size at least $\delta h$, stop at the first sum reaching $\delta h$ as above. Otherwise these pieces form the next collection. All estimates are uniform in the current collection once $h$ is sufficiently large for this fixed $B_0$.

As long as the construction continues, $t\le |M|<\delta h$. Hence there are $O(\log h)$ stages, each costing $O(1+\log_h k)$ pins. The total cost is $O(\log h+\log k)=O(\log n)$.
\end{proof}
\section{Distinguishing vertices by restricted walks}\label{walks}

We now prove Theorem~\ref{ir}. In the preceding section we needed many distinct neighbors of a set. Here a vertex may receive walks from both $u$ and $v$, and these walks may cancel. We first give a criterion that counts only those endpoints at which cancellation can be ruled out.

\subsection{Which walks can color refinement distinguish?}

Suppose that two walks, one from $u$ and one from $v$, arrive at $w$ through $x$ and $y$, respectively. Their contributions at $w$ cancel. If $x$ and $y$ lie in different cells, we can count just the walks whose penultimate vertex lies in the cell of $x$. Other walks may still cancel this contribution. The advantage is that we now have to count opposite signs meeting at $w$ only when they come from the same cell.

We shall use Lemma~\ref{lem:restricted_walk_refinement} in the following form. If $P$ is any product of copies of $A$ and diagonal indicators of available sets, then
\begin{equation}\label{sg:test}
 (Pf_0)(w)\ne0\quad\text{at a pin }w,\qquad f_0=e_u-e_v,
\end{equation}
suffices to separate $u$ and $v$. Indeed, read the walk backwards from $w$. Each factor is symmetric and preserves the space of functions constant on the final cells. Thus $P^{\mathsf T}e_w$ belongs to that space, and the difference of its entries at $u$ and $v$ is $(Pf_0)(w)$.

We call a set used to restrict a walk a \emph{mask}. In choosing a product we may inspect the support and the signs of every intermediate vector. Only the masks themselves have to come from available sets. In particular the argument does not require $u$ or $v$ to be a pin.

Use Lemma~\ref{small} with a fixed $\eta>0$ to be chosen later. Write $B_i$ for the resulting cells. We keep these cells fixed even when new pins refine them.

Small cells need not be evenly distributed in the neighborhood of every vertex. We isolate the vertices for which this distribution is sufficiently spread out. At the end of the proof equitability will take care of the remaining vertices.

\begin{lemma}[Neighbors in each cell]\label{sg:core}
There is a union $D_1$ of the $B_i$ with $|V\setminus D_1|=O_\eta(n/h)$ such that for every $x\in D_1$,
\[
 d_{D_1}(x)\ge (1-h^{-1/4})k,\qquad
 d_{B_i}(x)\le 2\eta k\quad\text{for every }i.
\]
\end{lemma}
\begin{proof}
Delete all vertices violating the second inequality. Each contributes at least $\eta^2 k^2$ to
\[
 \sum_i\left\|A\left(\one_{B_i}-\frac{|B_i|}{n}\one\right)\right\|_2^2
 \le \rho^2\sum_i |B_i|=\rho^2 n.
\]
Thus the initial deleted set $R$ has size $O_\eta(n/h)$. Repeatedly delete vertices having more than $kh^{-1/4}$ deleted neighbors. Lemma~\ref{sam:deletion} applies since $2|R|/n+\rho/k=O_\eta(h^{-1/2})<h^{-1/4}$. All deletions respect the cells by equitability.
\end{proof}

What can go wrong when several walks arrive at the same vertex? Two positive arrivals at $x$ give only one endpoint, but that endpoint certainly survives. One positive and one negative arrival may leave nothing. We use $H(T)$ to measure all repetitions and $J_*$ to count the pairs that could cancel even after the tests have been separated.

\begin{lemma}[Counting endpoints]\label{sg:endpoints}
Let $g$ have support $T\subset D_1$. Let $T_i=T\cap F_i$ partition $T$, where the $F_i$ are available sets. Write $T_i^+$ and $T_i^-$ for the positive and negative parts of $T_i$. Put
\[
 H(T)=\sum_x d_T(x)^2=k|T|+P(T),\qquad
 J_*=\sum_{i,x}d_{T_i^+}(x)d_{T_i^-}(x).
\]
Suppose, for some $m,K>0$, that
\begin{equation}\label{sg:three}
 |T|\ge m/2,\qquad H(T)\le Kkm,\qquad J_*\le km/16 .
\end{equation}
Then for at least $km/(16K)$ vertices $x\in D_1$ we have $A(g\one_{F_i})(x)\ne0$ for some $i$.
\end{lemma}
\begin{proof}
Count incidences from $T$ into $D_1$. For each $x\in D_1$ and $i$, discard the incidences from $T_i$ at $x$ if both signs occur. If there are $r,s\ge1$ of the two signs we discard $r+s\le2rs$. At least
\[
 (1-h^{-1/4})k|T|-2J_*\ge km/4
\]
incidences remain for large $h$. At every endpoint of a remaining incidence at least one masked sum has terms of just one sign and is nonzero. The sum of squared multiplicities is at most $H(T)$, so Cauchy--Schwarz gives at least $(km/4)^2/H(T)$ distinct endpoints.
\end{proof}

With one piece $F_1=V$ the lemma bounds $|\supp(Ag)\cap D_1|$. With several pieces we may choose $i$ after seeing the endpoint $x$.

How should we use this estimate? When $m$ is small compared with $h$, a successful step will leave many choices for the next step of the walk. When $m$ is comparable to $h$, the same lower bound gives a positive fraction of \emph{all} vertices as possible final pins. We first decide when to make this last test.

\subsection{How long should the walk be?}

One multiplication by $A$ can enlarge the support by a factor $k$. Each new pin neighborhood cuts the expected size by a factor $h$. We allow for losses by replacing $k$ by $\gamma k$ with $\gamma$ a small positive constant. To keep the intermediate sizes well below $h$, we stop at the first close approach to a power of $h$.

\begin{lemma}[Successive support sizes]\label{sg:scales}
Fix $0<\gamma<1$ and $L>2/\gamma$. There are integers $0=j_0\le j_1\le\cdots\le j_t$, $t=O(1+\log h)$, $j_t=O(\log n)$, such that, with $a_i=(\gamma k)^i/h^{j_i}$,
\[
 a_0=1,\qquad L<a_i<h/L\quad(0<i<t),\qquad h/L\le a_t\le Lh.
\]
Each increment $b=j_i-j_{i-1}$ satisfies $b\le\log_h k+O(1)$. In C we have $q\le b\le6$. In A and B we have $b\ge1$ except possibly when $t=1$, $b=0$, $k=O_{\gamma,L}(h)$. In B we also have $b\le6$.
\end{lemma}
\begin{proof}
Take the least $t>0$ for which $|t\log_h(\gamma k)-j|\le\log_h L$ for an integer $j$. Partition $[0,1)$ into $\lceil1/\log_h L\rceil$ equal intervals. Two of the fractional parts of $i\log_h(\gamma k)$, starting at $i=0$ and taking one more term than intervals, lie in the same interval. Subtracting proves the asserted bound on $t$. Take
\[
 j_i=\lfloor i\log_h(\gamma k)\rfloor\quad(0<i<t),\qquad j_t=j-1.
\]
Minimality gives the strict intermediate bounds. Subtracting one in $j_t$ puts the last size within a factor $L$ of $h$.

Since $\gamma k\ge\gamma(h-1)>h/L$ eventually, $j\ge1$. If $t=1$ and $j=1$, then $\gamma k\le Lh$. If $t>1$ we must have $\gamma k>Lh$. Thus in
\begin{equation}\label{sg:ratio}
 h^b=\gamma k a_{i-1}/a_i
\end{equation}
the right side exceeds one at every step in this case. In C it is at least $\gamma k/(Lh)>h^3$ for large $h$. For the upper bound it is at most $kh$, since $1\le a_{i-1}\le h$ and $a_i\ge1$. In B and C use $k\le h^5$. Finally $t(1+\log_h k)=O(\log n)$.
\end{proof}

\subsection{Sampling a signed vector}

For the rest of this construction suppose $u,v\in D_1$. At step $i$ let $a=a_{i-1}$, and let $f$ be the current vector with support $S\subset D_1$. Our induction hypotheses are
\begin{equation}\label{inv}
 |S|\le K_0a,\qquad |\supp(Af)\cap D_1|\ge 2\gamma ka .
\end{equation}
For $f=f_0$ and $u,v\in D_1$ the latter support has size at least $2(1-h^{-1/4})k-2\max(\lambda,\mu)=(2-o(1))k$. We take $K_0\ge2$.

The two inequalities in \eqref{inv} refer to consecutive stages of the walk. We control the number of starting points from above and the number of distinct surviving endpoints from below. This leaves room to discard entire cells when too many endpoints survive.

Restrict $Af$ to a union of cells in $D_1$, and denote its resulting support by $X$. In the first step take all of $D_1$. Thereafter add whole cells until $|X|$ first reaches $\gamma ka$. Each cell accounts for at most
\[
 e(S,B_\ell)\le2\eta k|S|\le2\eta K_0ka
\]
points of the support. Taking $2\eta K_0\le\gamma$ gives $\gamma ka\le |X|\le2\gamma ka$ after the first step. In particular $|X|\ge k$ throughout, since $a>L$ after the first step. Intersect the chosen union of cells with $R_b$, using $b=j_i-j_{i-1}$ fresh pins. Let $g$ denote the masked $Af$, with support $T=X\cap R_b$. Neither $X$ nor $T$ need be available. Only the chosen union of cells intersected with $R_b$ is used as a restriction. By \eqref{sg:ratio} the expected size $m$ of $T$ satisfies
\begin{equation}\label{sg:mean}
 a_i\le m=|X|h^{-b}\le (2/\gamma)a_i.
\end{equation}

We give the estimates conditionally on all earlier choices. In particular $X$ and the signs on $X$ are fixed. We first assume $b\ge1$.

\begin{lemma}[Size and repeated endpoints]\label{sg:moments}
For $|X|\ge k$ and $m\ge1$ there are constants $p_0>0$, $K_1\ge2$ independent of $\gamma,L,\eta$ such that with probability at least $p_0$,
\begin{equation}\label{size}
 m/2\le |T|\le K_1m .
\end{equation}
In A we have $\E P(T)/(km)=O(m/h)$. In B and C we have
\begin{align}
 \E e(T)&=(\lambda/n)^b e(X),\nonumber\\
 \frac{\E P(T)}{km}
 &\le O(m/h)+(\lambda/k)^{b+1}\frac{e(X)}{|X|}.\label{cost}
\end{align}
The last term is bounded by
\begin{equation}\label{cases}
 \begin{cases}
  O(m/h+kz^{q+2}) & b=q,\\
  O(|X|/n+z) & b\ge q+1 .
 \end{cases}
\end{equation}
In particular there is a constant $K_2$ independent of $\gamma,L,\eta$ such that $\E H(T)\le K_2km$ whenever $1\le m\le h$.
\end{lemma}
\begin{proof}
By Lemma~\ref{sample}, $\E|T|^2\le C_0m^2$ for a fixed $C_0$. Paley--Zygmund gives probability at least $1/(4C_0)$ for the lower bound in \eqref{size}. Markov's inequality gives the assertion with $K_1=8C_0$ and $p_0=1/(8C_0)$.

In A each pair of distinct points of $T$ has $O(k/h)$ common neighbors. In B and C this holds for nonedges. The contribution of these pairs, divided by $km$, is therefore $O(m/h)$ in expectation. An ordered edge of $X$ survives all $b$ pins with probability $(\lambda/n)^b$ and has $\lambda$ common neighbors. Since $m=|X|h^{-b}$, this gives \eqref{cost}. For $b=q$, use \eqref{mix} and $\rho=O(kz)$ to bound the last term by
\[
 O\bigl(z^{q+1}(mh^{q-1}+kz)\bigr)
 =O\bigl((m/h)h^qz^{q+1}+kz^{q+2}\bigr).
\]
For $b\ge q+1$ the corresponding bound is $O(kz^{q+2}(|X|/n+z))$. Now apply \eqref{bounds} and add $k\E|T|$ to $\E P(T)$.
\end{proof}

At an intermediate step $m/h\le2/(\gamma L)$. We can make this as small as needed. In B, however, $kz^3$ in \eqref{cases} need not be small. For this term we trace the two signs back one step.

If $(Af)(x)>0$ and $(Af)(y)<0$ for an edge $xy$, then $x$ has a neighbor with positive value in $f$ and $y$ has one with negative value. Call these neighbors predecessors of $x$ and $y$, respectively. These predecessors must be distinct. Thus each such edge occurs as the middle edge of a walk of length three between distinct members of $S$. We can bound the number of these walks directly from the parameters.

\begin{lemma}[Edges between the two signs]\label{sg:parents}
Let $X^+,X^-$ be the two signs on the restricted support of $Af$. Then
\[
 e(X^+,X^-)\le O(|S|^2 k^2/h).
\]
In B with $b=1$, the contribution of adjacent pairs to $\E J_* /(km)$ for one piece is at most
\begin{equation}\label{cross}
 \frac{\lambda(\lambda/n) O(|S|^2 k^2/h)}{km}
 =O\left(\left(\frac{k|S|}{|X|}\right)^2 hz^2\frac{m}{h}\right).
\end{equation}
\end{lemma}
\begin{proof}
Choose one predecessor of the same sign for each member of $X$. Distinct edges give distinct walks, since we can recover the edge from the middle step. For $x\ne y$, \eqref{basic} gives
\[
 (A^3)_{xy}=(k-\mu)A_{xy}+(\lambda-\mu)(A^2)_{xy}+k\mu
 =O(k+\lambda^2+k\mu)=O(k^2/h).
\]
Here $\lambda=O(k/\sqrt h)$ and $k\ge h-1$. Sum over the ordered parent pairs. For one pin, multiply by $\lambda/n$ for survival and by $\lambda$ for the number of common neighbors. Use $|X|=mh$ and $\lambda=O(kz)$ to obtain \eqref{cross}.
\end{proof}

\begin{lemma}[An intermediate step]\label{sg:advance}
The constants $\gamma,K_0,L,\eta$ can be chosen, in this order, so that at any step $i<t$ the vector $g$ satisfies \eqref{inv} at size $a_i$ with conditional probability at least $p_0/2$.
\end{lemma}
\begin{proof}
Take one piece. Two opposite signs contribute to $J_*$ once per common neighbor. Thus $J_*\le P(T)$, and nonedges contribute $O(m/h)$ to $\E J_* /(km)$. In A this treats all pairs. In B and C with $b\ge q+1$, use \eqref{cases} and
\[
 |X|/n\le 2/h\quad(i=1),\qquad |X|/n\le 2\gamma/L\quad(i>1).
\]
When $b=q$ in C, $kz^{q+2}=o(1)$. When $b=1$ in B, $k|S|/|X|\le K_0/\gamma$ and $hz^2\le1$, so \eqref{cross} applies. In all cases
\[
 \frac{\E J_*}{km}\le O_{\gamma,K_0}(1/L)+o(1).
\]

In A enlarge $K_2$ if necessary to include the deterministic bound in Lemma~\ref{sg:long} below. Set $K=8K_2/p_0$, choose $\gamma<1/(32K)$, then take $K_0\ge2K_1/\gamma$. Choose $L>2/\gamma$ so large that $\Prb(J_*>km/16)<p_0/4$ by Markov's inequality for large $h$. Take $\eta$ small enough for the whole-cell selection above. Since $m\le h$, the event $H(T)>Kkm$ has probability at most $p_0/8$. Thus \eqref{size} and \eqref{sg:three} hold together with probability at least $p_0/2$. Lemma~\ref{sg:endpoints} yields
\[
 |\supp(Ag)\cap D_1|\ge km/(16K)\ge2\gamma ka_i,\qquad
 |T|\le K_1m\le K_0a_i .
\]
The two bounds refer to the prescribed $a_i$. No error from a previous estimate of the support size enters them.
\end{proof}

\subsection{Choosing a final pin}

Now $m\asymp_{\gamma,L}h$, so even the contribution from nonedges can be large. Use the separate tests with $F_\ell=B_\ell$ in Lemma~\ref{sg:endpoints}. Opposite signs in different cells can no longer cancel one another in these tests.

\begin{lemma}[The last step]\label{sg:last}
In B pass to a subsequence on which $k/h^{3/2}$ tends to zero, infinity or a positive finite limit. Defer the positive finite limit to Section~\ref{boundary}. In all other cases, for sufficiently small $\eta$, with conditional probability bounded below by a positive constant the last step gives $\Omega_{\gamma,L}(n)$ vertices of $D_1$ at which some test is nonzero.
\end{lemma}
\begin{proof}
Put $X_\ell=X\cap B_\ell$, $T_\ell=T\cap B_\ell$, and
\[
 \xi=\max_\ell |X_\ell|/|X|\le 2\eta K_0/\gamma .
\]
First let $b\ge1$. By Lemma~\ref{sg:moments} and \eqref{sg:mean}, $\E H(T)=O_{\gamma,L}(km)$. If $b=q$ in B or C then $\gamma k\le |X|=mh^q=O_{\gamma,L}(h^{q+1})$. Thus the partition estimate in Lemma~\ref{sample} applies. The nonadjacent contribution to $\E J_* /(km)$ is at most
\[
 \frac{\mu}{km}\E\sum_\ell |T_\ell|^2
 \le O_{\gamma,L}(\xi)+o(1).
\]
In A the same argument with $\max(\lambda,\mu)$ treats all pairs.

For the adjacent contribution in B and C, replace $e(X)$ in \eqref{cost} by
\[
 \sum_\ell e(X_\ell)\le |X|\bigl(\xi |X|/h+\rho\bigr).
\]
The two bounds in \eqref{cases} become $O(\xi m/h+kz^{q+2})$ and $O(\xi |X|/n+z)$, respectively. Only $b=1$ in B needs more work. If $k/h^{3/2}\to0$, then $kz^3\le k/h^{3/2}\to0$. If $k/h^{3/2}\to\infty$, then $hz^2\le h/k^{2/3}\to0$. In this case \eqref{cross} bounds the adjacent contribution even without restricting to pairs in the same cell.

If $b=0$, then $t=1$, $k=O_{\gamma,L}(h)$, and $T=X$ is the support of the row difference restricted to $D_1$. Now $\sum_\ell |T_\ell|^2\le\xi m^2$ directly. There are at most $(A^3)_{uv}=O_{\gamma,L}(k)$ edges from the positive to the negative part. Their contribution to $J_*$ is $o(km)$ since $\lambda=o(k)$ and $m\asymp k$. Also each neighborhood induces a $\lambda$-regular graph, so
\[
 e(T)\le2k\lambda+2(A^3)_{uv},\qquad
 H(T)\le km+\mu m^2+\lambda e(T)=O_{\gamma,L}(km),
\]
using $\lambda^2=O_{\gamma,L}(k)$.

In either case choose a constant $K'$ so that $\Prb(H(T)>K'km)\le p_0/4$, then decrease $\eta$ until $\Prb(J_*>km/16)\le p_0/4$ for large $h$. The size bound \eqref{size} is automatic for $b=0$. Lemma~\ref{sg:endpoints} now gives the assertion since $km\asymp_{\gamma,L}n$.
\end{proof}

A fresh uniform pin lands at such an endpoint with probability bounded away from zero. \eqref{sg:test} then separates the pair.

\subsection{The boundary regime}\label{boundary}

Suppose we are in B with $k\asymp h^{3/2}$. Now $kz^3$ and $hz^2$ are both of constant order. We can still make \eqref{cross} small by arranging that $m/h$ is a small constant. To do this we choose a small fraction of the first sample by whole cells, before multiplying by $A$ again. This replaces the entire choice of scales.

Put $r=k/h\asymp\sqrt h$. Then $\mu\sim r$, $\lambda=O(h)$ and $d\asymp r$. For a vertex $x$ and a uniform pin $p$ write
\[
 Y_i(x,p)=|N(x)\cap N(p)\cap B_i|.
\]

\begin{lemma}\label{sg:roots}
Except for $O(\sqrt\eta)n$ vertices $x$ of $D_1$ we have, for sufficiently large $h$,
\[
 \E_p\sum_i Y_i(x,p)^2=O(\sqrt\eta\,r^2).
\]
The implied constants are independent of $\eta$.
\end{lemma}
\begin{proof}
For $x\in D_1$ write $W_i=N(x)\cap B_i$, so $|W_i|\le2\eta k$. Counting the diagonal, nonedges and edges gives
\[
 \E_p\sum_iY_i(x,p)^2
 \le r+\frac{\mu}{n}\sum_i |W_i|^2
       +\frac{\lambda}{n}\sum_i e(W_i).
\]
The middle term is $O(\eta r^2)$. To handle the last term, average over \emph{all} roots $x$. Each ordered edge within $B_i$ has exactly $\lambda$ common neighbors, whence
\[
 \frac1n\sum_x\sum_i e(N(x)\cap B_i)
 =\frac{\lambda}{n}\sum_i e(B_i)
 \le\lambda(\eta k+\rho).
\]
Since $\lambda^2k/n=O(r^2)$ and $\rho=o(k)$, the last term of the first display has average $O(\eta r^2)$ for fixed $\eta$ and large $h$. Apply Markov's inequality at $\sqrt\eta\,r^2$.
\end{proof}

Call the vertices satisfying this bound in $D_1$ eligible. The exceptional set is used only in the estimates. It need not be available.

\begin{lemma}\label{sg:boundary}
For each pair of distinct eligible vertices, two successive samples of one pin each give, with probability bounded below, a test nonzero at $\Omega(n)$ vertices of $D_1$.
\end{lemma}
\begin{proof}
Start with $Af_0$ on $D_1$ and restrict it to $N(p)$. Denote the result by $g$ and its support by $T$. With probability $1-o(1)$ the pin is distinct from and nonadjacent to both roots $u,v$. It then has exactly $\mu$ common neighbors with each. For either root the expected number lost through restriction to $D_1$ or cancellation with the other neighborhood is at most
\[
 (kh^{-1/4}+\lambda+\mu)/h=o(r).
\]
Thus $|T|=(2+o(1))r$ with probability tending to one. For completeness the unconditional edge expectation satisfies
\[
 \E e(T)\le (\lambda/n)\bigl(2k\lambda+2(A^3)_{uv}\bigr)=O(r^2).
\]
For one piece, the nonedge bound in Lemma~\ref{sg:moments} and \eqref{cross} give $\E J_*=o(kr)$, since here $m\sim2r$, $hz^2\le1$ and the parent set has size two.

Fix $0<\tau<1/4$, to be chosen before $\eta$. Since $|T\cap B_i|\le Y_i(u,p)+Y_i(v,p)$, Lemma~\ref{sg:roots} gives
\[
 \Prb\left(\max_i|T\cap B_i|>\tau r\right)
 \le O(\sqrt\eta/\tau^2).
\]
For $\eta$ small compared with $\tau$ we therefore have, with probability bounded below,
\[
 r\le |T|\le3r,\quad \max_i |T\cap B_i|\le\tau r,\quad
 J_*\le\tau kr/16.
\]
Keep whole cells up to the first time their intersection $S$ with $T$ reaches $\tau r$. Let $f$ be the restriction of $g$ to their union. Then $\tau r\le |S|\le2\tau r$ and the opposite-sign count can only decrease. Since $\lambda r=O(k)$ and $\mu r=O(k)$,
\[
 H(S)\le k|S|+(\mu+\lambda)|S|^2\le K_3 k|S|
\]
for $K_3$ independent of $\tau$. Apply Lemma~\ref{sg:endpoints} with $m=|S|$ and one piece. The support $X$ of $Af$ on $D_1$ satisfies
\[
 ck|S|\le |X|\le k|S|,\qquad c=1/(16K_3).
\]

Intersect $X$ with a second independent pin neighborhood. Now $|X|\ge k$ for large $h$, and the new mean satisfies
\[
 c\tau r^2\le m=|X|/h\le2\tau r^2 .
\]
Thus $m\asymp\tau h$ with comparison constants independent of $\tau$. For $\tau$ small we have $1\le m\le h$ and Lemma~\ref{sg:moments} gives \eqref{size} and the bound $K_2km$ on the expected $H$. Since $k|S|/|X|\le1/c$, \eqref{cross} and the nonedge estimate give $\E J_* /(km)=O(\tau)$ with a constant independent of $\tau$. Choose $\tau$ small enough that the probability of $J_*>km/16$ is at most $p_0/4$. With $K=8K_2/p_0$ the three inequalities \eqref{sg:three} then hold together with probability at least $p_0/2$. Lemma~\ref{sg:endpoints} gives $\Omega_\tau(n)$ endpoints.
\end{proof}

\subsection{A common list of pins}

Outside the boundary regime take every vertex of $D_1$ to be eligible. For a fixed eligible pair we read a list of independent uniform pins in order. If a trial fails, keep the old vector and try again with fresh pins. Once the last sample succeeds we keep the tests and retry only the final witness pin. Disregarded pins do no harm by \eqref{sg:test}.

In B and C each trial uses at most six pins. The two samples of Lemma~\ref{sg:boundary} can be treated as one trial. In A the number of pins per trial is bounded if $k\le n^{9/10}$, since then $\log_h k\le9$. In all these cases the conditional probability of success has a fixed positive lower bound. A step with $b=0$ uses no pins and succeeds deterministically.

It remains to consider the case in which the number of neighborhoods in one intersection can grow with $n$. Retrying an entire intersection would then make the cost of one failed trial unbounded. We keep the part of the intersection already obtained and check the effect of each new pin separately.

\begin{lemma}[One pin at a time]\label{sg:long}
In A with $k>n^{9/10}$ the intersections in each step can be taken one pin at a time, with conditional success probability at least $1/2$ per pin. After $b$ successful pins the required intermediate or terminal conclusion holds.
\end{lemma}
\begin{proof}
Retrying a whole intersection could cost too many pins. We control the total size at every individual intersection and, at the last scale, the sizes of the parts in the cells $B_i$.

Suppose the current set has size $s$ and the sizes of its parts form a vector $v$. Write $s',v'$ for the corresponding quantities after one new pin, and $M=s/h$. For two different points the probability of joint retention is $h^{-2}(1+O(n^{-1/20}))$ by \eqref{abs}. Summing the covariances, first over the set and then within its parts, gives
\[
 \E\bigl((s'-M)^2+\|v'-v/h\|_2^2\bigr)
 \le O(M+M^2n^{-1/20}).
\]
Accept the pin if both $|s'-M|$ and $\|v'-v/h\|_2$ are at most $C M(M^{-1/2}+n^{-1/40})$. For fixed large $C$ the probability of acceptance is at least $1/2$.

Put $m_j=|X|/h^j$ and let $s_j,v_j$ be the sizes after $j$ accepted pins. If $s_{j-1}/m_{j-1}\in[1/2,2]$, then $M\in[m_j/2,2m_j]$. Consequently both the change in $s_j/m_j$ and the Euclidean norm of the change in $v_j/m_j$ are at most $O(m_j^{-1/2}+n^{-1/40})$. The sum of these bounds is
\[
 O\left(\sum_{j=1}^b m_j^{-1/2}+b n^{-1/40}\right)
 =O(m^{-1/2})+o(1),
\]
since $m_b=m$, the first sum is geometric, and $b=O(\log n)$. Increase $L$ before fixing $\eta$ so this is less than $1/2$ at intermediate steps, where $m>L$. It is $o(1)$ at the last step. Induction from $s_0/m_0=1$ justifies the assumed interval throughout.

In particular $m/2\le s_b\le2m$. With $T$ the resulting support, $P(T)\le O(k/h)s_b^2$. At an intermediate step this gives $J_* /(km)=O(m/h)$, small enough by the choice of $L$, and $H(T)=O(km)$ with a constant independent of $\gamma,L,\eta$. At the last step
\[
 \|v_b/m\|_2^2\le \|v_0/|X|\|_2^2+o(1)
 \le 2\eta K_0/\gamma+o(1).
\]
Now $J_*\le O(k/h)\|v_b\|_2^2$ and $H(T)=O_{\gamma,L}(km)$. Thus the same applications of Lemma~\ref{sg:endpoints} go through.
\end{proof}

\begin{proof}[Conclusion of the proof of Theorem~\ref{ir}]
For a fixed eligible pair, Lemma~\ref{sg:scales} bounds both the number of steps and the total number of pins in their successful intersections by $O(\log n)$. Thus even when we take the intersections one pin at a time, $O(\log n)$ successes suffice, including the final witness. Give each trial a block of the same bounded number of independent uniform pins and ignore any unused entries. By Lemma~\ref{common:trials} one list of $O(\log n)$ pins works for every eligible pair. Different pairs may use different blocks and different unions of cells.

Let $U$ be the union of the remaining nonsingleton cells. Each contains at most one eligible vertex, so $|U|$ is at most twice the number of ineligible vertices. This gives $|U|=o(n)$ outside the boundary regime and $|U|\le O(\sqrt\eta)n+o(n)$ there. Each $x\in U$ has a different vertex in its cell with exactly the same neighbors outside $U$, by equitability on singleton cells. Thus if $U\ne\varnothing$,
\[
 k-\max(\lambda,\mu)\le e(U)/|U|\le k|U|/n+\rho
\]
by \eqref{mix}. The left side is $(1-o(1))k$ and the right side is less than $k/2$ for small fixed $\eta$ and large $h$. Hence refinement is discrete. Including the pins of Lemma~\ref{small} we have used $O(\log n)$ pins, contradicting the assumed divergence on our subsequence.
\end{proof}
\section{The geometric case and the degree reduction}\label{geometry}

Theorem~\ref{ir} gives the desired conclusion at the sparse end provided $\lambda=O(k/\sqrt h)$. What happens if an edge has many more common neighbors? In this regime the graph comes from an incidence structure. We shall first recover its lines from the graph, and then explain how to use the lines to distinguish its vertices.

\subsection{Recognizing a line}\label{transfer}

In a partial geometry $\mathrm{pg}(s,t,\alpha)$ there are $s+1$ points on a line and $r=t+1$ lines through a point. Two distinct points lie on at most one common line. Given a point off a line, exactly $\alpha$ lines through the point meet the given line. The parameters $s,t,\alpha$ are positive. The point graph joins distinct collinear points.

Write $m$ for the number of lines. Counting incidences gives
\begin{equation}\label{geo:counts}
\begin{aligned}
 m&=r(st+\alpha)/\alpha, & n&=(s+1)(st+\alpha)/\alpha,\\
 k&=sr, & \lambda&=s-1+(r-1)(\alpha-1),\qquad \mu=r\alpha.
\end{aligned}
\end{equation}
Indeed, the $r$ lines through a point $p$ contain $sr$ other points, each on $t$ further lines. Each line missing $p$ is counted $\alpha$ times, giving $(m-r)\alpha=srt$. Now $nr=m(s+1)$. For adjacent $p,q$, their common line supplies $s-1$ common neighbors and every other line through $p$ supplies $\alpha-1$. For nonadjacent $p,q$ each line through $p$ supplies $\alpha$.

Write $N[a]=N(a)\cup\{a\}$. Here we meet again the triple intersection from \eqref{eq:triple_probe}, this time with closed neighborhoods.

\begin{lemma}[Recognizing a line from two points]\label{geo:recognize}
Suppose $s+1>r^2+r$. Given two distinct points $a,b$ on a line, a point $c$ belongs to that line if and only if
\[
 |N[a]\cap N[b]\cap N[c]|>r^2+r.
\]
\end{lemma}
\begin{proof}
If $c$ belongs to the line, the intersection contains all $s+1$ points on it. Otherwise at most $\alpha\le r$ points on the line belong to the intersection. A common neighbor of $a,b$ off their line determines a pair of other lines, one through each of $a,b$. There are at most $(r-1)^2$ such pairs and each accounts for at most one point.
\end{proof}

We can thus prescribe a line by prescribing two points on it. Moreover, every line has the same number $s(s+1)$ of ordered representatives. To count lines with a given property we may count their representatives and divide by this number, provided the property is independent of the representative.

We spell out how to do this in counting logic, since we will use the same observation for longer tuples. Let $c_j$ be the number of first coordinates admitting exactly $j$ second coordinates. The total number of pairs is $\sum_{j=0}^n jc_j$. A prescribed value of this sum can be tested by a disjunction over the finitely many histograms giving that value. Each histogram requires only nested counting quantifiers. Applying this argument successively counts tuples of any fixed length. It also permits numerical tests on a finite collection of joint counts. The length of the formula may depend on $G$.

There are two particularly useful values of $\alpha$. If $\alpha=r$, all lines through a point off a given line meet it. If $\alpha=r-1$, exactly one misses it. We shall see that this difference leads to two quite different ways of choosing the pins.

\subsection{The two incidence structures}

\begin{lemma}\label{geo:two}
Suppose $s/r^2\to\infty$ along a sequence of partial geometries with $\alpha\in\{r-1,r\}$. For $r\ge3$ the point graphs have bounded $\mathcal B$. For $r=2$ they are graphic.
\end{lemma}
\begin{proof}
We may use Lemma~\ref{geo:recognize} for all sufficiently large graphs of the sequence.

\topic{Case 1. $\alpha=r$.}
Every two lines meet. Otherwise, through a point of one of two disjoint lines there would be at most $r-1$ lines meeting the other. Interchanging points and lines gives a Steiner $2$-design on $m=(r-1)(s+1)+1$ points with blocks of size $r$. Two design points determine a unique block because two original lines have a unique intersection.

For $r\ge3$ the resulting design is nontrivial for large $s$. By the theorem of Babai and Wilmes \cite{bwdesign}, in the incidence refinement formulation of \cite[Sections~3.1--3.2 and Theorem~4.2.1]{wilmes}, individualizing $O(\log m)$ design points makes the refinement discrete. A round counts incident objects of each color on the opposite side. The preceding histogram argument expresses each round on the original graph, reusing the bound variables in each nested color formula. Each individualized design point costs two pins. Since $m\le n(n-1)$, their total number is $O(\log n)$. The original vertices are the blocks, so we obtain individual definitions for them.

\topic{Case 2. $\alpha=r-1$.}
Through each point outside a line there is exactly one line disjoint from it. Two distinct lines disjoint from the same line therefore cannot meet. Equality or disjointness is an equivalence relation, with one line from each class through every point. There are $r$ parallel classes.

For $r\ge3$ select three classes by naming three lines through a point. Call their lines rows, columns and symbols. Any two lines from distinct classes meet, and their intersection determines a unique line of the third class. This gives a Latin square of order $s+1$.

Starting with the three prescribed lines, close under this third-line operation. At closure the three sets of known lines have equal size, since a fixed row gives an injection from the known columns to the known symbols and conversely, and similarly for a fixed column. They form a subsquare. If its order is $a<s+1$, prescribe a row outside it. Its intersections with the $a$ known columns give $a$ distinct symbols, none previously known, since each old column already contains all the old symbols in the old rows. Closing again at least doubles the order. After $O(\log n)$ pins all rows and columns are individually defined, hence so is each point.

To define a newly obtained line, quantify representatives of the two input lines and require incidence at their intersection and membership in the specified third class. In the subformula for either input, only its own representative and the pins need remain free. Thus the same bounded supply of variable names suffices at every depth.

When $r=2$ the design in the first case consists of all pairs, and the second case gives an ordinary square grid. Their point graphs are triangular and square lattice graphs, respectively.
\end{proof}

\subsection{When does the graph have this structure?}

\begin{lemma}\label{geo:large}
If $h\to\infty$ and $\lambda\sqrt h/k\to\infty$ along a sequence of primitive strongly regular graphs, the hypotheses of Lemma~\ref{geo:two} hold eventually for their underlying geometries.
\end{lemma}
\begin{proof}
By \eqref{basic}, $\mu=O(k/h)$, so $\lambda/\mu\to\infty$ and $\lambda^2/(k\mu)\to\infty$. The restricted eigenvalues are integers. Otherwise the two roots of the monic integral quadratic from \eqref{basic} would be irrational conjugates of equal multiplicity, and the trace would give $\lambda-\mu=-2k/(n-1)$.

Write the roots as $\theta,-r$ with $\theta>0$. We have $r>1$, since otherwise $A+I$ would be a Gram matrix of unit vectors coinciding along all edges, forcing the connected graph to be complete. Now
\[
 \theta=\lambda-\mu+r,\qquad r\theta=k-\mu,\qquad
 \frac{\lambda}{r\mu}\ge\frac{\lambda(\lambda-\mu)}{k\mu}\longrightarrow\infty .
\]
Appendix~\ref{directgeo} gives a direct proof of this lemma. Here we use the threshold in Theorem~1.3 of Koolen, Lv, Markowsky and Park \cite{klmp}, namely
\[
 \frac83r(\mu-1)-\frac23\mu+3r-\frac{10}3=O(r\mu).
\]
Eventually $\lambda$ exceeds it. Their theorem gives a partial geometry with $\alpha=r$ or $\alpha=r-1$, and $\mu=r^2$ or $r(r-1)$, respectively. Hence $\lambda/r^2\to\infty$, and \eqref{geo:counts} gives $s/r^2\to\infty$.
\end{proof}

\begin{proof}[Proof of Theorem~\ref{main}]
For $k\ge C^{-1}n^{21/26}$ we have $k\ge C^{-26/5}h^{21/5}$. Up to $h^5$ use \eqref{C}. Above $h^5$, \eqref{abs} gives $\rho=O(k/h)$ and hence \eqref{A}.

Suppose now that $\mathcal B(G)\to\infty$ on a sequence with $k\le Cn^{3/5}$, or equivalently $k\le C^{5/2}h^{3/2}$. We must have $h\to\infty$. If $\lambda=O(k/\sqrt h)$ on a subsequence then $\lambda=O(k^{2/3})$ there as well, so \eqref{B} applies. Otherwise $\lambda\sqrt h/k\to\infty$. Lemma~\ref{geo:large} applies, and $r=2$ is excluded by the nongraphic hypothesis. Lemma~\ref{geo:two} now contradicts the divergence of $\mathcal B(G)$.
\end{proof}

\subsection{A parameter extension inside the interval}
A useful feature of the proof is that the exponent four in case C is not essential. In the following statement all asymptotic conditions concern a sequence with $h\to\infty$.

\begin{corollary}\label{param}
Fix $j\in\{2,3,4\}$. For primitive strongly regular graphs, the individualization conclusion holds if
\[
 h^j=o(k),\quad k=O(h^{j+1}),\quad
 \lambda=O(k h^{-j/(j+1)}),\quad
 \lambda=o(k^{(j+1)/(j+2)}).
\]
\end{corollary}
\begin{proof}
Use the argument of case C with $q=j$ and $z=\max(1/h,\lambda/k)$. Then $\rho=O(kz)$ since $k\gg h^2$. The two assumptions on $\lambda$ give, respectively, the first and second bounds below. The last follows from $k=O(h^{q+1})$.
\[
 h^qz^{q+1}=O(1),\qquad kz^{q+2}=o(1),\qquad kz/h^{q+1}=O(z)=o(1).
\]
Thus \eqref{bounds} holds, with a strict improvement in the middle estimate.

It remains to check the places where we used the value $q=4$. The number of sampled neighborhoods in each step of both constructions is at least $q$ since $k/h^q\to\infty$, and at most six since $k=O(h^{q+1})$. For the partition part of Lemma~\ref{sample}, $kz^{q+1}\le h k z^{q+2}=o(h)$. The independent-copy degree loss at $b=q$ is negligible because $k z^2/h^q=O(hz^2)=o(1)$. Finally the second term of the first line of \eqref{cases} tends to zero, so no boundary argument is needed. These are all the uses of the specific bounds in case C.
\end{proof}

For instance at $k\asymp h^{5/2}$ this admits $\lambda=O(k/h^{2/3})$. Such a bound permits $\lambda/k^{2/3}$ to grow. This is a sufficient parameter condition and makes no assertion about realization of the limiting parameter ratios.
\section{A criterion for distinguishing vertices by restricted walks}\label{new}

What did we need from a random neighborhood in Section~\ref{walks}? Its density told us how far the support would shrink. The probability that it contained two given vertices controlled the loss due to cancellation. These two probabilities were tied to one another by the parameters of the graph. In the remaining cases we shall obtain more freedom by using level sets of functions constructed from several pins.

\subsection{The remaining parameters}

Suppose Theorem~\ref{universal} fails. Choose nontrivial, nongraphic graphs with $\mathcal B(G)\to\infty$, taking the smaller-degree orientation throughout. We may pass to subsequences at will. In particular, a bound on $\mathcal B(G)$ depending on the limiting exponents of a subsequence will suffice for a contradiction.

By Theorem~\ref{main},
\[
 h\to\infty,\qquad k/h^{3/2}\to\infty,\qquad k/h^{21/5}\to0 .
\]
Indeed $k/n^{3/5}=(k/h^{3/2})^{2/5}$ and $k/n^{21/26}=(k/h^{21/5})^{5/26}$. Also $\lambda=O(k/\sqrt h)$, since on any subsequence with $\lambda\sqrt h/k\to\infty$ Lemmas~\ref{geo:large} and~\ref{geo:two} apply without a degree restriction. Condition~\eqref{A} forces $\lambda h/k\to\infty$. We also have $\lambda/k^{2/3}\to\infty$, by \eqref{B} for $k\le h^3$ and by $k^{1/3}/h>1$ otherwise.

Taking limits of logarithms to base $h$, we may now suppose
\begin{equation}\label{walk:limits}
 k=h^{x+o(1)},\qquad z=\lambda/k=h^{-y+o(1)},\qquad
 \tfrac32\le x\le\tfrac{21}5,\quad \tfrac12\le y\le x/3,\quad y<1 .
\end{equation}
Only $y\le1$ follows immediately. If $y=1$, then $x\ge3$. Choose the least $j\in\{2,3,4\}$ for which $k/h^{j+1}$ stays bounded on a subsequence. Such a $j$ exists since $x<5$. On that subsequence $k/h^j\to\infty$, by minimality for $j>2$ and by $x\ge3$ for $j=2$. Now $1>j/(j+1)$ and $1>x/(j+2)$, so both bounds on $\lambda$ in Corollary~\ref{param} hold. This is a contradiction.

Put $R=h^y$. Write $L_h$ for an upper bound of the form $h^{o(1)}$, allowed to increase from one occurrence to the next. We shall use
\begin{equation}\label{walk:cubic}
 \mu\sim k/h,\qquad \rho\sim\lambda,\qquad
 (A^3)_{uu}=k\lambda,\qquad (A^3)_{uw}=O(k^2/h)\quad(u\ne w).
\end{equation}
Indeed \eqref{basic} gives the first estimate. The restricted eigenvalues have sum $\lambda-\mu\sim\lambda$ and product $\mu-k$, with $\sqrt{k}=o(\lambda)$. For the last two estimates multiply \eqref{basic} by $A$. Off the diagonal we obtain $O(k+\lambda^2+k\mu)=O(k^2/h)$. Here we use the bound $\lambda=O(k/\sqrt h)$ established above, which holds even when $y=1/2$.

\subsection{Extracting masks from moments}

We use random functions $V=(V_u)_{u\in V(G)}$ with nonnegative entries and write $\overline V=n^{-1}\sum_u V_u$. The randomness comes from a uniform ordered tuple of bounded length in a definable domain. The domain and the level sets of the function have counting formulas with a bounded number of variables, the tuple coordinates serving as parameters for the level sets. For each numerical value $d$ one formula in the free root and tuple variables must express $V_u=d$ simultaneously for all admissible tuples. All numerical choices may depend on the graph. No auxiliary ordering of the vertices is available. In particular automorphisms preserve the domain and carry the function of a tuple to the function of its image.

We can impose numerical tests on histograms of values by finite disjunctions, as in Section~\ref{transfer}. Conditioning on such a test simply restricts the tuple domain. The entire tuple is charged to the pin count, including coordinates that serve only in sampling. A change of measure used to \emph{find} a numerical interval need not be implemented by a sample.

Why introduce weights if we only intend to use sets? Consider first a uniformly chosen set $U$ of size $tn$ with $0<t\le1$ and give each of its points weight $1/t$. For $V=\one_U/t$ we have
\[
 \overline V=1,\qquad \E V_u=1,\qquad \E V_u^2=1/t,\qquad
 \E V_uV_w=\frac{tn-1}{t(n-1)}\le1\quad(u\ne w).
\]
Thus the second moment at one vertex grows as the set gets smaller, while the mixed moment at two distinct vertices stays bounded. A uniform set of this size may be very expensive to specify by pins. We ask for a function that satisfies just the following estimates and whose level sets we can specify cheaply.

\begin{lemma}[Moment criterion]\label{usable}
On the sequence above, let $0<a_-\le a_+\le\min(y,x-1)$ be fixed. Suppose a random function as above satisfies, for a fixed $c>0$,
\begin{align*}
 \E\overline V&\ge c,&
 \E[(\overline V)^2]&\le L_h,&
 \max_u\E V_u&\le L_h,\\
 \max_{u\ne w}\E V_uV_w&\le L_h,&
 \max_u\E V_u^2&\le L_h h^{a_+},&
 \E|\supp V|/n&\le L_h h^{-a_-}.
\end{align*}
Then $\mathcal B(G)$ is bounded on a subsequence, contradicting its divergence.
\end{lemma}

Here is how we will use the hypotheses. First we look for a range of values $[D,2D)$ that carries a substantial part of the mass. For the set $U=\{u:D\le V_u<2D\}$ we have $\one_U(u)\le V_u/D$, and hence $\one_U(u)\one_U(w)\le V_uV_w/D^2$. This explains why the mixed moment appears separately in the criterion.

A single such set need not have the density we want at every step. Intersecting independent copies gives several densities to choose from. We then choose a sequence of restrictions that leaves exactly one nonzero entry at the last step. The proof of the criterion occupies the rest of the section.

\begin{lemma}[Masks of several sizes]\label{walk:extract}
Under the hypotheses of Lemma~\ref{usable}, after passage to a subsequence there is an $a\in[a_-,a_+]$ with the following property. For each positive integer $j$ with $x-ja>0$ there is a random mask $B_j$ and a deterministic $t_j=h^{-ja+o(1)}$ such that
\begin{equation}\label{binpair}
 nt_j\le |B_j|\le2nt_j,\qquad
 \Prb(u\in B_j)\le L_h t_j,\qquad
 \Prb(u,w\in B_j)\le L_h t_j^2\quad(u\ne w).
\end{equation}
Each mask has a uniform tuple representation of the kind just described.
\end{lemma}

\begin{proof}
Choose $T=h^{a_++o(1)}$ so large that $\max_u\E V_u^2/T\le c/4$. Discard entries above $T$ and below $c/4$. Together these cost at most $c/2$ in expected average. Group the remaining entries in intervals $[D,2D)\cap[c/4,T]$, starting at $D=c/4$ and doubling. In each outcome drop any group of relative size less than $c/(32T)$. Since $\sum D\le2T$, this costs at most $c/8$ in that outcome.

For each retained group record the dyadic interval $[t,2t)$ containing its relative size, starting at $c/(32T)$. There are $O((\log h)^2)$ choices of $(D,t)$. On the event for a given choice its contribution to the average lies between $Dt$ and $4Dt$. Summing expectations shows that for some choice, with event $H$ of probability $p$,
\[
 h^{-o(1)}\le pDt\le\E[\overline V\one_H]
             \le\big(p\,\E[(\overline V)^2]\big)^{1/2}.
\]
Thus $p\ge h^{-o(1)}$. Also $pt\le \E|\supp V|/n$. Since $t\ge c/(32T)$, a subsequence gives $t=h^{-a+o(1)}$ with $a_-\le a\le a_+$.

Condition on $H$ and take the group as $B_1$, with $t_1=t$. The marginal and pair probabilities are at most $L_h/(pD)$ and $L_h/(pD^2)$, respectively, by the first and mixed moments. These satisfy \eqref{binpair} since $1/(pD)\le L_ht$ and $1/(pD^2)=p/(pD)^2$.

For $j>1$ intersect $j$ independent copies of $B_1$ and let $Q$ be the relative size of the intersection. By convexity applied to the marginal probabilities, and then by independence and \eqref{binpair},
\[
 t_1^j\le \E Q\le L_h t_1^j,\qquad
 \E Q^2\le L_h(t_1^{2j}+t_1^j/n).
\]
Here $kt_1^j=h^{x-ja+o(1)}$ grows as a positive power of $h$. Hence $\Prb(Q\ge t_1^j/2)\ge 1/L_h$ by Paley--Zygmund. By Markov's inequality we can impose $Q\le L_ht_1^j$ as well, increasing $L_h$ so as to lose at most half this probability. Some dyadic interval $[t_j,2t_j)$ in this range has probability at least $1/L_h$ after another increase. Condition on it. The marginal and pair bounds before conditioning were at most $L_ht_1^j$ and $L_ht_1^{2j}$, which gives \eqref{binpair}. All the intersections and size tests use boundedly many variables since there are only finitely many eligible indices $j$.
\end{proof}

\subsection{Choosing the rates and the final target}\label{rates}

Think of a support of size $s$ whose vertices have nearly $ks$ distinct neighbors. Multiplication by $A$ followed by restriction to $B_j$ suggests a new size $kt_js$. If we also restrict to the neighborhood of an independent uniform pin, the suggested size is $r_js$, where
\[
                         r_j=kt_j/h .
\]

We call these factors \emph{rates}. A bounded number of independent samples will let us increase a target by a constant factor. Our aim is to keep the intermediate sizes well above one and well below $h$, then to use a single sample with a small positive expected number of hits.

Let us work backwards from the last test. If the support just before this test has size $s_*$ and the last rate is $r_\ell$, we want $r_\ell s_*$ to be a small positive constant. Then a first moment of this order can dominate the cost of two or more hits, as in \eqref{first:one}. This determines $s_*$ once we choose $\ell$. At the other end we start with just two vertices. We choose the first mask so that their neighborhoods leave a growing number of points, still well below $h$.

Choose the unique integer $i$ with $0<b=x-ia\le a$. Let $\ell$ be the least positive integer with $G_*=x-1-\ell a<0$, so $-a\le G_*<0$. Initialization uses $B_i$ alone and the last test uses $B_\ell$ with a fresh pin. The initial target and the input target for the last test are
\[
                    s_0=B_*kt_i,\qquad s_*=(B_0r_\ell)^{-1}.
\]
Here $B_*,B_0$ are large constants to be fixed below. The last test always uses $r_\ell$, even when this rate is used earlier as well.

\topic{When should we omit the extra pin?}
Suppose $x=2$ and $a=y=1/2$. The first three rates with an extra pin are $h^{1/2+o(1)},h^{o(1)},h^{-1/2+o(1)}$. We need the exponent of a rate with that pin to be strictly below $1/2$. If the middle rate tends to zero, neither of the last two rates increases a support by a fixed factor, even after multiplication by a fixed constant. Omitting the extra pin at index three gives the rate $kt_3=h^{1/2+o(1)}$. The estimates for steps without the extra pin will only require $b<2y$. This is why the distinction between the two kinds of steps matters.

We must get from $s_0$ to $s_*$ without leaving the interval in which we can control cancellations. We shall use two multipliers, one for increasing the size and one for decreasing it. Their ratio will determine the width of the interval on a logarithmic scale.

\begin{lemma}[Two intermediate rates]\label{walk:rates}
After passage to a subsequence one can choose rates $f=h^{F+o(1)}$, $g=h^{G+o(1)}$ with
\[
 F\ge0,\qquad G\le0,\qquad F-G=a,\qquad
 \liminf f>0,\qquad g\to0 .
\]
Each of $f,g,r_\ell$ that uses an extra pin has exponent strictly less than $3y-1$. The only rate used without an extra pin is $kt_i$, with exponent $b<2y$. All mask indices used here satisfy $x-ja>0$.
\end{lemma}

\begin{proof}
Since $a\le x-1$, we have $\ell\ge2$. If $(x-1)/a$ is not integral, take $f=r_{\ell-1}$ and $g=r_\ell$. Then $0<F<a$ and $G=F-a<0$.

Otherwise write $m=(x-1)/a=\ell-1$ and $w=r_m=h^{o(1)}$. On a subsequence either $w$ is bounded below by a positive constant or $w\to0$. In the first case take $f=w$ and $g=r_\ell$, with exponents $0,-a$. In the second case take $g=w$ and, ordinarily, $f=r_{m-1}$, with exponents $G=0$ and $F=a$.

The exception in this second case is $a=y=1/2$. A rate of exponent $a$ using an extra pin would give equality in $F<3y-1$. Instead take $f=kt_i$. Since $x=1+m/2$, we have $b=1/2=a$. This exception also covers $m=1$, for then $x=1+a$, $a\le x/3$ and $x\ge3/2$ force $a=1/2=y$.

The exponent $E$ of each selected rate with an extra pin satisfies $E\le a\le y\le 3y-1$. Equality $E=3y-1$ would require $E=a=y=1/2$. Only the integral branch with $w\to0$ could use $E=a$, and in that situation we omitted the pin when $a=y=1/2$. Also $b\le a\le y<2y$. Finally $x-\ell a=1+G_*\ge1-a>0$, and $x-ia=b>0$.
\end{proof}

Choose $\sigma>0$ so that $10\sigma$ is smaller than each of
\[
 b,\quad -G_*,\quad 1-a,\quad 2y-b,\quad
 3y-1-E\quad\text{for each selected rate of exponent $E$ with an extra pin}.
\]
We shall see the last two margins in the estimates for internal edges.

To see the point of using two rates, put $L=\log(f/g)$. On the logarithmic scale the two possible increments $\log(Bf)$ and $\log(Bg)$ differ by exactly $L$. We can therefore stay in an interval of length $L$ by taking the smaller increment whenever the larger one would carry us past its upper end. We still have to arrange for the last step to end at the prescribed value. This is where the freedom to choose $B$ enters.

\begin{lemma}[Prescribed endpoints]\label{walk:targets}
For any fixed $B_*>0$ and any sufficiently large fixed $B_0$, there exist $B\in[B_0,eB_0]$, an integer $J=O(\log h)$ and targets $s_0,\ldots,s_J$ satisfying
\begin{equation}\label{bandwalk}
 s_J=s_*,\qquad h^{3\sigma}\le s_j\le h^{1-6\sigma},
 \qquad s_{j+1}/s_j\in\{Bf,Bg\}\quad(0\le j<J),
\end{equation}
where the size bounds include both endpoints.
\end{lemma}

\begin{proof}
Take $B_0$ large enough that $B_0 f>1$ eventually. Then $eB_0 g<1$ for large $h$. Use natural logarithms and put $L=\log(f/g)$, $J=\lceil L\rceil+2$. We have $L/\log h\to a$. Choose $B\in[B_0,eB_0]$ so that
\[
                 \log s_0+J\log(Bf)-\log s_*\in L\mathbb Z .
\]
This is possible since the left side varies continuously over an interval of length $J>L$.

Represent $\log s_0+j\log(Bf)$ modulo $L$ in the interval
\[
                     [3\sigma\log h,\ 3\sigma\log h+L)
\]
and exponentiate to obtain $s_j$. Both prescribed endpoint logarithms belong to this interval for large $h$, since their limiting exponents $b,-G_*$ lie in $(10\sigma,a]$. The upper end of the interval is less than $(1-6\sigma)\log h$. Finally $0<\log(Bf)<L$, so a step adds either $\log(Bf)$ or $\log(Bf)-L=\log(Bg)$. This proves \eqref{bandwalk}.
\end{proof}

The real number $B$ controls only the targets. We shall realize them to within a factor of two using whole samples. In particular a rate $w\to0$ of exponent zero can serve for many downward steps between upward steps.

\subsection{A common set of good vertices}

Even a mask distribution with small pair probabilities might miss the entire neighborhood of a particular vertex. We need uniform estimates on the vertices where the walk is allowed to start and continue.

For each positive integer $j$ with $ja<x$, fix one law for $B_j$ supplied by Lemma~\ref{walk:extract}. We use this finite family throughout the remainder of the proof of Lemma~\ref{usable}.

\begin{lemma}[Common core]\label{walk:core}
There is a set $D$ of $(1-o(1))n$ vertices, definable with boundedly many variables and no pins, with the following property. For each law in this family, write $U=B_j$ and $t=t_j$. For every $u\in D$ we have $\E d_U(u)\le3kt$ and
\begin{equation}\label{typwalk}
          \Prb\big(kt/4\le d_{U\cap D}(u)\le3kt\big)\ge0.998 .
\end{equation}
\end{lemma}

\begin{proof}
First average over the choice of the root $u$. By \eqref{binpair}, $\E e(U)\le L_ht^2nk$. Expanding the square by \eqref{basic} gives
\begin{align*}
 \left\|A\one_U-\frac{k|U|}{n}\one\right\|_2^2
   &=(k-\mu)|U|+(\lambda-\mu)e(U)+(\mu-k^2/n)|U|^2,\\
 \E\left\|A\one_U-\frac{k|U|}{n}\one\right\|_2^2
   &\le2knt+\lambda\E e(U)+O(k^2nt^2/h).
\end{align*}
Here $\mu\le(k^2/n)(1+O(1/h))$ by \eqref{basic}. On dividing by $n(kt)^2$ we obtain $O((kt)^{-1}+L_h/R)$, which tends to zero as a fixed power of $h$ since $x-ja>0$.

Delete a root $u$ if for some law we have either
\[
 \E\left|d_U(u)-k|U|/n\right|>kt/10\qquad\text{or}\qquad
 \Prb\big(d_U(u)\notin[kt/2,3kt]\big)>10^{-3}.
\]
Since $k|U|/n\in[kt,2kt]$, either test implies that the expected squared deviation at $u$ is at least a fixed multiple of $(kt)^2$. There are only finitely many laws, so the initial deleted set $Z_0$ has size at most $h^{-c_2}n$ for some $c_2>0$. For every surviving root, the first test gives $\E d_U(u)\le3kt$.

We must control the loss of neighbors to the deleted set itself. With $Z$ denoting the current deleted set, delete in parallel all remaining roots $u$ with
\[
                   \E d_{U\cap Z}(u)>10^{-4}kt
\]
for at least one law. Iterate until no more deletions occur.

If $Z_0$ is empty the process stops at once. Otherwise suppose the number deleted first reaches or exceeds $2|Z_0|$. For this estimate alone, take just enough vertices of that last round to form a set $Z$ of exactly $2|Z_0|$ deleted vertices. Every $u\in Z\setminus Z_0$ failed a test against a subset of $Z$. Summing its cost, and using the marginal bounds and \eqref{mix}, gives
\[
 10^{-4}k|Z|/2
 \le\sum_j\frac1{t_j}\sum_{u\in Z\setminus Z_0}\E d_{B_j\cap Z}(u)
 \le L_he(Z)
 \le L_h k|Z|\big(|Z|/n+1/R\big).
\]
We absorbed the finite number of laws and the factor in $\rho/k\le L_h/R$ into $L_h$. The right side is $o(k|Z|)$, a contradiction.

Let $D$ be the surviving set in the actual parallel process. For $u\in D$, Markov's inequality gives $\Prb(d_{U\setminus D}(u)>kt/4)\le4\cdot10^{-4}$. Together with the second initial test this proves \eqref{typwalk}.

Finally, for each fixed root, count admissible generating tuples according to $|U|$ and $d_U(u)$. The resulting histogram determines both initial tests, including the expected absolute deviation. To count tuples, count the last coordinates for each prefix, then count prefixes with each possible count, and continue as in Section~\ref{transfer}. The same argument with $d_{U\cap Z}(u)$ gives the subsequent tests. In each occurrence of the preceding unary predicate for $Z$ only its argument must remain free, so other variable names can be reused. Thus the number of names is bounded independently of the number of rounds. Parallel deletion also makes $D$ invariant under all automorphisms.
\end{proof}

\subsection{One step of the signed walk}

For a set $H$ write $D_H$ for the diagonal matrix with diagonal $\one_H$. Start with $F_0=e_u-e_w$ for distinct $u,w\in D$. Each step replaces a vector $F$ by $D_H AF$. The mask $H$ is contained in $D$. Write $S=\supp F$, $s=|S|$. After initialization, at target $s_d$ we require
\begin{equation}\label{invarwalk}
             S\subseteq D,\qquad s_d\le s\le2s_d,\qquad
                         e(S)/s\le Rh^{-2\sigma}.
\end{equation}
For the initial pair $s=2$ the last inequality also holds. To see why we impose it, divide \eqref{pairs} by $ks$. The proportion of incidences that can be lost by discarding all endpoints with more than one predecessor is at most
\[
 \frac{P(S)}{ks}\le\frac{\mu s}{k}+\frac{\lambda}{k}\frac{e(S)}s
 \le O(s/h)+h^{-2\sigma+o(1)}.
\]
The upper bound $s\le 2s_d$ and \eqref{bandwalk} control the first term. The degree condition in \eqref{invarwalk} controls the second. We must still check that sufficiently many of the endpoints with a unique predecessor lie in a random mask.

All estimates below hold conditionally on the current vector. We always use samples independent of the past. In particular the constants do not depend on the signs or magnitudes of the nonzero entries of $F$.

\begin{lemma}[Neighbors with a unique parent]\label{walk:neighbors}
Let $F$ be the initial vector or satisfy \eqref{invarwalk}. For one of the mask laws write $U=B_j$, $t=t_j$ and put
\[
                 X=\supp(D_{U\cap D}AF),\qquad M=kts .
\]
There are constants $c_3,C_3>0$ such that with probability at least $0.9$ we have
\begin{equation}\label{Xgood}
                           c_3M\le|X|\le C_3M .
\end{equation}
Moreover, for a fixed $C_4$,
\begin{equation}\label{Xedge}
                  \E e(X)\le L_ht^2(sk\lambda+C_4s^2k^2/h).
\end{equation}
\end{lemma}

\begin{proof}
Call the neighbors in $S$ of a vertex its parents. By \eqref{typwalk} the expected number of vertices of $S$ with fewer than $kt/4$ neighbors in $U\cap D$ is at most $0.002s$. Except with probability $0.004$, at least half the vertices meet this lower bound, giving at least $M/8$ incidences. For the upper bound $\E\sum_{v\in S}d_U(v)\le3M$ by Lemma~\ref{walk:core}. Thus the count exceeds $60M$ with probability at most $0.05$.

For the lower bound discard every incidence at a vertex with at least two parents. The expected loss is at most
\[
 \sum_v\Prb(v\in U)d_S(v)(d_S(v)-1)
      \le L_ht\big(\mu s^2+\lambda e(S)\big)
\]
by \eqref{binpair} and \eqref{pairs}. Dividing by $M$ gives at most
\[
             L_h\big(s/h+e(S)/(Rs)\big)=o(1)
\]
by \eqref{bandwalk} and \eqref{invarwalk}, also for the initial pair. Markov's inequality bounds the loss by $M/16$ with probability $1-o(1)$. At a vertex with exactly one parent the entry of $AF$ equals that parent's nonzero entry. This proves \eqref{Xgood} with $c_3=1/16$ and $C_3=60$.

For \eqref{Xedge}, both endpoints of each ordered edge must belong to $U\cap N(S)$. By \eqref{binpair} and $\one_{N(S)}\le A\one_S$,
\[
                 \E e(X)\le L_ht^2 e(N(S))
                         \le L_ht^2\one_S^{\mathsf T}A^3\one_S .
\]
Apply \eqref{walk:cubic}, keeping the diagonal terms separate.
\end{proof}

\topic{A single sample.}
Without an extra pin we use $U=B_i$ and take $T=X$. With an extra independent uniform pin $p$ we take $T=X\cap N(p)$ and write $r=kt/h$. Put
\[
      w'=\begin{cases}
                M&\text{without an extra pin},\\
                m_0=rs=M/h&\text{with an extra pin}.
          \end{cases}
\]
For initialization $s_0=B_*w'/2$. At an intermediate step aiming at $s_{d+1}$ we have $Bw'/2\le s_{d+1}\le Bw'$. Thus for fixed $B_*,B_0$ the quantity $w'$ tends to infinity and is $O(h^{1-6\sigma})$ in both situations. The last test is different, since $w'$ then stays bounded.

\begin{lemma}[Size and internal edges]\label{walk:sample}
For initialization and for every intermediate step there are constants $c_8,C_8,p_8>0$ such that
\[
 \Prb(c_8w'\le |T|\le C_8w')\ge p_8,\qquad
              \E e(T)=o(w'Rh^{-2\sigma}).
\]
The constants can be chosen before $B_*,B_0$. The threshold for $h$ may depend on these two constants.
\end{lemma}

\begin{proof}
Without an extra pin the size estimate is \eqref{Xgood}. By \eqref{Xedge},
\[
       \frac{\E e(X)}{M}\le L_h(kt_i/R+M/h)=o(Rh^{-2\sigma})
\]
since $kt_i=h^{b+o(1)}$, $b<2y-10\sigma$ and $M=O(h^{1-6\sigma})$. This covers initialization and the exceptional upward rate of Lemma~\ref{walk:rates}.

With an extra pin write $Y=|T|$. Conditional on $X$, $\E_pY=|X|/h$. Counting ordered pairs in $X$ gives
\begin{align}
 \E_pY^2
 &\le |X|/h+(\mu/n)|X|^2+(\lambda/n)e(X),\label{pinsecond}\\
 \frac{(\lambda/n)\E e(X)}{m_0^2}
 &\le L_h\big(h^{1-2y}/s+1/R\big)=o(1).\label{pinerror}
\end{align}
Indeed, substituting \eqref{Xedge} into the second line gives the two terms $L_hh(\lambda/k)^2/s$ and $L_h\lambda/k$. Here $y\ge1/2$ and the input support has $s\ge h^{3\sigma}$. This last estimate therefore holds also for the last test.

Let $\mathcal E$ be the event \eqref{Xgood}. Since $\mu/n=O(h^{-2})$,
\[
 \E[Y\one_{\mathcal E}]\ge0.9c_3m_0,\qquad
 \E[Y^2\one_{\mathcal E}]\le C_3m_0+O(m_0^2).
\]
For an intermediate step $m_0\ge h^{3\sigma}/(eB_0)\to\infty$. Paley--Zygmund applied to $Y\one_{\mathcal E}$, followed by Markov's inequality for its upper tail, yields fixed $c_5,C_5,c_6>0$ with
\begin{equation}\label{successwalk}
               \Prb(c_5m_0\le |T|\le C_5m_0)\ge c_6 .
\end{equation}
The constants use only the moment bounds once $m_0\ge1$. Taking the weaker of \eqref{Xgood} and \eqref{successwalk} fixes $c_8,C_8,p_8$.

Finally each ordered edge of $X$ survives the extra pin with probability $\lambda/n$. By \eqref{pinerror} and $m_0/s=r$,
\[
 \frac{\E e(T)}{m_0}
 =\frac{(\lambda/n)\E e(X)}{m_0}
 \le L_h\big(h^{1-2y}r+m_0/R\big)=o(Rh^{-2\sigma}).
\]
For the first term use the strict margin $E<3y-1-10\sigma$ for the exponent $E$ of $r$. For the second use $m_0=O(h^{1-6\sigma})$ and $2y\ge1$.
\end{proof}

At the last step we can return to the question of Section~\ref{sam:parameters}. What is the probability that the new pin sees just one point of the current restricted support? This time the target was chosen so that the first moment is of order $1/B_0$ and the second factorial moment is of order at most $1/B_0^2$ on the event we use.

\begin{lemma}[One surviving entry]\label{walk:single}
For all sufficiently large fixed $B_0$, from a support satisfying \eqref{invarwalk} at $s_J=s_*$, a single sample using $B_\ell$ and an extra pin leaves exactly one nonzero entry with probability bounded below by a positive constant depending on $B_0$.
\end{lemma}

\begin{proof}
Now $1/B_0\le m_0\le2/B_0$. Retain the event $\mathcal E$ and the notation $Y$ of the preceding proof. We still have $\E[Y\one_{\mathcal E}]\ge0.9c_3m_0$. Counting only distinct pairs in \eqref{pinsecond} and using \eqref{pinerror} gives
\[
          \E[Y(Y-1)\one_{\mathcal E}]\le(C_7+o(1))m_0^2
\]
with $C_7$ independent of $B_0$. Since $\one_{\{Y=1\}}\ge Y-Y(Y-1)$, choose $B_0$ so large that $2(C_7+1)/B_0\le0.45c_3$. Then $\Prb(Y=1)\ge0.45c_3/B_0$ for large $h$.
\end{proof}

\topic{Fixing the constants.}
The exponents and mask laws determined $i,\ell,f,g$ and then $\sigma$. Lemma~\ref{walk:sample} now supplies $c_8,C_8,p_8$. Fix $B_*,B_0>4C_8$ with $B_0$ also large enough for Lemmas~\ref{walk:targets} and~\ref{walk:single}. For each sufficiently late graph choose $B$ and the targets by Lemma~\ref{walk:targets}. It remains to realize the amplification by $B_*$ or $B$ at a bounded cost.

\begin{lemma}[Union of samples]\label{walk:union}
For initialization and each intermediate step, a bounded number of independent samples suffices, with probability at least $1/2$, to find a union of their masks which gives \eqref{invarwalk} at the prescribed next target.
\end{lemma}

\begin{proof}
Write $q$ for that target. Then
\[
 \tfrac12\min(B_*,B_0)w'\le q\le\max(B_*,eB_0)w' .
\]
Call a sample successful if its support size lies in $[c_8w',C_8w']$. Each successful sample has size less than $q$. By Lemma~\ref{walk:sample}, we can take a fixed number of trials so that with probability at least $0.9$ the sum of the successful sizes is at least $2q$. Indeed it suffices to obtain $\lceil2\max(B_*,eB_0)/c_8\rceil$ successes in trials of success probability at least $p_8$.

Let $p'=t$ without the extra pin and $p'=t/h$ with it, so $w'=ksp'$. Each support lies in $N(S)$ and contains a specified vertex with probability at most $L_hp'$. By independence the expected sum of pairwise overlaps over all trials is at most
\[
                    L_hk s(p')^2=o(w'),
\]
since $p'$ decreases as a fixed power of $h$. We also claim that the expected number of ordered edges in the union of \emph{all} supports is $o(w'Rh^{-2\sigma})$. Edges within one sample were counted in Lemma~\ref{walk:sample}. For endpoints in different samples, the joint probability is at most $L_h(p')^2$. Without an extra pin this is $L_ht^2$. With the pin it is at most $L_ht^2\lambda/n$, since $\lambda h/k\to\infty$. Multiplication by $e(N(S))\le\one_S^{\mathsf T}A^3\one_S$ thus gives exactly the upper estimates used for a single sample, up to the factor $L_h$. The strict power margins absorb this factor and the bounded number of trials.

By Markov's inequality, with probability $1-o(1)$ the overlap sum is less than $q$ and the full union spans at most $qRh^{-2\sigma}$ ordered edges. When the successful sizes also sum to at least $2q$, their union has size at least $q$. Add successful samples in order until the union first reaches $q$. Its size is less than $2q$, and its internal edge count gives \eqref{invarwalk}.

All samples restrict the \emph{same} vector $AF$. Hence restricting $AF$ to the union of the chosen masks gives exactly the union of the corresponding supports. This is one diagonal restriction, even when the choice of samples depends on $F$.
\end{proof}

\subsection{Sharing the pins and finishing the proof}\label{shared}

\begin{lemma}[A common list]\label{walk:common}
There is a list $P_0$ of $O(\log n)$ pins and a family of masks defined from them with boundedly many additional variables such that for every distinct $u,w\in D$ some product $P$ of adjacency and diagonal restrictions satisfies
\begin{equation}\label{walk:witness}
                       \one^{\mathsf T}P(e_u-e_w)\ne0 .
\end{equation}
The restrictions use only $D$, the sampled masks, neighborhoods of pins, and their intersections and unions.
\end{lemma}

\begin{proof}
Draw independent blocks, each containing the maximum required number of samples of each law and the corresponding independent uniform pins. A block has bounded length. Include the full generating tuple of every sample in $P_0$, in particular both endpoints whenever an edge is sampled.

For a given pair start with $e_u-e_w$. At each block attempt the next step. Choose a successful union by a fixed rule if several work. On failure keep the old vector and repeat the same step in the next block. At the last test require exactly one surviving entry. The choices for each pair use only the current and previous blocks. Conditional on the preceding blocks the current vector is fixed and the new block has its original law, so Lemmas~\ref{walk:union} and~\ref{walk:single} give a common lower bound $p_*>0$ for the probability of success. The choice rule need not be definable, since each possible union is definable from the retained masks and pins.

We need one success to initialize the walk, $J$ to reach $s_*$, and one for the last test. Since $J+2=O(\log h)$, Lemma~\ref{common:trials} gives a common list of $O(\log n)$ pins for all pairs in $D$.

The product of the successful steps for each pair leaves just one nonzero coordinate, proving \eqref{walk:witness}. We retain all sampled masks, even those obtained on trials that failed for some or all pairs.
\end{proof}

\begin{proof}[Proof of Lemma~\ref{usable}]
Give the pins singleton colors and refine by membership in $D$, every sampled mask and the neighborhoods of the pins. Take the stable equitable refinement. The space of vectors constant on its cells contains $\one$ and is preserved by $A$ and by all the diagonal restrictions of Lemma~\ref{walk:common}. Since the individual matrices are symmetric, $P^{\mathsf T}\one$ belongs to this space for every product in that lemma. By \eqref{walk:witness} its entries at $u$ and $w$ differ for the product chosen for that pair. Thus every pair in $D$ is separated by the same final coloring.

Let $W$ be the union of the nonsingleton cells. Since $D$ is a color predicate, $W\subseteq V(G)\setminus D$ and $|W|=o(n)$. Every vertex of $W$ has a mate in its cell sharing all its singleton neighbors, by equitability. Thus if $W$ is nonempty, \eqref{mix} gives
\[
            k-\max(\lambda,\mu)\le e(W)/|W|
                        \le k|W|/n+\rho=o(k).
\]
The left side is $(1-o(1))k$, a contradiction. Hence the coloring is discrete. Each initial unary predicate requires only boundedly many names besides the common pins. By the induction in Section~\ref{sec:available} the same holds for the final singleton formulas. We have $w(G,P_0)=O(1)$ and $|P_0|=O(\log n)$, contradicting divergence of $\mathcal B(G)$.
\end{proof}

For the reader interested in the group bound alone, there is a shorter way to finish once we have \eqref{walk:witness}. It also makes clear why the choices made separately for each pair cost us no further pins.

\begin{proposition}[Direct verification of the base]\label{walk:base}
The tuple $P_0$ of Lemma~\ref{walk:common} is a vertex base. For this conclusion it suffices that the sampling domains are invariant and the masks are carried to the corresponding masks under the action on tuples.
\end{proposition}

\begin{proof}
Every automorphism preserves $D$, since each parallel deletion test is invariant. The truncation in the doubling estimate plays no part in defining $D$. An automorphism fixing $P_0$ pointwise also preserves each sampled mask and each pin neighborhood separately, hence every union or intersection used for any pair. Its permutation matrix $\Pi$ commutes with $A$ and all these diagonal matrices.

As in Lemma~\ref{intro:commute}, if $\Pi e_u=e_w$ for distinct $u,w\in D$, then for every such product $P$,
\[
      \one^{\mathsf T}P(e_u-e_w)
         =\one^{\mathsf T}(I-\Pi)Pe_u=0 ,
\]
contrary to \eqref{walk:witness}. No equivariance of the choice of $P$ is required. Thus $D$ is fixed pointwise. The moved set $W$ has size $o(n)$, and each $u\in W$ has at most $\max(\lambda,\mu)$ fixed neighbors since it shares them with its image. If $W\ne\varnothing$, we would again have
\[
        (1-o(1))k=k-\max(\lambda,\mu)
                \le e(W)/|W|\le k|W|/n+\rho=o(k).
\]
Therefore the automorphism is the identity.
\end{proof}
\section{Constructing the restrictions}\label{produce}

What remains to be constructed is a single random function satisfying the hypotheses of Lemma~\ref{usable}. In particular we no longer have to distinguish two vertices while constructing the function. This section concerns the distribution of its mass.

Continue with the putative counterexample sequence of Section~\ref{new}. We shall intersect a support with the neighborhoods of $d$ fresh pins and then sum over neighbors. The expected size of the new support is at most $k/h^d$ times the old size. Increasing $d$ helps us obtain a small support but can make the contribution of a single surviving vertex too large. We shall choose $d$ by comparing these two effects.

Sometimes this construction will fail to give the required estimates. We record precisely what we will know about the parameters in that event. These inequalities will be the starting point of Section~\ref{struct}.

\begin{proposition}\label{mom:reduction}
On the putative counterexample sequence there must be a fixed integer $j_0\ge2$ such that
\[
 x>3y,\qquad j_0(1-y)\ge1,\qquad x-j_0y\ge1-y.
\]
Moreover, either $x>1+2y$ or $(x,y)=(2,1/2)$.
\end{proposition}

Here is the division into cases for the proof. For nonintegral $x>2$ put
\[
 d=\max\{m\in\mathbb Z: 2\le m\le x,\ m(1-y)\le1\}.
\]
The set contains $2$ since $y\ge1/2$. The two rows giving $j_0$ are the cases left for Section~\ref{struct}.
\begin{center}
\small
\begin{tabular}{@{}ll@{}}
\toprule
Condition & Construction or remaining index\\
\midrule
$x<2$ & One step with two pins\\
$x>2$ nonintegral, $x\le1+dy$ & Iteration with $d$ pins per step\\
$x>2$ nonintegral, $x>1+dy$, $(d+1)(1-y)\le1$ & One step with $d+1$ pins\\
$x>2$ nonintegral, $x>1+dy$, $(d+1)(1-y)>1$ & $j_0=d+1$\\
$x$ integral, $x(1-y)<1$ & Iteration with $x$ pins per step\\
$x$ integral, $x(1-y)\ge1$ & $j_0=x$\\
\bottomrule
\end{tabular}
\end{center}

All numbers of steps and pins per sample are bounded along the chosen subsequence. The bounds may depend on $x,y$. All thresholds are fixed for each graph before the common list of pins is drawn. Each step uses only membership tests, sums, and numerical comparisons of functions defined by earlier steps. The finite histogram argument of Section~\ref{transfer} therefore gives bounded-variable definitions of their level sets. We specify the sampling laws as we go.

\subsection{One step and its moments}

For now $d$ is any fixed positive integer. Take $d$ independent uniform pins and let $C$ be the intersection of their open neighborhoods. Put
\[
 P=A/k,\qquad \delta=k/h^d=h^{\kappa+o(1)},\qquad \kappa=x-d.
\]
For a nonnegative random function $V$ independent of these pins form
\[
 W=\delta^{-1}A(\one_C V).
\]
Here products of functions are pointwise. Write $V'$ for the result of setting any selection of entries of $W$ to zero, possibly the entire function. Put
\[
 H=\max_u\E V_u^2,\qquad B=\max_{u\ne w}\E V_uV_w,
\]
and use primes for the corresponding quantities for $V'$. We shall frequently use
\begin{equation}\label{mom:average}
 \E[(\overline V)^2]\le H/n+B,
\end{equation}
obtained by separating the diagonal in the sum over ordered pairs.

The factor $\delta^{-1}$ ensures that the new function has the same expected average as the old one. It can also give a large weight to a vertex having unusually many surviving neighbors. We shall sometimes discard such contributions. The test below uses the old neighborhood average $(PV)_u$, which we know before drawing the new pins.

\begin{lemma}[One step]\label{mom:step}
We have $\E[W\mid V]=PV$ and $\overline W=h^d\overline{\one_C V}$. In particular $\E\overline W=\E\overline V$, $\max_u\E V'_u\le\max_u\E V_u$, and
\begin{equation}\label{supportrec}
 \E|\supp V'|\le (k/h^d)\E|\supp V|.
\end{equation}
Suppose that we set $V'_u=0$ whenever $(PV)_u>T_*$, where $T_*\ge1$ is deterministic and $T_*=h^{o(1)}$. Then
\begin{align}
 H'&\le h^{o(1)}(1+h^{-\kappa}H+h^{d-(d+1)y}B),\label{diagrec}\\
 B'&\le h^{o(1)}(1+h^{-\kappa-y}H+h^{d-1-dy}B).\label{crossrec}
\end{align}
If $B\le h^{o(1)}$, both estimates hold even without the test on $PV$.
\end{lemma}

\begin{proof}
Each point belongs to $C$ with probability $h^{-d}$. This gives the conditional mean. The identity for $\overline W$ follows by regularity. Each surviving point of $\supp V\cap C$ contributes at most $k$ points to $\supp W$, proving \eqref{supportrec}.

In $W_u W_w$ the two summation indices are witnesses $p\in N(u)$, $q\in N(w)$. Each summand has the factor $\delta^{-2}V_pV_q$. The other data for the expansion are
\[
\begin{array}{lcc}
\toprule
\text{Witnesses}& \Prb(p,q\in C)&\text{Number of ordered choices}\\
\midrule
p=q & h^{-d} & (A^2)_{uw}\\
p\sim q &(\lambda/n)^d &(A^3)_{uw}\\
p\ne q,\ p\not\sim q &(\mu/n)^d &\le k^2\\
\bottomrule
\end{array}
\]
In the last row $(\mu/n)^d=O(h^{-2d})$. Conditional on $V$, its contribution before discarding is at most $O((PV)_u(PV)_w)$. The two tests on $PV$ are determined before the new pins are exposed, so this gives $O(T_*^2)$ after the tests. If $B\le h^{o(1)}$, we can instead take expectations term by term and obtain $O(B)$.

By nonnegativity the first two rows together contribute at most
\[
 \delta^{-2}\big(h^{-d}(A^2)_{uw}H+(\lambda/n)^d(A^3)_{uw}B\big).
\]
For $u=w$ the matrix entries are $k$ and $k\lambda$. Thus the coefficients are $\delta^{-1}$ and $h^d z^{d+1}$, where $z=\lambda/k$. For $u\ne w$ the entries are $O(kz)$ and $O(k^2/h)$ by Section~\ref{new}. The coefficients are then $O(z/\delta)$ and $O(h^{d-1}z^d)$. Substitution gives both inequalities.
\end{proof}

\begin{lemma}[Cost of the test on $PV$]\label{mom:cost}
If $\E[(\overline V)^2]\le h^{o(1)}$ and $H\le h^{1+o(1)}$, we can choose $T_*=h^{o(1)}$ so that the test on $PV$ reduces the expected average by $o(1)$.
\end{lemma}
\begin{proof}
On the orthogonal complement of the constants the norm of $P$ is $\rho/k=h^{-y+o(1)}$. Since $2y\ge1$,
\begin{equation}\label{clip}
 \E\,\overline{(PV)^2}\le \E[(\overline V)^2]+(\rho/k)^2H\le h^{o(1)} .
\end{equation}
By the conditional mean identity the loss is at most $\E\,\overline{(PV)\one_{\{PV>T_*\}}}\le T_*^{-1}\E\,\overline{(PV)^2}$. Take $T_*=(1+\E\,\overline{(PV)^2})\log h$ for large $h$.
\end{proof}

The two recurrences differ in one important respect. A single vertex can contribute to both $W_u$ and $W_w$ only if it is a common neighbor of $u$ and $w$. For $u=w$ there are $k$ choices, while for $u\ne w$ there are at most $\max(\lambda,\mu)$. This accounts for the extra factor $h^{-y+o(1)}$ multiplying $H$ in \eqref{crossrec}. It lets us tolerate a large second moment at a single vertex.

\subsection{When one step suffices}

\begin{lemma}\label{mom:single}
The counterexample sequence is impossible if $x<2$, or if $x>2$ is nonintegral and the integer $d$ in the table satisfies $x>1+dy$ and $(d+1)(1-y)\le1$.
\end{lemma}
\begin{proof}
Apply one step with $m$ pins to $V=\one$, without discarding. Suppose $a_0=m-x>0$, $a_0\le y$ and $m(1-y)\le1$. The expected average is one and the expected relative support is at most $h^{-a_0+o(1)}$. By Lemma~\ref{mom:step},
\[
 H'\le h^{\max(a_0,m-(m+1)y)+o(1)},\qquad
 B'\le h^{\max(0,a_0-y,m(1-y)-1)+o(1)}=h^{o(1)} .
\]
The diagonal exponent is at most $y$ since $m-(m+1)y\le1-y\le y$. Equation~\eqref{mom:average} bounds the second moment of the average.

For $3/2\le x<2$, take $m=2$. Then $a_0=2-x\le1/2$ and $2-3y\le1/2$. Lemma~\ref{usable} applies with $a_-=2-x$, $a_+=1/2\le\min(y,x-1)$.

In the second case maximality of $d$ forces $x<d+1$. For $m=d+1$ we have $0<a_0<d(1-y)\le y$. Apply Lemma~\ref{usable} with $a_-=a_0$ and $a_+=y$.
\end{proof}

\subsection{A tail estimate for both iterations}

For the two iterations we shall have $x\ge2$, $d\le x$ and $d(1-y)\le1$. Let
\[
 D=D(C)=\delta^{-1}A\one_C,\qquad D_u=d_C(u)/\delta .
\]
This is the result of one step on $\one$. We need to know how much of its expected average can come from large entries. If those entries carry enough mass, they themselves yield the masks.

\begin{lemma}\label{mom:tail}
Under the preceding assumptions, for every fixed $\gamma>0$ there is $\nu>0$ such that eventually
\begin{equation}\label{gendtail}
 \E\,\overline{D\one_{\{D>h^\gamma\}}}\le h^{-\nu}.
\end{equation}
In particular, for any prescribed $F_h\ge1$ with $F_h=h^{o(1)}$ there is a deterministic $L\ge1$, $L=h^{o(1)}$, for which $F_h\E\,\overline{D\one_{\{D>L\}}}=o(1)$.
\end{lemma}
\begin{proof}
Put $b=\max(0,d-(d+1)y)\le1-y\le y$. By Lemma~\ref{mom:step}, $D$ has marginal means one, diagonal moment at most $h^{b+o(1)}$ and distinct-vertex moment at most $h^{o(1)}$. Its average has second moment at most $h^{o(1)}$ by \eqref{mom:average}.

If \eqref{gendtail} fails, pass to a subsequence on which the left side $m$ is at least $h^{-o(1)}$. Since $m\le h^{-\gamma}\E\,\overline{D^2}\le h^{b-\gamma+o(1)}$, we have $0<\gamma\le b$. Take $D\one_{\{D>h^\gamma\}}/m$. Its expected average is one and all the preceding upper bounds hold up to factors $h^{o(1)}$. Its expected relative support is at most $h^{-\gamma}\E\overline D=h^{-\gamma}$. Lemma~\ref{usable} with $a_-=\gamma$ and $a_+=b$ gives a contradiction.

For each fixed $j\ge1$ the tail at $h^{1/j}$, multiplied by $F_h$, is eventually at most $1/j$. Choose increasing cutoffs along the sequence beyond which these inequalities hold. Use $L=h^{1/j}$ between the $j$th and $(j+1)$st cutoffs.
\end{proof}

\subsection{Iteration with a positive gain in support size}\label{mom:gain}

Suppose $x>2$ is nonintegral and $x\le1+dy$ for the $d$ of the table. Put
\[
 \Delta=1-d(1-y),\qquad b=d-(d+1)y .
\]
Then $0<\kappa=x-d\le\Delta\le y<1$ and $b\le1-y$. A step can enlarge the expected support by a factor $h^{\kappa+o(1)}$. Starting with a single pin neighborhood, we can therefore take $J$ steps, where
\[
 a_i=1-i\kappa,\qquad J=\max\{i\ge0:i\text{ is an integer and }a_i>0\}.
\]
In particular $0<a_J\le\kappa$. The mixed moment will decrease sufficiently in these $J$ steps.

For example, take $x=9/4$ and $y=5/8$ in the recurrences. Then $d=2$, $\kappa=1/4$ and $J=3$. The table gives the upper bounds we seek, suppressing factors $h^{o(1)}$.
\[
\begin{array}{c@{\qquad}ccc}
\toprule
 i & \E|\supp V_i|/n & H_i & B_i\\
\midrule
 0 & h^{-1} & h & h^{3/8}\\
 1 & h^{-3/4} & h^{3/4} & h^{1/8}\\
 2 & h^{-1/2} & h^{1/2} & 1\\
 3 & h^{-1/4} & h^{1/4} & 1\\
\bottomrule
\end{array}
\]
After one step the bound on $B_i$ is still too large. After two it meets the criterion, and we could stop. A third step is harmless, but a fourth would leave us with no guarantee that the support occupies a vanishing fraction of the graph. In general we stop at the last index for which $a_i>0$.

\begin{lemma}[Growth of the support]\label{mom:grow}
For $0\le i\le J$ we can construct functions $V_i$ with $\E\overline V_i=1-o(1)$, $\overline V_i\le h^{o(1)}$, $\max_u\E V_i(u)\le1$ and $\E|\supp V_i|/n\le h^{-a_i+o(1)}$. Their moments satisfy
\begin{equation}\label{mom:induction}
 H_i\le h^{\max(0,a_i,b)+o(1)},\qquad
 B_i\le h^{\max(0,a_i-y)+o(1)}.
\end{equation}
\end{lemma}

\begin{proof}
Take $V_0=h\one_{N(w)}$ for a uniform pin $w$. Its average and marginal means are one. We have $H_0=h$ and $B_0=h^2\max(\lambda,\mu)/n=h^{1-y+o(1)}$.

For $1\le i\le J$ let $C_i$ use $d$ fresh independent pins and put $W_i=\delta^{-1}A(\one_{C_i}V_{i-1})$. Choose $L$ by Lemma~\ref{mom:tail} with $F_h=1$, and put
\[
 M_1=L,\qquad M_{i+1}=2LM_i.
\]
If $\overline W_i>M_i$, set $V_i=0$. Otherwise use $W_i$ with the test on $PV_{i-1}$ of Lemma~\ref{mom:cost}. These rules give the bounds on the average in each outcome, the marginal means and the expected support by Lemma~\ref{mom:step}.

\topic{The moments.}
We verify \eqref{mom:induction} together with the admissibility of the test on $PV_i$. At step $i$ the diagonal bound gives $H_i\le h^{1+o(1)}$, and the deterministic average bound gives $\E[(\overline V_i)^2]\le h^{o(1)}$. Thus for $i<J$ the test can be chosen with loss $o(1)$. In \eqref{diagrec} the exponent from $H_i$ is at most $\max(0,a_{i+1},b)$. The exponent from $B_i$ is at most $\max(b,b+a_i-y)$, and
\[
 b+a_i-y=a_i-\Delta+1-2y\le a_{i+1}.
\]
In \eqref{crossrec} the exponent from $H_i$ is at most $\max(0,a_{i+1}-y)$ since $b\le y$. The exponent from $B_i$ is at most $\max(0,a_i-y)-\Delta\le\max(0,a_{i+1}-y)$. This proves the induction.

\topic{The test on the average.}
At the first step $\overline W_1=h^d\overline{\one_{C_1}V_0} =D_w(C_1)$. Since $w$ is uniform and independent of $C_1$, the expected loss is $o(1)$ by the choice of $L$.

For $1\le i<J$ write
\[
 Q_i=\one_{C_i}V_{i-1}\one_{\{\overline W_i\le M_i\}}.
\]
Then $V_i\le\delta^{-1}A Q_i$ and $h^d\overline{Q_i}\le M_i$. Moreover, $\E Q_i(u)\le h^{-d}\E V_{i-1}(u)\le h^{-d}$, by dropping the average test. Symmetry of $A$ gives
\begin{align*}
 \overline W_{i+1}
 &=h^d\overline{\one_{C_{i+1}}V_i}
 \le h^d\overline{Q_iD(C_{i+1})}\le LM_i+U_i,\\
 U_i&=h^d\overline{Q_iD(C_{i+1})\one_{\{D(C_{i+1})>L\}}}.
\end{align*}
Independence of $Q_i$ and $C_{i+1}$ yields
\[
 \E U_i=h^d\overline{(\E Q_i)\,\E[D\one_{\{D>L\}}]}
 \le \E\,\overline{D\one_{\{D>L\}}}=o(1).
\]
Whenever $\overline W_{i+1}>2LM_i$ we have $\overline W_{i+1}\le2U_i$. Hence this test too costs $o(1)$ in expectation. The unrestricted step preserves the expected average, and the combined loss is at most the sum of the losses from the two tests taken separately. Since $J$ is fixed, the total loss is $o(1)$.
\end{proof}

At $i=J$ we have $a_J\le\kappa\le y$, so $B_J\le h^{o(1)}$. Lemma~\ref{usable} applies with $a_-=a_J$ and $a_+=\max(a_J,b)\le y<x-1$.

\subsection{Integral exponents}

Now let $x\in\{2,3,4\}$ and $t=x(1-y)<1$. Thus $y>1/2$. We use $d=x$, so $\kappa=0$. Each step now preserves the upper bound on the support up to a factor $h^{o(1)}$. It also preserves the contribution of $H$ to \eqref{diagrec} up to such a factor. We therefore start with a function whose support and maximum value already have the required exponents.

Why does a single pin neighborhood no longer serve as our starting point? Its normalized indicator has second moment $h$ at each vertex. Our estimate for $H$ no longer gains a power of $h$ at each step, and the criterion requires an exponent at most $y<1$. We must therefore construct an initial function whose mass is more evenly distributed before beginning the iteration.

\begin{lemma}[Initial function]\label{mom:initial}
After passage to a subsequence there are a fixed $a\in(0,y]$ and a random function $V_0$ satisfying
\begin{align}
 &\E\overline V_0=1,\qquad \overline V_0\le h^{o(1)},\qquad
 \|V_0\|_\infty\le h^{a+o(1)},\notag\\
 &\max_u\E V_0(u)\le h^{o(1)},\qquad
 \E|\supp V_0|/n\le h^{-a+o(1)} .\label{seed}
\end{align}
\end{lemma}

\begin{proof}
We seek a random set $S$ with
\[
 p=\E|S|/n=h^{-a+o(1)},\qquad
 |S|/n\le h^{-a+o(1)},\qquad \max_u\Prb(u\in S)\le h^{-a+o(1)}.
\]
Then $V_0=\one_S/p$ satisfies \eqref{seed}.

\topic{The intersections.}
Choose a uniform ordered edge with common neighborhood $L$ and take $x-1$ further independent uniform pins. Let $T_j$ be $L$ intersected with the neighborhoods of the first $j$ pins, $s_j=|T_j|$, and $T=T_{x-1}$, $s=|T|$. For $0\le j\le x-1$ put $c_j=x-y-j$. Conditioning on the edge and counting single points and ordered pairs in $L$ gives
\begin{align*}
 \E s_j&=\lambda/h^j=h^{c_j+o(1)},\\
 \frac{\E s_j^2}{\E s_j}
 &\le 1+\lambda\big((\lambda/k)^j+(\mu/k)^j\big)
 \le h^{x-y-jy+o(1)} .
\end{align*}
Indeed a distinct pair survives with probability $(\lambda/n)^j$ or $(\mu/n)^j$. In particular $\E s=h^{1-y+o(1)}$ and $\E s^2/\E s\le h^{t+o(1)}$.

\topic{Selecting sizes simultaneously.}
The mean size can be due to rare large intersections. To locate the first stage where this happens, give each outcome weight $s/\E s$ and denote the resulting probability by $\Prb^*$. For any event $E$ determined by the edge and the first $j$ pins,
\begin{equation}\label{mom:prefix}
 \Prb^*(E)=\frac{\E[s_j\one_E]}{\E s_j}.
\end{equation}
Indeed the conditional expectation of $s$ given this prefix is $s_j h^{-(x-1-j)}$. We use this law only to choose intervals.

Under $\Prb^*$ all $s_j$ are positive. There are $O((\log h)^x)$ joint choices of dyadic intervals $[D_j,2D_j)$ for these sizes. Fix a choice of probability at least an inverse power of $\log h$ and let $E_j$ require all its intervals through index $j$. Pass to a subsequence with $D_j=h^{b_j+o(1)}$ for all $j$. Since $\Prb^*(E_j)\ge h^{-o(1)}$, equation~\eqref{mom:prefix} gives
\[
 \Prb(E_j)=h^{c_j-b_j+o(1)},\qquad
 c_j\le b_j\le x-y-jy=c_j+j(1-y).
\]
The lower bound uses $\Prb(E_j)\le1$. For the upper bound use $D_j\Prb^*(E_j)\le\E s_j^2/\E s_j$.

For later use, under the original law every vertex $u$ satisfies
\begin{equation}\label{mom:uniform}
 \Prb(u\in T_j)=\frac{\lambda}{nh^j}.
\end{equation}
In fact $N(u)$ contains $k\lambda$ ordered edges out of the $nk$ possible generating edges, and the further pins are independent.

\topic{Case $b_{x-1}=1-y$.}
Condition the original law on $E_{x-1}$, which has probability at least $h^{-o(1)}$, and take $S=N(T)$. In every retained outcome, $s=h^{1-y+o(1)}$ and $s(\lambda+\mu)/k=h^{1-2y+o(1)}=o(1)$. Inclusion-exclusion gives
\[
 ks-\binom{s}{2}(\lambda+\mu)\le |S|\le ks.
\]
Thus $|S|/n=h^{-y+o(1)}$ uniformly. Here $p=\E[|N(T)|/n\mid E_{x-1}]$ is the mean under the conditioned law. Before conditioning, \eqref{mom:uniform} and a union bound give $\Prb(u\in N(T))\le k\lambda/(nh^{x-1})=h^{-y+o(1)}$. Conditioning costs at most a factor $h^{o(1)}$, so $a=y$ works.

\topic{Case $b_{x-1}>1-y$.}
Take the least $j$ with $b_j>c_j$. Since $s_0=\lambda$ we have $j\ge1$. Put $a=b_j-c_j$, so $0<a\le j(1-y)\le(x-1)(1-y)<y$. Draw the edge and the first $j-1$ pins under the original law. On $E_{j-1}$ set
\[
 S=\{w:D_j\le d_{T_{j-1}}(w)<2D_j\}
\]
and otherwise take $S=\varnothing$. A fresh uniform pin belongs to $S$ precisely when it completes the prefix to $E_j$. Hence $p=\Prb(E_j)=h^{-a+o(1)}$. By \eqref{mom:uniform}, $\E d_{T_{j-1}}(w)=k\lambda/(nh^{j-1})=\lambda/h^j$ for every $w$. Markov's inequality gives $\Prb(w\in S)\le h^{-a+o(1)}$. Finally, counting incidences gives
\[
 |S|/n\le 2kD_{j-1}/(nD_j)=h^{-a+o(1)}
\]
since $b_{j-1}=c_{j-1}=c_j+1$. This verifies the three required bounds also in the second case.
\end{proof}

\begin{lemma}[Iteration at a fixed support exponent]\label{mom:fixed}
Given \eqref{seed}, any fixed integer $J>a/(1-t)$ suffices to produce a function for Lemma~\ref{usable} with $a_-=a_+=a$.
\end{lemma}
\begin{proof}
Take $F_h=\max(1,\max_u\E V_0(u))$ and choose $L$ by Lemma~\ref{mom:tail}. At each step use $d=x$ fresh pins. With input $V=V_i$ and output $W$ before discarding, set $V_{i+1}(u)$ equal to $W_u$ unless $D_u(C)>L$ or $(PV)_u>T_*$, in which case set it equal to zero. We justify the choice of $T_*$ below.

By Lemma~\ref{mom:step} all marginal means remain at most $F_h$. Since $W\le\|V\|_\infty D$, for $0\le i\le J$ we have
\[
 \|V_i\|_\infty\le L^i\|V_0\|_\infty\le h^{a+o(1)},\qquad
 H_i\le F_h h^{a+o(1)}=h^{a+o(1)} .
\]
Conditional on $C$ we have $\E[W_u\mid C]\le F_hD_u(C)$ by independence. Thus the test on $D$ costs at most $F_h\E\,\overline{D\one_{\{D>L\}}}=o(1)$ in expected average.

To apply Lemma~\ref{mom:cost} we bound the second moment of the average by induction, starting from \eqref{seed}. In the expansion of $\overline W^2=(h^x\overline{\one_C V})^2$, the weights $h^{2x}\Prb(p,q\in C)$ for equal, adjacent and distinct nonadjacent witnesses are respectively $h^x$, $h^{t+o(1)}$ and $O(1)$. Consequently
\begin{align*}
 \E[(\overline W)^2]
 &\le O(1)\E[(\overline V)^2]
      +\frac{h^x}{n}\E\,\overline{V^2}
      +\frac{h^{t+o(1)}}{n^2}\E\langle V,AV\rangle\\
 &\le L_h\left(\E[(\overline V)^2]+
       (h^{-1}+h^{t-1-y})\E\,\overline{V^2}\right)\le h^{o(1)} .
\end{align*}
Here $\langle V,AV\rangle\le nk(\overline V)^2+\rho\|V\|_2^2$, $k/n=1/h$ and $\rho/k=h^{-y+o(1)}$. The last inequality uses $\E\,\overline{V^2}\le H_i$, $a\le y<1$ and $t<1$. Discarding only decreases this second moment. Thus at each step we may choose $T_*$ by Lemma~\ref{mom:cost} with loss $o(1)$.

The expected average at step $J$ is therefore $1-o(1)$. By \eqref{supportrec} the expected relative support is at most $h^{-a+o(1)}$ since $\delta=h^{o(1)}$. Finally $h^{-y}H_i\le h^{o(1)}$, so \eqref{crossrec} gives
\[
 B_{i+1}\le L_h(1+h^{t-1}B_i),\qquad
 B_J\le h^{\max(0,a-J(1-t))+o(1)}
\]
using $B_0\le H_0$ by Cauchy--Schwarz. The choice of $J$ gives $B_J\le h^{o(1)}$, as required.
\end{proof}

\begin{proof}[Proof of Proposition~\ref{mom:reduction}]
Lemma~\ref{mom:single}, the iteration in Section~\ref{mom:gain} and Lemmas~\ref{mom:initial} and~\ref{mom:fixed} exclude all but two rows of the table by Lemma~\ref{usable}.

For nonintegral $x>2$ we are left with $x>1+dy$ and $(d+1)(1-y)>1$. Take $j_0=d+1$. Then $x-j_0y>1-y$ and $x>1+2y>3y$.

For integral $x$ we are left with $x(1-y)\ge1$. Take $j_0=x$, so $x-j_0y\ge1$. If $x=3$ or $4$, then $x>1+2y>3y$ since $y<1$. If $x=2$, then $y=1/2$ and again $x>3y$.
\end{proof}
\section{The remaining cases and the role of large cliques}\label{struct}

By Proposition~\ref{mom:reduction} there is a fixed $j_0\ge2$ with
\begin{equation}\label{cl:range}
 x>3y,\qquad j_0(1-y)\ge1,\qquad x-j_0y\ge1-y .
\end{equation}
Moreover, either $x>1+2y$ or $(x,y)=(2,1/2)$. We retain $z=\lambda/k=h^{-y+o(1)}$.

\subsection{What distribution on sets would suffice?}

Choose a random nonempty set $I$, take a uniform point of $I$ and move to a uniformly chosen neighbor. Conditional on $I$, the resulting probability vector is $AZ/k$, where $Z=\one_I/|I|$. Its density relative to a uniform vertex is $D=hAZ$. We will use $D$ as the random function in Lemma~\ref{usable}. We charge the entire tuple generating $I$, including coordinates used only for sampling. The walk itself is averaged out and costs no further pins.

We want $I$ small enough that $N(I)$ occupies a vanishing fraction of the graph. On the other hand, if $I$ is too small, the event that two walks start at the same point contributes too much to the second moment. The next lemma quantifies both requirements.

\begin{lemma}\label{cl:target}
Suppose $I$ is specified by a bounded tuple of pins as in Section~\ref{new}, and for some fixed $c_1>0$ it satisfies
\begin{equation}\label{landing}
 h^{1-y-o(1)}\le |I|\le h^{1-c_1}.
\end{equation}
Suppose further that $Z=\one_I/|I|$ satisfies, for $p\ne q$,
\begin{equation}\label{twoz}
 \E Z_pZ_q\le L_h
 \begin{cases}
  1/(nk)& p\sim q,\\
  1/n^2 & p\not\sim q .
 \end{cases}
\end{equation}
Then $D=hAZ$ satisfies Lemma~\ref{usable} after decreasing $c_1$ if necessary.
\end{lemma}
\begin{proof}
Summing \eqref{twoz} over $q\ne p$ gives $\E[Z_p(1-Z_p)]\le 2L_h/n$. Since $|I|\to\infty$, we have $1-Z_p\ge1/2$ and therefore
\[
 \E Z_p\le L_h/n,\qquad \E Z_p^2\le h^{y-1+o(1)}/n
\]
after increasing $L_h$. We have $\overline D=1$, $\max_u\E D_u\le L_h$ and $|\supp D|\le k|I|\le nh^{-c_1}$.

To estimate $\E D_uD_w$ for $u\ne w$, separate the two starting points according to equality, adjacency and distinct nonadjacency. The three contributions are at most
\[
 h^2(\lambda+\mu)\frac{h^{y-1+o(1)}}{n},\qquad
 L_h\frac{h^2(A^3)_{uw}}{nk},\qquad L_h\frac{h^2 k^2}{n^2},
\]
respectively. All are at most $h^{o(1)}$. For $u=w$ the bounds are $h^{y+o(1)}$, $L_h hz$ and $L_h$, all at most $h^{y+o(1)}$ since $y\ge1/2$. Finally $y\le x/3\le x-1$. Hence we can take $a_-=\min(c_1,y)$ and $a_+=y$ in Lemma~\ref{usable}.
\end{proof}

The difference between the two bounds in \eqref{twoz} is important. Adjacent vertices may occur together a factor $h$ more frequently than nonadjacent vertices. Indeed, in the second construction below $I$ will always be a clique.

\subsection{Two alternatives for cliques}

Write $C_{uw}=N(u)\cap N(w)$ for $u\sim w$. Our first construction will sample pins in $C_{uw}$. To force the intersection of their neighborhoods to shrink, we shall use edges for which $C_{uw}$ spans few edges. The following dichotomy describes what happens if such edges are scarce.

\begin{proposition}[Clique alternative]\label{cl:alternatives}
After passage to a subsequence at least one of the following holds.
\begin{enumerate}
\item For some fixed $\tau>0$ a fixed positive fraction of the ordered edges satisfy
\begin{equation}\label{deficient}
                 e(C_{uw})\le h^{-\tau}\lambda^2 .
\end{equation}
\item We have $(x,y)=(2,1/2)$. The maximal cliques of size greater than $0.8\lambda$ cover all but $o(nk)$ ordered edges, and any two distinct such cliques meet in at most one vertex.
\end{enumerate}
\end{proposition}

Write $-r$ for the least eigenvalue and $\theta$ for the positive restricted eigenvalue. Since $\mu=o(\lambda)$ and $k=o(\lambda^2)$, the identities $\theta-r=\lambda-\mu$ and $r\theta=k-\mu$ give
\[
             \theta\sim\lambda,\qquad r\sim k/\lambda=h^{y+o(1)} .
\]
Fix $\alpha>0$ with $2\alpha<\min(x-3y,1-y)$ and put $L=\lambda h^{-\alpha}$. Let $\mathcal C$ consist of all maximal cliques of size at least $L$. We use
\begin{equation}\label{cl:small}
 \frac{\mu+r}{L}=o(1),\qquad
 \frac{kr}{L^2}=h^{3y-x+2\alpha+o(1)}=o(1).
\end{equation}

The proof has two parts. We first show that an edge whose common neighborhood spans many edges lies in a large clique. We then ask how a family of such cliques could cover almost every edge. The estimate on their intersections is what makes this second count possible.

\begin{lemma}[An edge in a large clique]\label{cl:dense}
For any fixed $0<\tau<\alpha$, every edge outside the union of the cliques in $\mathcal C$ satisfies \eqref{deficient} for large $h$.
\end{lemma}
\begin{proof}
Suppose $C=C_{uw}$ has average internal degree $d=e(C)/\lambda>\lambda h^{-\tau}$. Count ordered pairs of neighbors in $C$ of a center $v\in C$, allowing repetitions. The centers with $d_C(v)\ge d/2$ contribute at least
\[
 \sum_{v\in C}d_C(v)^2-\lambda d^2/4\ge 3\lambda d^2/4.
\]
Among all centers the number of pairs of distinct nonadjacent neighbors is at most $\lambda^2\mu$, since each such pair has only $\mu$ common neighbors. This is $o(\lambda d^2)$ since $\mu h^{2\tau}/\lambda=o(1)$. Hence some center with $b=d_C(v)\ge d/2$ has only $o(b^2)$ such pairs in $N(v)\cap C$. As $b\to\infty$, all but $o(b)$ vertices of this set have degree at least $0.9b$ within the set. Any two of these vertices have at least $0.8b>\mu$ common neighbors and so are adjacent. They form a clique of size $(1-o(1))b>L$. Adjoin $u,w$ and extend to a maximal clique.
\end{proof}

\begin{lemma}[Intersections of large cliques]\label{cl:overlap}
Two distinct members of $\mathcal C$ meet in at most $2r$ points for large $h$. Each vertex belongs to $O(k/L)$ members.
\end{lemma}
\begin{proof}
Write the two cliques as $I\cup X,I\cup Y$ with common part $I$ and disjoint exclusive parts $X,Y$. Each $p\in X$ has a nonneighbor $q\in Y$ by maximality. Their common neighbors include $I$ and every neighbor of $p$ in $Y$. Thus $|I|\le\mu$ and $e(X,Y)\le\mu|X|$. In particular $|X|,|Y|\ge L-\mu$.

Suppose $I\ne\varnothing$. To improve the estimate $|I|\le\mu$, apply the positive semidefinite form $A+rI_n$ to
\[
 \frac{\one_I}{|I|}-\frac{\one_X}{|X|}-\frac{\one_Y}{|Y|}.
\]
Each of the three sets is a clique, so the contribution of a set of size $s$ to its own quadratic term is $1+(r-1)/s$. Every vertex of $I$ is adjacent to every vertex of $X$ and of $Y$. The two corresponding cross terms therefore contribute $-4$ in all. The only remaining cross term comes from edges between $X$ and $Y$. We obtain
\[
 0\le -1+(r-1)\left(\frac1{|I|}+\frac1{|X|}+\frac1{|Y|}\right)
              +\frac{2e(X,Y)}{|X||Y|}
     =-1+\frac{r-1}{|I|}+o(1)
\]
by \eqref{cl:small}. Hence $|I|\le 2r$. If $m=\lceil 2k/L\rceil$ members passed through one vertex, their union would contain at least $m(L-1)-2r\binom m2\ge (2-o(1))k$ of its neighbors, again by \eqref{cl:small}. This is impossible.
\end{proof}

\begin{proof}[Proof of Proposition~\ref{cl:alternatives}]
If the proportion of uncovered edges has positive limsup, take a subsequence and apply Lemma~\ref{cl:dense}. Otherwise the cliques of $\mathcal C$ cover all but $o(nk)$ ordered edges. We show that nearly all this coverage comes from cliques of size greater than $0.8\lambda$.

Why should the covering cliques have size close to $\lambda$? For a partition of the edges into cliques, the off-diagonal entries of the incidence matrix times its transpose would agree with $A$ exactly. We show that the error in this identity is small enough to project onto the least eigenspace. Each clique of size at most $0.8\lambda$ will then contribute an amount comparable to the number of edges it covers.

Let $B$ be the vertex by clique incidence matrix of $\mathcal C$. We claim that
\begin{equation}\label{cl:frob}
                 \|BB^{\mathsf T}-(A+rI_n)\|_F^2=o(nk).
\end{equation}
The diagonal contributes $O(n(k/L)^2)=o(nk)$ by Lemma~\ref{cl:overlap} and \eqref{cl:small}. Nonedges contribute zero and uncovered edges contribute $o(nk)$. For a covered edge of multiplicity $m$ use $(m-1)^2\le m(m-1)$. Summing $m(m-1)$ over edges out of a fixed vertex counts ordered pairs of distinct incident cliques with a choice of a second common vertex. The sum is at most $O(r(k/L)^2)=o(k)$ by the same lemma. This proves \eqref{cl:frob}.

Let $P$ be the orthogonal projector onto the least eigenspace. Since $P(A+rI_n)=0$, we obtain
\[
 \sum_{C\in\mathcal C}\|P\one_C\|^4
 \le \|B^{\mathsf T}PB\|_F^2
 = \|PBB^{\mathsf T}P\|_F^2=o(nk).
\]
The inequality keeps just the diagonal squares, and the equality follows by cyclic invariance of the trace and $P^2=P$. For any clique $C$, the formula $P=(\theta I_n-A+(k-\theta)J/n)/(\theta+r)$ gives
\[
 \|P\one_C\|^2=\frac{|C|}{\theta+r}
    \left(\theta+1-|C|\big(1-(k-\theta)/n\big)\right).
\]
Hence $|C|\le (1+o(1))\lambda$. For $|C|\le0.8\lambda$ the right side is $\Omega(|C|)$, so the sum of $|C|^2$ over these members of $\mathcal C$ is $o(nk)$, as asserted.

Two larger members sharing an edge would supply more than $1.6\lambda-2r-2>\lambda$ common neighbors of its endpoints by Lemma~\ref{cl:overlap}. Thus these members meet pairwise in at most one vertex. We adapt the incidence count of Babai and Wilmes \cite[Lemma~2.1]{bwclique}. Here some edges may be uncovered, and we use the mean number of cliques through a vertex. Let $M$ be the number of maximal cliques of size greater than $0.8\lambda$ and $b_u$ the number of these cliques through $u$. Counting covered edges, incidences and ordered pairs of intersecting cliques, respectively, gives
\begin{equation}\label{cl:incidences}
 M\asymp nk/\lambda^2,\qquad
 \sum_u b_u\asymp nk/\lambda,\qquad
 \sum_u b_u(b_u-1)\le M^2 .
\end{equation}
By Cauchy--Schwarz the last sum is at least $(\sum_u b_u)^2/n-\sum_u b_u=\Omega(nk^2/\lambda^2)$ since $k/\lambda\to\infty$. Comparing with $M^2$ gives $\lambda^2=O(n)$. But $\lambda^2/n=h^{x-1-2y+o(1)}$, leaving only $(x,y)=(2,1/2)$.
\end{proof}

\subsection{Sampling from a common neighborhood}

Choose a uniform ordered edge $(u,w)$ and then choose pins independently and uniformly in $C_{uw}$, with replacement. Let $I_j$ be the intersection of the first $j$ open pin neighborhoods and put $s_j=|I_j|$. The generating edge lies in $I_j$, so $s_j\ge2$. We first study the law of the pins with the edge unobserved.

There are two useful ways to expose this experiment. If we see just the pins, the possible generating edges are precisely the ordered edges inside $I_j$. A tuple giving a dense intersection is therefore more likely than a tuple giving a sparse intersection of the same size. This observation will control the pair probabilities and prevent a sudden drop in size. If instead we fix the generating edge first, we can use \eqref{deficient} to show that the intersection eventually becomes small.

\begin{lemma}[The distribution of the first $j$ pins]\label{cl:prefix}
A specified ordered tuple of $j$ pins has probability $e(I_j)/(nk\lambda^j)$. We have
\[
                   \E(1/s_j)\le 1/(kz^j).
\]
For each fixed $j\ge j_0$, the vector $Z=\one_{I_j}/s_j$ satisfies \eqref{twoz}. For the same $j\ge j_0$ there is a $K=h^{o(1)}$ such that with probability $1-o(1)$ the first $j$ pins satisfy $e(I_j)\ge s_j^2/K$. For every such prefix and every $c>0$,
\begin{equation}\label{jump}
 \Prb(s_{j+1}<c z s_j\mid\text{first $j$ pins})\le Kc .
\end{equation}
\end{lemma}
\begin{proof}
Each ordered edge in $I_j$ can generate the tuple, and every completion by a generating edge has probability $1/(nk\lambda^j)$. Summing over all pin tuples, including those of probability zero, we have $\sum s_j=nk^j$ by choosing a point and then $j$ neighbors of that point. Since $e(I_j)\le s_j^2$,
\[
 \E(1/s_j)\le\frac{\sum s_j}{nk\lambda^j}=\frac1{kz^j}.
\]
For prescribed distinct $p,q$ there are $\lambda^j$ tuples with $p,q\in I_j$ if $p\sim q$, and $\mu^j$ otherwise. Each gives a contribution at most $1/(nk\lambda^j)$ to $\E Z_pZ_q$. This proves \eqref{twoz} since for $j\ge j_0$,
\[
              h(\mu/\lambda)^j=h^{1-j(1-y)+o(1)}\le L_h .
\]

To control a decrease in size, put $F_j=s_j(s_j-1)-e(I_j)$. The edge count in the tuple probability cancels the denominator in the following expectation. Counting ordered nonedges and then their common neighbors gives
\[
 \E\frac{F_j}{e(I_j)}
 =\frac{\sum_{e(I_j)>0}F_j}{nk\lambda^j}
 \le\frac{n(n-k-1)\mu^j}{nk\lambda^j}\le L_h .
\]
As $s_j^2\le2(e(I_j)+F_j)$ on the support of the law, Markov's inequality gives the stated $K$, common to any fixed finite list of indices.

Conditioning only on the first $j$ pins leaves the generating edge uniform over the ordered edges in $I_j$. Thus the next pin equals $p$ with probability $e(I_j\cap N(p))/(\lambda e(I_j))$ by the tuple formula. If $d_{I_j}(p)<czs_j$, the numerator is at most $czs_j d_{I_j}(p)$. Summing the resulting bound gives
\[
       \frac{czs_j\sum_p d_{I_j}(p)}{\lambda e(I_j)}
       =\frac{cs_j^2}{e(I_j)}\le Kc ,
\]
as required.
\end{proof}

\begin{lemma}[An upper bound on the intersection size]\label{cl:shrink}
Under the first alternative of Proposition~\ref{cl:alternatives}, there is a fixed $J_0\ge j_0$ such that $s_{J_0}\le h^{1-c_0}$ with probability bounded below by a positive constant, for some fixed $c_0>0$.
\end{lemma}
\begin{proof}
This time fix a generating edge satisfying \eqref{deficient} and write $C=C_{uw}$. Decrease $\tau$ if necessary so that $\tau<x-2y$, hence $r/\lambda=o(h^{-\tau})$. Fix $0<2\beta<\tau$ and put
\[
 S=\{p:d_C(p)\ge\lambda h^{-\beta}\},\qquad s=|S|.
\]
Apply Cauchy--Schwarz to $\one_S,\one_C$ for the positive semidefinite form $A+rI_n$. Its mixed term is at least $e(S,C)$, so
\[
 s^2\lambda^2h^{-2\beta}\le(s^2+rs)(e(C)+r\lambda)
            \le 2(s^2+rs)\lambda^2 h^{-\tau}.
\]
Absorbing the $s^2$ term gives $s=O(rh^{2\beta-\tau})$. In particular $s\le h^{1-c_0}$ for some fixed $c_0>0$ since $y<1$.

For $p\notin S$ each pin belongs to $N(p)$ with probability less than $h^{-\beta}$, independently given the edge. Choose $J_0\ge j_0$ with $\beta J_0>x+1$. Then $\Prb(I_{J_0}\not\subseteq S\mid u,w)\le nh^{-\beta J_0}=o(1)$, uniformly over the edges in \eqref{deficient}. These edges have positive proportion.
\end{proof}

We now need both size estimates at the same index. At $j_0$ the lower bound on $s_j$ is available, while at $J_0$ we know that the upper bound holds with positive probability. We choose the first \emph{deterministic} index at which the latter happens along a subsequence. This choice keeps the sampling law of Lemma~\ref{cl:prefix} intact.

\begin{lemma}[Choosing the number of pins]\label{cl:first}
Under the first alternative, on a subsequence a set $I_j$ with fixed $j_0\le j\le J_0$, conditioned on a size event of probability bounded below, satisfies Lemma~\ref{cl:target}.
\end{lemma}
\begin{proof}
Choose the least $j$ in this interval for which $\Prb(s_j\le h^{1-c_1})$ has positive limsup for some fixed $c_1>0$. Lemma~\ref{cl:shrink} ensures existence. Pass to a subsequence on which this probability is bounded below.

We claim that $s_j\ge h^{1-y-o(1)}$ with probability $1-o(1)$. If $j=j_0$, Markov's inequality applied to $1/s_j$ gives $s_j\ge kz^j/\log h$ with this probability. Use \eqref{cl:range}. Otherwise, for every fixed $\eta>0$ we have $\Prb(s_{j-1}\le h^{1-\eta})\to0$ by minimality. Taking $\eta$ to zero sufficiently slowly gives $s_{j-1}\ge h^{1-o(1)}$ with probability $1-o(1)$. By \eqref{jump} with $c=1/(K\log h)$, except with probability $o(1)$ we also have $s_j\ge zs_{j-1}/(K\log h)$. This proves the claim.

Condition only on the two size bounds in \eqref{landing}, with the deterministic lower cutoff just obtained. The event has probability bounded below, so \eqref{twoz} from Lemma~\ref{cl:prefix} persists up to a constant factor. Condition \eqref{deficient} was used only to prove Lemma~\ref{cl:shrink}. The conditional law is uniform on admissible tuples consisting of the generating edge and $j$ pins. The last $j$ coordinates alone define $I_j$, but we charge all $j+2$ coordinates.
\end{proof}

\subsection{Sampling from a line at the first boundary}\label{linecase}

Assume the second alternative of Proposition~\ref{cl:alternatives}. Here
\[
 n=h^{3+o(1)},\quad k=h^{2+o(1)},\quad
 \lambda=h^{3/2+o(1)},\quad \mu=h^{1+o(1)}.
\]
Call each maximal clique of size greater than $0.8\lambda$ a \emph{line}. Keep $M,b_v$ from \eqref{cl:incidences}. We have $M=h^{2+o(1)}$ and $\max_v b_v=O(k/\lambda)$ since the lines through $v$ are disjoint off $v$. In particular
\begin{equation}\label{cl:flags}
           \sum_v b_v(b_v-1)\asymp n(k/\lambda)^2
\end{equation}
by the lower bound in the proof of Proposition~\ref{cl:alternatives}. We shall only need the given partial covering of the edges.

If every chosen pin lies on the same large clique, almost the whole clique can survive every intersection. Here we use the clique itself as a set from which to sample. We must first recognize it from an edge, since prescribing all its points would be too expensive.

\begin{lemma}[Recognizing the covering lines]\label{cl:recognition}
An ordered edge on a line defines that line. The set of such edges, incidence and equality of represented lines are definable with a bounded number of variables.
\end{lemma}
\begin{proof}
For an ordered edge $(a,b)$ use closed neighborhoods to define
\[
 L_{ab}=\{c:|N[a]\cap N[b]\cap N[c]|>\lambda/2\}.
\]
Both endpoints belong to $L_{ab}$. If $a,b$ lie on a line $L$, then $L\subseteq L_{ab}$. Each $c\notin L$ has a nonneighbor on $L$ by maximality and thus at most $\mu$ neighbors on $L$. There are at most $\lambda+2-|L|$ other points of $N[a]\cap N[b]$, so $c$ fails the test since $\mu+\lambda+2-|L|<\lambda/2$. Hence $L_{ab}=L$. It now suffices to test that $L_{ab}$ is a maximal clique of size greater than $0.8\lambda$. The test, membership and comparison by equality of the point sets all use boundedly many variables.
\end{proof}

\begin{lemma}[Sampling on a line]\label{cl:second}
Under the second alternative, a uniform sample from a definable set of ordered triples gives a set $I$ satisfying Lemma~\ref{cl:target}.
\end{lemma}
\begin{proof}
Choose a uniform ordered edge $(a,b)$ on lines and take its unique line $L$. Independently choose a uniform point $p$. Put $I=\varnothing$ if $p\in L$. Otherwise put
\[
      I=\{v\in L:\text{some line through $v$ contains $p$}\}.
\]
For $p\notin L$ this amounts to testing whether $(v,p)$ is an edge on a line, as in Lemma~\ref{cl:recognition}. Write $s=|I|$.

Each line $L$ has probability $|L|(|L|-1)/\sum_{L'}|L'|(|L'|-1)\asymp1/M$. For $v\in L$ the number of choices of $p$ giving $v\in I$ is
\[
         \sum_{L'\ni v,\ L'\ne L}(|L'|-1)\asymp\lambda(b_v-1).
\]
Indeed these lines are disjoint off $v$ and meet $L$ only at $v$. Summing over $L$ counts each $v$ exactly $b_v$ times. By \eqref{cl:incidences} and \eqref{cl:flags},
\[
 \E s\asymp\frac{\lambda}{Mn}\sum_v b_v(b_v-1)
       \asymp \frac{k\lambda}{n}=h^{1/2+o(1)} .
\]

Distinct $v,w$ can both occur only if they determine the sampled line. Choose a second line through each of $v,w$. The two second lines are distinct, since otherwise each would contain $v,w$. They meet in at most one possible $p$. Hence
\[
 \Prb(v,w\in I)\le O\left(\frac{(k/\lambda)^2}{Mn}\right)
                \le h^{-4+o(1)} .
\]
Only the $nk$ ordered adjacent pairs can contribute, giving $\E s^2\le\E s+nk h^{-4+o(1)}\le h^{1+o(1)}$.

Put $m=\E s$ and $\pi=m^2/(4\E s^2)\ge h^{-o(1)}$. Paley--Zygmund gives $\Prb(s\ge m/2)\ge\pi$, and Markov's inequality gives $\Prb(s>2m/\pi)\le\pi/2$. Thus the event $\mathcal H=\{m/2\le s\le 2m/\pi\}$ has probability at least $\pi/2$. On this event $s=h^{1/2+o(1)}$, giving \eqref{landing} with $c_1=1/4$. Under the conditional law $Z=\one_I/s$ satisfies, for $v\sim w$,
\[
 \E[Z_v Z_w\mid\mathcal H]\le
 \frac{4\Prb(v,w\in I)}{m^2\Prb(\mathcal H)}
      \le h^{-5+o(1)}=\frac{h^{o(1)}}{nk}.
\]
Distinct nonadjacent points have zero joint probability, giving \eqref{twoz}. By Lemma~\ref{cl:recognition} the admissible triples $(a,b,p)$ are definable. Sampling uniformly from them uses three pins regardless of $\Prb(\mathcal H)$.
\end{proof}

\subsection{Proofs of the main theorems}

\begin{proof}[Conclusion of the proof of Theorem~\ref{universal}]
Suppose that no uniform bound exists. We may then choose a sequence $G_i$ of nontrivial, nongraphic strongly regular graphs with $\mathcal B(G_i)>i$. Theorem~\ref{main} and the reductions of Section~\ref{new} allow us to pass to a subsequence satisfying \eqref{walk:limits} with $y<1$. Proposition~\ref{mom:reduction} leaves only the parameters in \eqref{cl:range} with the stated additional alternative on $x,y$.

Under the first alternative of Proposition~\ref{cl:alternatives}, Lemma~\ref{cl:first} gives a set $I$ satisfying Lemma~\ref{cl:target}. Under the second alternative, Lemma~\ref{cl:second} gives such a set. In either case the level sets of $hA\one_I/|I|$ are definable by counting $I$ and $N(u)\cap I$. Lemma~\ref{usable} gives a bound on $\mathcal B(G_i)$ along an infinite subsequence, a contradiction.

The order of these quantifiers matters. The number of iterations in Section~\ref{mom:gain}, for instance, may grow when $x-d$ tends to zero. On the final subsequence the limiting exponents, the case, the number of pins per sample and a positive lower bound on the probability of progress are all fixed. A finite bound on that subsequence suffices to contradict $\mathcal B(G_i)>i$. No uniform estimate over the possible limiting exponents was assumed.
\end{proof}

\begin{proof}[Proof of Theorem~\ref{thm:logarithmic_base}]
Let $P$ be the tuple furnished by Theorem~\ref{universal}, and let $S$ consist of its distinct entries. Suppose that $\varphi\in\Aut(G)$ fixes $S$ pointwise. For each $u\in V$ choose a formula $\psi_u(x;P)$ whose unique solution in $G$ is $u$. Since $\varphi$ preserves adjacency, equality and the number of solutions of every formula, we have
\[
 G\models\psi_u(u;P)\quad\Longrightarrow\quad G\models\psi_u(\varphi(u);P).
\]
Uniqueness gives $\varphi(u)=u$. This holds for every $u$, so $S$ is a base.

We have thus obtained the single set of prescribed vertices sought in the introduction. The test may depend on $u$, but its parameters all belong to $S$. By \eqref{eq:base_order},
\[
 b(G)\le |S|\le C\log_2 n,\qquad
 |\Aut(G)|\le n^{|S|}\le 2^{C(\log_2 n)^2}.
\]
The same order bound holds for every subgroup of $\Aut(G)$, in particular for every elementary abelian subgroup. This proves Conjectures~\ref{conj:babai1} and~\ref{conj:babai2}.
\end{proof}
\section{Sharpness of the two group bounds}\label{sharp}

How much can we hope to save in the number of pins? Babai \cite[Proposition~1.12]{BABAI2015560} gave examples with $\exp(\Omega((\log n)^2))$ automorphisms. For the family below we can determine exactly which sets of vertices form a base. In fact the simplest signature we considered in Section~\ref{sec:restricted_walks_intro}, adjacency to the prescribed vertices, already distinguishes all the vertices as soon as the pins form a base.

\begin{proposition}\label{symplectic}
For each $m\ge3$ there is a nontrivial, nongraphic strongly regular graph on $n=2^{2m}-1$ vertices with base size $2m$. Its automorphism group is $\operatorname{Sp}(2m,2)$ and contains an elementary abelian subgroup of order $2^{m(m+1)/2}$.
\end{proposition}
\begin{proof}
Let $V=\mathbb F_2^{2m}$ and let $B$ be a nondegenerate alternating form on $V$. On $V\setminus\{0\}$ join $x$ and $y$ when $B(x,y)=1$. Distinct nonzero vectors are independent over $\mathbb F_2$, so the two corresponding functionals are independent. Hence
\[
 n=2^{2m}-1,\quad k=2^{2m-1},\quad \lambda=\mu=2^{2m-2}.
\]
Both the graph and its complement are connected, since $\mu>0$ and $n-2k+\lambda>0$. The smaller of their degrees is $2^{2m-1}-2$, which exceeds $2\sqrt{2n}$ for $m\ge3$. By the formulas in Section~\ref{sec:babai_conjectures}, the smaller degree of a graphic graph is at most $2\sqrt{2n}$.

\topic{Which sets are bases?}
For a set $S$ of prescribed vertices, the adjacency signature of $x$ is the word $(B(x,s))_{s\in S}$. Two vertices $x,y$ have the same word precisely when $x+y$ is orthogonal to the span of $S$. In particular, any spanning set distinguishes all the vertices and is a base.

Conversely, suppose that $S$ does not span $V$. Choose a nonzero vector $w$ orthogonal to its span. The transvection
\[
 \tau_w(x)=x+B(x,w)w
\]
fixes $S$ pointwise and moves every $x$ with $B(x,w)=1$. Such an $x$ exists by nondegeneracy. Since $B(w,w)=0$, the map $\tau_w$ is an involution and $B(\tau_w(x),\tau_w(y))=B(x,y)$. Thus it gives a nonidentity automorphism fixing all the pins. We have proved
\[
 S\text{ is a base}\quad\Longleftrightarrow\quad \langle S\rangle=V,
 \qquad b(G)=2m=\log_2(n+1).
\]

\topic{How many automorphisms are there?}
Extend a graph automorphism $g$ by $g(0)=0$. The values of $B$ are determined by adjacency, including zero on the diagonal. Thus for all $z$ we have
\[
 B(g(x+y),g(z))=B(g(x)+g(y),g(z)).
\]
Nondegeneracy gives additivity, hence linearity. Conversely, every invertible linear map preserving $B$ preserves adjacency. Hence $\Aut(G)=\operatorname{Sp}(2m,2)$.

To count these maps, fix an ordered symplectic basis. Its image can be any ordered symplectic basis and determines the map uniquely. In dimension $2i$ there are $2^{2i}-1$ choices for a nonzero vector and $2^{2i-1}$ choices of a partner pairing to one. Continue in their orthogonal complement. This gives
\[
 |\operatorname{Aut}(G)|=\prod_{i=1}^m(2^{2i}-1)2^{2i-1}
 =2^{2m^2+m+O(1)}=n^{(1/2+o(1))\log_2 n}.
\]
The bounded error follows from convergence of $\sum_i|\log(1-2^{-2i})|$.

To see how large an elementary abelian group can be, use symplectic coordinates. For $a,b,c,d\in\mathbb F_2^m$ we have
\[
 B((a,b),(c,d))=a^{\mathsf T}d+b^{\mathsf T}c .
\]
For each symmetric binary $m\times m$ matrix $S$ put $g_S(a,b)=(a+Sb,b)$. The extra term in the pairing is $b^{\mathsf T}(S^{\mathsf T}+S)d=0$, and $g_Sg_T=g_{S+T}$. The resulting elementary abelian subgroup has order
\[
       2^{m(m+1)/2}=2^{(1/8+o(1))(\log_2 n)^2}.
\]
\end{proof}
\section{Weisfeiler--Leman dimension of rigid strongly regular graphs}\label{rigid}

In the symplectic graph, an adjacency signature has a direct interpretation. If $x$ and $y$ have the same signature and $B(x,y)=1$, the transvection with $w=x+y$ interchanges them. More generally, whenever the signatures fail to separate all vertices, some nonidentity automorphism fixes every pin.

What happens at the other extreme, when even the empty set is a base? We shall construct rigid graphs for which one still needs logarithmically many variables to identify the graph. The reason is easiest to see in terms of a system of linear equations. Within a single graph, the homogeneous system has only the zero solution. Between two different graphs, the corresponding inhomogeneous system can be inconsistent even though the parts accessible to a small number of variables have solutions that can be extended as the variables move.

Throughout this section logarithms have base two and all vector spaces are over $\mathbb F_2$. We use $h$ for a dimension parameter local to this section.

\begin{theorem}\label{rigid:main}
For every sufficiently large $m$, put $N=2^m$, $n=N^2$, $r=4m^2$, $D=\binom{m+1}2$ and
\[
 b_0=\left\lceil\sqrt{2m(\log m+10)}\right\rceil,\qquad
 t=\lceil\sqrt{2m}\rceil,\qquad
 q=\left\lfloor\frac{m-b_0}2\right\rfloor-t,\qquad
 h=\left\lfloor\frac{m+1}2\right\rfloor .
\]
There are $2^{r-D}$ pairwise nonisomorphic rigid primitive strongly regular graphs with parameters
\[
 (N^2,\ N(N-1)/2,\ N(N-2)/4,\ N(N-2)/4)
\]
that $(q+t-1)$-WL cannot distinguish from one another. Each member satisfies
\[
 q+t\le \dim_{\mathrm{WL}}(G)\le h+1,\qquad
 \dim_{\mathrm{WL}}(G)=\bigl(\tfrac14+o(1)\bigr)\log n .
\]
\end{theorem}

The two bounds agree to first order, since $q+t=m/2-O(\sqrt{m\log m})$, $h+1=m/2+O(1)$ and $\log n=2m$. For the dimension bound only the sum $q+t$ matters. The separate choice of $t$ will allow us to count how many vertices remain indistinguishable after some have been pinned.

\subsection{The game and the equations}

We use the bijective pebble game. In each round Spoiler removes a pair of pebbles, possibly unused. Duplicator gives a bijection agreeing with the remaining matches. Spoiler selects a vertex and the two pebbles are placed on the corresponding vertices. The matches must preserve equality and adjacency in both directions. With $k\ge3$ pairs, Duplicator can play indefinitely precisely when the graphs agree in counting logic $C^k$, or equivalently in $(k-1)$-dimensional refinement with joint replacement \cite{cfi,heller}. A pin is a permanent match.

We partition the vertices into $N$ sets of size $N$, called \emph{fibers}. Each fiber is a copy of $\mathbb F_2^m$. The graph will determine the index of each fiber and the differences between its points. This leaves an isomorphism free to choose one translation in each fiber. Most of the edges between fibers will force those translations to come from a single alternating form $M$. The remaining edges will impose equations on $M$.

There are three steps to the proof. We first choose the equations and realize them by edges of a strongly regular graph. We then show how Duplicator can answer each move by solving only some of the equations. Finally, we show how Spoiler can detect an inconsistency with roughly half as many pebbles as there are vectors in a basis of the underlying space. This last step must work even against a graph outside the family.

\subsection{Choosing the equations}
Let $V=\mathbb F_2^m$, $L=\mathbb F_2\oplus V$, $p_i=(1,i)$, $\widehat v=(0,v)$, and $W=\bigwedge^2 L$. In characteristic two we identify a wedge $u\wedge v$ with the alternating matrix $uv^{\mathsf T}+vu^{\mathsf T}$. Equivalently it is a bilinear form on $L^*$. The dual $W^*$ consists of alternating forms on $L$.

The lift $p_i$ lets us work linearly with affine combinations of fiber indices. For example, $p_i+p_j+p_k=p_{i+j+k}$. We write $M(u\wedge v)=M(u,v)$ for the pairing between $W^*$ and $W$. The equation at a selected index $i_s$ will specify $M(p_{i_s},\widehat{\ell_s})$ for some direction $\ell_s$.

Why do we need a rank condition on sums of equations? Suppose the indices currently represented by pebbles have lifts spanning $U$. Knowing the rows $M(u,\cdot)$ for $u\in U$ gives exactly the values of $M$ on $U\wedge L$. Every vector in this space has rank at most $2\dim U$. Indeed, in a basis $u_1,\ldots,u_a$ of $U$ we can write such a vector as $\sum_{i=1}^a u_i\wedge v_i$, and each summand has rank at most two.

Put $J=\lceil(m+b_0)/2\rceil$. We want every sum of at most $2J$ equations visible to $q+t$ pebbles to involve at most $J$ terms after cancellation. The factor two will allow us to add two such sums without losing this property.

\begin{lemma}\label{rigid:test}
There are $r$ distinct $i_s\in V$ spanning $V$ affinely, and $\ell_s\ne0$ in $V$, such that the $z_s=p_{i_s}\wedge\widehat{\ell_s}$ span $W$. For $Zx=\sum_s x_s z_s$ and Hamming weight $|x|$,
\[
 Zx\ne0 \quad(1\le |x|\le J),\qquad
 \operatorname{rank}(Zx)>2(q+t) \quad(J<|x|\le 2J).
\]
\end{lemma}
\begin{proof}
Choose all $i_s$ and $\ell_s$ independently and uniformly in $V$, allowing repetitions and zero vectors for the moment.

\topic{Short sums.}
Fix a support of size $j$. Project onto $\bigwedge^2 V$ by dropping the leading coordinate, so the projected sum is $\sum_s i_s\wedge\ell_s$ over the support. Condition on the $i_s$ and let their span be $U$ of dimension $a$. The sum is uniform on $U\wedge V$, since the map from the second endpoints onto this space is linear and surjective. Extending a basis of $U$ to a basis of $V$ gives
\[
 \dim(U\wedge V)=\binom m2-\binom{m-a}2=ma-a(a+1)/2 .
\]

There are at most $4\cdot 2^{a(m-a)}$ subspaces of dimension $a$, by counting ordered bases and using $\prod_{i\ge1}(1-2^{-i})>1/4$. A fixed subspace contains all $j$ first endpoints with probability $2^{-(m-a)j}$. Thus the probability of any specified value of the projection is at most
\[
 4\sum_{a=0}^{\min(m,j)}2^{-mj+aj-a(a-1)/2}
 \le 4(m+1)
 \begin{cases}
  2^{-mj+j(j+1)/2}&j\le m,\\
  2^{-\binom m2}&j\ge m .
 \end{cases}
\]
The maximum summand occurs at the last index. Summing the bounds for a zero projection over supports of sizes $1$ to $m$ gives at most $4(m+1)\sum_{j=1}^m(r2^{-(m-1)/2})^j=o(1)$.

\topic{Sums of intermediate length.}
Now fix a support of size $J<j\le 2J$ and put $b=b_0$. The projected matrix is $A\Omega A^{\mathsf T}$, where $A$ is the uniform $m$ by $2j$ matrix of paired endpoints and $\Omega$ exchanges the columns in each pair. If its rank is at most $2(q+t)\le m-b$, some $b$-space $B$ belongs to its kernel. There are at most $4\cdot2^{b(m-b)}$ choices.

For fixed $B$, choose a basis of the domain of $A^{\mathsf T}$ starting with $B$. The first $b$ images are sampled independently and uniformly. They need not be linearly independent. Their rank is $b-s$ with probability at most $4\cdot 2^{-s(2j-b+s)}$, by counting possible kernels of dimension $s$. Given that rank, their span $R$ is a uniform $(b-s)$-space. For $B$ to lie in the required kernel, $R$ must be totally isotropic for $\Omega$. Writing $a=b-s$, for a uniformly chosen ordered independent $a$-tuple this happens with probability at most
\[
 \frac{\prod_{i=0}^{a-1}2^{2j-i}}{\prod_{i=0}^{a-1}(2^{2j}-2^i)}
 \le 4\cdot2^{-\binom a2}.
\]
Each new vector must be orthogonal to the earlier ones. The remaining $m-b$ images must lie in $R^\perp$, with conditional probability $2^{-(b-s)(m-b)}$. Combining all factors gives the following bound for one support
\[
 64\sum_{s=0}^b
 2^{-s(2j-m+s)-\binom{b-s}2}
 \le 64(b+1)2^{-\binom b2},
\]
since $2j-m\ge b$. For all these supports together the bound is
\[
 64(b+1)(2J+1)
       \left(\frac{er}{2J}\right)^{2J}2^{-\binom b2}=o(1).
\]
Indeed $2J=m+O(\sqrt{m\log m})$ and the positive exponential term has logarithm $m\log m+m\log(4e)+o(m)$. The negative term contributes at most $-m\log m-10m+o(m)$. Projection cannot increase rank.

\topic{Spanning and distinctness.}
For any nonzero alternating form $M$ on $L$, the affine function $i\mapsto M(p_i,\widehat{\cdot})$ is nonzero somewhere. Otherwise $\widehat V$ is in the radical and the form factors through a one-dimensional quotient. At least half the $i$ give a nonzero linear functional, and for each of these exactly half the $\ell$ give value one. Thus one test detects $M$ with probability at least $1/4$. The probabilities of missing the wedge span, missing the affine span, or repeating an index sum to at most $2^D(3/4)^r+2^{m+1-r}+\binom r2/N=o(1)$. Singletons already exclude $\ell_s=0$.
\end{proof}

\subsection{Constructing the graph}\label{rigid:graph}
Our starting point is the construction of strongly regular graphs from affine designs due to Wallis and Fon-Der-Flaass \cite{wallis,fdf}. This construction also underlies a result of Cai, Guo, Gavrilyuk and Ponomarenko \cite{cggp}. For infinitely many $n$ they obtain $n^{\Omega(n^{2/3})}$ pairwise nonisomorphic graphs with the same parameters, each identified by $4$-WL. We shall see how a choice of directions in an affine design can force the dimension to grow with $n$.

Take the hyperplanes of $V$ as our design. Consider two fibers with distinct indices $i$ and $j$. In each fiber the functional $x\mapsto(i+j)\cdot x$ splits the vertices into halves. We join the two halves of the first fiber to the two halves of the second in one of the two possible orders. We shall change the functional at one end of certain pairs, keeping the property that at each fiber every nonzero functional occurs once.

For example, adding a fixed $\ell\ne0$ to the directions at columns $j$ and $j+\ell$ in row $i$ simply exchanges the two directions $i+j$ and $i+j+\ell$. It leaves the set of directions in that row unchanged. By making a different number of exchanges in each selected row, we shall also be able to recognize the selected indices from the graph.

Call the $i_s$ marked and all other indices clean. For each $s$, take $s$ disjoint pairs of clean indices $\{j,j+\ell_s\}$ and denote their union by $E_s$. This is possible since at least $N/2-r$ pairs are clean. Sets for different marks may overlap. The set $T$ of clean indices outside every $E_s$ has size at least $N-r-r(r+1)>N/2$. In particular $T+T=V$ and its lifts span $L$.

In row $i$ set $a_i(j)=i+j$, except that $a_{i_s}(j)=i_s+j+\ell_s$ on $E_s$. This exchanges directions in pairs, so $a_i$ is a permutation with $a_i(i)=0$. We call $c$ the \emph{phase array}. Take it to be a symmetric array with zero diagonal and set, for $i\ne k$,
\[
                 c_{ik}=\sum_{1\le a<b\le m} i_a i_b k_a k_b .
\]
For a bit vector $b\in\mathbb F_2^r$, obtain $c^b$ by adding $b_s$ to the unordered entries $\{i_s,j\}$ for $j\in E_s$. Define $G_b$ on $V\times V$ by its binary adjacency matrix
\begin{equation}\label{rigid:adj}
 A_b((i,x),(j,y))=a_i(j)\cdot x+a_j(i)\cdot y+c^b_{ij}.
\end{equation}
We call $\{i_s,j\}$ with $j\in E_s$ a \emph{switched pair}, even when $b_s=0$. The direction changes at every such pair. The bit $b_s$ determines whether the adjacency relation across the pair is also complemented.

Write $F_i=\{i\}\times V$. The bit $c^b_{ij}$ chooses which halves to join. For instance, when it is zero, a point with $a_i(j)\cdot x=1$ is joined precisely to those points of $F_j$ with $a_j(i)\cdot y=0$.

Each vertex has $N/2$ neighbors in every other fiber and none in its own. For two distinct vertices $(i,x),(i,x')$ and $j\ne i$, the neighborhoods in $F_j$ agree exactly when $a_i(j)\cdot(x+x')=0$. Of the $N/2$ directions orthogonal to $x+x'$, one is zero. Thus the two vertices have identical neighborhoods in $N/2-1$ other fibers and disjoint ones in the rest. For vertices in different fibers every third fiber contributes $N/4$ common neighbors by independence of its two directions. The two counts coincide, since
\[
 \left(\frac N2-1\right)\frac N2=(N-2)\frac N4.
\]
This yields the parameters in Theorem~\ref{rigid:main}. The common-neighbor numbers for nonadjacent pairs in the graph and its complement are both positive. Both degrees are asymptotic to $n/2$, so the graphs are nongraphic for large $m$.

\subsection{Recovering the fibers and their names}

So far the coordinates have been part of the construction. An isomorphism is given only the graph. We must recover first the partition into fibers and then the name of each part. The first task explains the quadratic expression chosen for $c_{ik}$, and the second explains why we performed exactly $s$ exchanges in row $i_s$.

\begin{lemma}\label{rigid:labels}
For this $c$ and all $b$, for each $i$ there is a parameter-free counting formula of absolute constant width defining $F_i$ simultaneously in all the graphs $G_b$. Formula length is unrestricted.
\end{lemma}
\begin{proof}
\topic{Recovering the partition.}
Write $R_u$ for the binary adjacency row of $u$. For distinct vertices $u,v$, let $\nu(u,v)$ be the number of unordered pairs of distinct vertices whose row sum equals $R_u+R_v$. If $u$ and $v$ belong to the same fiber, their row sum is constant on each fiber. If they belong to distinct fibers $F_i,F_j$, its linear part on $F_k$ is $a_k(i)+a_k(j)\ne0$, so it is nonconstant on every fiber. We will detect the first kind of pair by the frequency with which its row sum occurs.

Suppose that two pairs crossing fibers have the same row sum. Comparing linear parts on any clean fiber gives $i+j=i'+j'$. If the unordered index pairs differ, we obtain four distinct indices with sum zero. For $k\in T$ outside these four indices, evaluate the two row sums at $(k,0)$. All the terms involving vertex coordinates are affine in $k$. Equality would therefore force the sum of the four corresponding rows of $c$ to agree with an affine function on these $k$.

To rule this out, write the four indices in the form $u,u+x,u+y,u+x+y$ for independent $x,y$. Outside the four diagonal positions, the sum of the four rows of $c$ agrees with a quadratic polynomial in $k$ whose coefficient at $k_a k_b$ is $x_a y_b+x_b y_a$. Some such coefficient is one. Varying those two coordinates gives $N/4$ disjoint four-point faces. The polynomial sums to one on each face, whereas every affine function sums to zero. Hence the polynomial differs from each affine function at least $N/4$ times. Since $4+|V\setminus T|\le 4+r+r(r+1)<N/4$ for large $m$, a disagreement remains in $T$ outside the four diagonal positions. No switch enters $T$.

It follows that the unordered pair of indices is determined by the row sum. Once we choose the vertex in the first fiber, the other row is fixed. Distinct vertices have distinct rows since $k>\max(\lambda,\mu)$ for the graph parameters. Hence $\nu(u,v)\le N$ for every pair crossing fibers.

For a pair with difference $v\ne0$ in a clean fiber $F_i$, its sum on $F_k$ equals $(i+k)\cdot v$. At least $N/2-r$ clean fibers have the same value of $i\cdot v$, and each supplies $N/2$ pairs. Thus $\nu>N$ there. In the auxiliary graph on the original vertices whose edges are the pairs with $\nu>N$, a vertex of degree $N-1$ exists and its closed neighborhood is a full fiber. Every such neighborhood is a fiber, since the auxiliary graph has no edges between fibers. Two vertices belong to the same fiber precisely when the sum of their rows is constant on one such neighborhood. This defines the fiber equivalence relation without choosing a particular neighborhood.

\topic{Recovering the indices.}
Knowing the partition allows us to compare columns on a single fiber. Two columns represent the same linear functional if they differ by a constant. We can thus make the following tests without choosing origins in the fibers.

For each $i$, write $d_i(j)$ for the column on $F_i$ of any vertex of $F_j$, modulo constant columns. It represents $a_i(j)$ as a linear functional. Ask each $i$ for the unique $w$ such that $d_i(w)=d_i(x)+d_i(y)+d_i(z)$. Every clean row returns $x+y+z$. Since more than half the rows are clean, a strict majority returns $P(x,y,z)=x+y+z$. For each $i,j$, the majority over $x$ of
\[
 d_i(x)+d_i(P(x,i,j))
\]
represents $i+j$, because at most $4r$ choices encounter a changed direction. Indeed, for fixed $i$ at most $2r$ directions changed, and $x\mapsto P(x,i,j)$ is a permutation. Hence it suffices to test whether the majority value equals $d_i(j)$. The number of disagreements with $d_i(j)$ as $j$ varies is $2s$ at $i_s$ and zero at every clean index. This names each mark, and closure under $P$ names all indices since the marks span affinely.

\topic{The number of variables.}
 The test $\nu>N$ counts ordered pairs and compares with $2N$. A count of pairs can be expressed by disjoining the possible histograms of numbers of second witnesses for each first witness, using nested single-variable counts. Constancy and equality modulo constants use two universally quantified test vertices. Quantifying an index uses one representative, and counting indices multiplies thresholds by $N$. Majority disagreement can be tested directly by constancy of a sum of three columns. The formulas naming old classes can be substituted into the next application of $P$ with bound variables reused locally. All these definitions require only an absolute number of names.
\end{proof}
\subsection{The isomorphism equations and rigidity}\label{rigid:iso}
Any isomorphism between two members of the family preserves each fiber by Lemma~\ref{rigid:labels}. Within $F_i$ the difference of the rows of two vertices, evaluated on all fibers, records all linear functionals of their label difference. Since the indices $j$ of the test fibers are fixed and $a_i$ is a permutation, every label difference is preserved. Hence the map on each fiber is a translation $x\mapsto x+t_i$. Set
\[
 w_i(a,v)=(ai+v)\cdot t_i,\qquad w_i(p_i)=0 .
\]

Indeed every linear functional on $L$ vanishing at $p_i$ has this form for a unique $t_i$. Put $\delta=b+b'$. Substituting the translations into \eqref{rigid:adj} gives
\[
 \begin{aligned}
 w_i(p_j)+w_j(p_i)&=0 &&\text{on unswitched pairs},\\
 w_{i_s}(p_j)+w_j(p_{i_s})+w_{i_s}(\widehat{\ell_s})&=\delta_s &&(j\in E_s).
 \end{aligned}
\]
We first solve all the equations in the first line at once. Choose a basis of $L$ among the lifts of $T$. Every pair meeting $T$ is unswitched. On the basis, the rows $w_i$ therefore give a symmetric matrix with zero diagonal, defining an alternating form $M$ on $L$. For any other index $i$ and any basis lift $p_j$,
\[
 w_i(p_j)=w_j(p_i)=M(p_j,p_i)=M(p_i,p_j).
\]
Thus $w_i=M(p_i,\cdot)$ on all of $L$. The first two terms on the second line cancel, leaving just one equation for each mark, regardless of how many pairs were switched there.
\begin{equation}\label{rigid:global}
 M(z_s)=b_s+b'_s,\qquad 1\le s\le r .
\end{equation}
Conversely any solution gives the translations by $v\cdot t_i=M(p_i,\widehat v)$. The map $M\mapsto (M(z_s))_s$ has rank $D$ by Lemma~\ref{rigid:test}. For $b=b'$ the only solution is therefore $M=0$, which gives the identity. For arbitrary $b,b'$ we obtain an isomorphism precisely when $b+b'$ lies in the image. This proves rigidity and gives $2^{r-D}$ isomorphism types.

\subsection{Why the game misses an inconsistent system}\label{rigid:game}

Take one graph from each coset of the image of $M\mapsto(M(z_s))_s$. We shall give Duplicator a strategy between any two of them. If the pebbles occupy fibers whose lifts span $U$, they can test the values of a form on $U\wedge L$. We require a partial form on just this space to respect all short sums of the equations visible there.

Set $\delta=b+b'$. For $U\le L$ of dimension at most $q+t$ define
\[
 D_U=U\wedge L,\qquad
 P_U=\{x\in\mathbb F_2^r: |x|\le 2J,\ Zx\in D_U\}.
\]

The vector $x$ specifies a sum of equations. Its left hand side is evaluated on $Zx$ and its right hand side is $\delta\cdot x$. We require the partial solution to respect just the sums in $P_U$.

\topic{Consistency.}
Every element of $D_U$ has rank at most $2(q+t)$. By Lemma~\ref{rigid:test}, each $x\in P_U$ therefore has weight at most $J$. If $x,y\in P_U$, then $|x+y|\le2J$ and $Z(x+y)\in D_U$. Thus $x+y\in P_U$, and its weight is again at most $J$. This proves that $P_U$ is a subspace. The first assertion about short sums in Lemma~\ref{rigid:test} makes $Z$ injective on it. Consequently
\[
 f(Zx)=\delta\cdot x\qquad(x\in P_U)
\]
defines a linear functional on $Z(P_U)$. Call any extension to $D_U$ an admissible functional.

\topic{Extension.}
A solution chosen afresh after every move could change an earlier match. To see why we can retain these matches, let $U\le U'$ with $\dim U'\le q+t$. Then
\begin{equation}\label{rigid:intersection}
 Z(P_{U'})\cap D_U=Z(P_U).
\end{equation}
Indeed the weight cutoff in the two definitions is the same. If $x\in P_{U'}$ and $Zx\in D_U$, then $x\in P_U$. Thus an admissible functional on $D_U$ agrees with the prescribed values on the intersection in \eqref{rigid:intersection}. We can combine the two functionals on the sum of their domains and extend linearly to $D_{U'}$.

\topic{One round of the game.}
Once a pebble pair is lifted, restrict the current functional to the domain of the remaining matches. For each possible next fiber $F_i$, extend it to the space corresponding to $U+\langle p_i\rangle$, where $U$ now denotes the span of the remaining lifts. Write $f_i$ for that extension. On $F_i$ use the translation determined by
\[
 v\cdot t_i=f_i(p_i\wedge\widehat v)\qquad(v\in V).
\]
The different extensions need only agree on the old domain. Since each gives a permutation of its own fiber, these translations together give one bijection before Spoiler chooses a vertex. After the choice, keep just the extension for the selected fiber.

For any two represented indices $i,j$, the two ordinary shift terms in \eqref{rigid:adj} are both $f(p_i\wedge p_j)$ and cancel. At a switch the extra term is $f(z_s)=\delta_s$, by the prescription for the word of weight one at $s$. Equality is preserved because the maps within fibers are translations. Starting with the zero functional on the zero space, Duplicator can therefore play indefinitely with $q+t$ pebble pairs. This proves the lower bound in Theorem~\ref{rigid:main}.

\subsection{How many vertices can the pins distinguish?}

The dimension lower bound already implies that few pins cannot define \emph{all} the vertices with a fixed number of additional variables. We can say more. Even within a single graph, the number of different types visible with these resources is a vanishing fraction of the number of vertices.

A unary counting type records the truth values at a vertex of all unary counting formulas with the stated number of names and the given constants. The next estimate connects the game to Theorem~\ref{universal}.

\begin{proposition}\label{rigid:pins}
Let $d<q$ vertices be named in one graph $G_b$. With $q-d$ remaining variable names, the number of unary counting types is at most
\begin{equation}\label{rigid:types}
 N\,2^{d+\sqrt{2m}+O(1)}=o(n).
\end{equation}
\end{proposition}
\begin{proof}
The extra $t$ directions in Lemma~\ref{rigid:test} allow us to compare several extensions of the same set of pins. Let $U$ be the span of the pinned lifts, $a=\dim U\le d$. For $p_i\notin U$ let
\[
 l_i=\dim P_{U+\langle p_i\rangle}-\dim P_U.
\]
By \eqref{rigid:intersection} this is the dimension of the image of $Z(P_{U+\langle p_i\rangle})$ under the quotient map to $\bigwedge^2(L/U)$. The image lies in $\bar p_i\wedge(L/U)$, where the bar denotes reduction modulo $U$.

Choose $t$ indices whose images $\bar p_i$ are linearly independent. Extend those images to a basis of $L/U$. A coordinate wedge occurs in two of the $t$ lists of basis wedges only when both of its factors are selected. Hence the dimension of the sum of the images is at least $\sum_i l_i-\binom t2$. All of them come from a single $P_{U'}$, where $U'$ is obtained by adjoining the $t$ lifts. Here $\dim U'\le d+t\le q+t$, so every word of $P_{U'}$ has weight at most $J$. A binary subspace of dimension $e$ contains a word of weight at least $e$, as we see by setting all pivot coordinates to one. Consequently
\[
 \sum_i l_i-\binom t2\le\dim P_{U'}\le J\le m .
\]

Thus the directions with $l_i>m/t+(t-1)/2$ span a space of dimension less than $t$. Including lifts in $U$, at most $2^{a+t-1}$ indices need be excepted.

Elsewhere extend the zero functional on $D_U$, taking $\delta=0$. The dimension gained by passing from $D_U$ to $D_{U+\langle p_i\rangle}$ is $\dim(L/U)-1=m-a$, and at most $l_i$ new independent conditions apply. Distinct extensions give distinct translations on $F_i$, since $D_U$ and the vectors $p_i\wedge\widehat v$ together span $D_{U+\langle p_i\rangle}$. The resulting $2^{m-a-l_i}$ or more images of each vertex have the same type. Indeed, the functional is zero on the pinned domain and hence fixes every pin. Starting with the chosen match in $F_i$, Duplicator can continue by the same strategy with the pins fixed.

The exceptional fibers contribute at most $N2^{a+t-1}$ types. Each other fiber contributes at most $2^{a+m/t+(t-1)/2}$, and both $t-1$ and $m/t+(t-1)/2$ are at most $\sqrt{2m}+O(1)$. Summing the two contributions gives \eqref{rigid:types}.
\end{proof}

If all vertices have individual definitions with $w$ additional names, they must have $n$ different types. For fixed $w$ the proposition therefore forces $d>q-w$ for large $m$. Since $q=m/2-O(\sqrt{m\log m})$, this proves the assertion about pins following Theorem~\ref{rigid:intro}.

\subsection{Reducing an arbitrary competitor to the same coordinates}
For the upper bound in Theorem~\ref{rigid:main}, we must recover the fibers and coordinates even in an arbitrary competing graph $H$.

Suppose Duplicator wins on $G_b$ and $H$ with $h+2$ pairs, taking $m$ large enough for all the constant-width tests below.

Call a position \emph{winning} if Duplicator can continue indefinitely from it. Any restriction of a winning position is winning. Indeed, Duplicator can remember the discarded matches and play as if each were still present until its pebble pair is used again. If a pebble pair is free, Duplicator's next bijection gives a winning extension for any vertex Spoiler chooses. No separate removal move is needed.

In a winning position the two assignments agree on all $C^{h+2}$ formulas whose free names are pebbled. Induct on the formula, lifting the quantified pair and using a winning bijection to pair witnesses at each counting quantifier. Thus matched vertices have the same fiber name. As in $G_b$, the formulas of Lemma~\ref{rigid:labels} partition $H$ into independent fibers of size $N$. For every origin $u\in F_i$ and $x\in V$ there is a unique $v\in F_i$ satisfying
\[
 \bigwedge_{j\in V}\ \forall y\in F_j\quad A(u,y)+A(v,y)=a_i(j)\cdot x .
\]
This is a family of bounded-width counting sentences true in $G_b$. The bit equality is a Boolean test, and $i,j,x$ index the formulas externally. Distinct $x$ give distinct vertices. Choosing an origin in each target fiber gives coordinates on $H$ of exactly the form \eqref{rigid:adj} with an arbitrary symmetric zero-diagonal array $c'$. Apply the row-difference rule first at one endpoint and then at the other to see this. A matched pair in fiber $i$ now specifies a shift $t_i$. Simultaneous matches in the same fiber give the same shift, since their row difference can be tested on any fiber by one fresh vertex.

Let $d_{ij}=c^b_{ij}+c'_{ij}$. We next change origins in $H$ so that $d$ vanishes on all unswitched pairs. This requires justification because the number of basis indices exceeds our pebble budget.

More explicitly, the equations for changing origins by translations $t_i$ are
\[
 a_i(j)\cdot t_i+a_j(i)\cdot t_j=d_{ij}.
\]
The game supplies local solutions. To normalize all unswitched pairs, we compare two four-term affine dependences, representing each of the eight indices by a list of length four. This explains the bound of $32$ below.

\begin{lemma}\label{rigid:gauge}
If each set of at most $32$ indices admits shifts satisfying the edge equations within that set, one can change origins so that $d_{ij}=0$ on every unswitched pair.
\end{lemma}
\begin{proof}
\topic{Filling in the switched entries.}
For each $i$ fix three indices of $T$ whose lifts sum to $p_i$, using $T+T=V$. Write $A_i$ for the list beginning with $i$ and followed by these three indices. Repetitions are allowed. Define $d^0_{ij}$ to be the sum of $d$ on $A_i\times A_j$ omitting only the first-first position. All retained pairs are unswitched. In any local solution on these lists the value is
\[
 d^0_{ij}=w_i(p_j)+w_j(p_i)
\]
because summing that expression over the full rectangle gives zero. In particular $d^0=d$ on unswitched pairs. For every set of at most eight indices, take the union of their four-term lists. The array $d^0$ on the original set therefore has a common representation by rows with $w_i(p_i)=0$.

\topic{Recovering the rows.}
Choose a basis $(p_b)_{b\in B}$ of $L$. For $b\in B$ choose linear forms $u_b$ with zero diagonal splitting $d^0$ on $B$, assigning one triangular half arbitrarily and the other by symmetry of $d^0$. For each remaining index specify its row on the basis by $u_i(p_b)=d^0_{ib}+u_b(p_i)$. Define
\[
 e_{ij}=d^0_{ij}+u_i(p_j)+u_j(p_i).
\]
This vanishes against $B$. For any two four-term lists $A,C$ with zero sums of lifts, the sum of $e$ on $A\times C$ vanishes by local representability. Hence for fixed $A$ the function $j\mapsto\sum_{i\in A}e_{ij}$ sums to zero on every such $C$. It is affine, since taking $C=(0,x,y,x+y)$ shows that adding the value at zero gives an additive function. It vanishes on $B$ and so vanishes everywhere. Applying this argument to the first index shows $e=0$.

\topic{The diagonal condition.}
It remains to enforce the diagonal condition on the rows $u_i$. For every four-term dependency $A$, the sum of $d^0$ over the six unordered pairs of positions is zero by the local zero-diagonal representation. Substituting the $u$ representation, the same sum equals $\sum_{i\in A}u_i(p_i)$. Thus $i\mapsto u_i(p_i)$ is affine and vanishes on $B$, hence is zero. Each $u_i$ now has the form $(a,v)\mapsto(ai+v)\cdot t_i$. Changing origins by these shifts removes $d^0$ on the unswitched pairs, as required.
\end{proof}

The hypothesis of Lemma~\ref{rigid:gauge} holds here. Pebble one vertex in each of at most $32$ chosen fibers. For large $m$ we have $h+2\ge32$, and the matched vertices give the required shifts because every adjacency between pebbled vertices is preserved.

\subsection{Remembering a partial sum with half a basis}\label{rigid:sum}

An inconsistent system over $\mathbb F_2$ has a particularly simple certificate. Some subset of the equations sums to $0=1$. If we could keep a whole basis of $L$ pebbled, we could read off a single alternating form and check every equation. We have only $h+2$ pairs of pebbles. Instead, we shall add the equations one at a time and keep enough information to preserve the value of the partial sum.

\topic{What does a position determine?}
Use the normalized origins and write $d$ for the new phase difference. For any winning position with at most $h+1$ matches, one per represented index, write $U$ for the span of their lifts. The rows determined by the matches define a single functional $f$ on $U\wedge L$ by
\[
 f(p_i\wedge v)=w_i(v).
\]
We verify this assertion and the switch constraints. In a test involving only a few rows we can restrict the winning position to those rows. Such a test proves a fact about their fixed values. No simultaneous change to the original position is needed.

\begin{enumerate}
\item Suppose $\sum_{i\in I}p_i=0$ for a set $I$ of represented indices. Fix $t\in T$. If $t$ is already represented, use its row $w_t$. Otherwise obtain it with one extra pebble. Since no switched pair meets $T$, we have $\sum_{i\in I} w_i(p_t)=w_t(\sum_{i\in I}p_i)=0$. We may test each $t$ separately from the same position. The lifts of $T$ span $L$, so $\sum_{i\in I}w_i=0$.
\item Symmetry $w_i(p_j)=w_j(p_i)$ holds even on switched pairs. Restrict to these two matches. Adjoin three lifts in $T$ summing to $p_j$ and use the preceding dependence test with a fourth temporary pebble. Symmetry with the three clean rows proves the assertion. The rows thus define a linear map $U\to L^*$ whose restriction to $U\times U$ is symmetric with zero diagonal. Extending a basis of $U$ to one of $L$ gives the claimed functional. Its values on $U\wedge L$ are unique.
\item Fix a winning match at $i_s$, obtainable from the empty position. For each $j\in E_s$ separately, extend this same match to $j$ and apply symmetry to the pair. The edge equation forces $d_{i_s j}=w_{i_s}(\widehat{\ell_s})$, independent of $j$. Denote this bit by $\delta_s$. The same test at any winning match of the mark forces $f(z_s)=\delta_s$. These tests use at most six pebbles after restriction to the mark.
\end{enumerate}

\topic{Changing bases.}
Call a vector an affine lift when its first coordinate is one. A subspace containing such a vector has a basis of affine lifts. Any one such basis can be changed to any other using permutations and replacements of a vector by the sum of itself and two other basis vectors. Indeed, fix a common origin in both bases. The differences from it are bases of the first-coordinate-zero subspace, and elementary binary column additions on the differences have the required form. If the bases have no common member, first use an intermediate affine basis containing one vector of each, which exists by independence.

To implement one replacement, pebble the new lift before releasing the old one. Even at the peak of $h+2$ pebbles its row is forced to be the sum of the other three rows. To check this, restrict to the four matches and use the dependence test with one fresh probe. The restriction is still a winning position and the four rows have already been fixed. Consequently a change of basis preserves the entire functional on $U\wedge L$.

Suppose now that we have $h+1$ independent lifts and the next mark lies outside their span. We can temporarily place one more pebble, but we must then release one. Which direction can we afford to forget? It suffices to retain the current sum $z$ in the new wedge space. We no longer need to retain the values of the individual terms that produced it.

\begin{lemma}\label{rigid:compress}
Suppose $U$ has a basis of $h+1$ affine lifts, $p$ is an affine lift outside $U$, and $z\in U\wedge L$. There is a hyperplane $H\le U$ generated by affine lifts such that $z\in(H+\langle p\rangle)\wedge L$.
\end{lemma}
\begin{proof}
Let $W_0=(U+\langle p\rangle)^\perp\subset L^*$ denote the annihilator. Regard $z$ as a map $L^*\to L$ by contraction. Then $z(W_0)\subseteq U$ and $\dim W_0=m-h-1\le h-1$. There are at least two independent linear functionals on $U$ annihilating $z(W_0)$. Choose a nonzero one different from the first-coordinate functional on $U$. Its kernel $H$ contains an affine lift. Extend the functional to $\beta\in L^*$ with $\beta(p)=0$.

The annihilator of $H+\langle p\rangle$ is $W_0+\langle\beta\rangle$. This space is totally isotropic for $z$, since $W_0$ was, $\beta$ annihilates $z(W_0)$, and the form is alternating. To see the equivalence with the claimed wedge membership, extend a basis of $H+\langle p\rangle$ to a basis of $L$. Total isotropy says exactly that every coefficient of $z$ involving two of the added basis vectors is zero. Thus every remaining wedge has at least one factor in $H+\langle p\rangle$.
\end{proof}

\begin{proof}[Completion of the proof of Theorem~\ref{rigid:main}]
If $M(z_s)=\delta_s$ is inconsistent, there is a list of tests with sum zero and sum of prescribed bits one. Follow this list in order. Maintain a pebbled basis of affine lifts for a space $U$ of dimension at most $h+1$, so the current sum $z$ belongs to $U\wedge L$ and $f(z)$ is the accumulated bit. Initially the basis is empty and both values are zero.

For the next mark $p=p_{i_s}$ there are three cases. If $p\in U$, change the basis to include it. If $p\notin U$ and $\dim U<h+1$, append it. The remaining case is $p\notin U$ and $\dim U=h+1$.

In this case take the hyperplane $H$ given by Lemma~\ref{rigid:compress}. Change the basis of $U$ to one containing a basis of $H$, append $p$ and release the one old lift outside $H$. At the peak of $h+2$ matches, each two-match restriction certifies symmetry of the corresponding fixed rows. These conclusions hold simultaneously for the original rows, even if the auxiliary matches differ between tests. Since the lifts are independent and the rows have zero diagonal, they define one functional on $(U+\langle p\rangle)\wedge L$. Its restrictions give both the old and the new functionals. Thus the value on $z$ survives.

In every case the new domain contains $z_s$ with its forced value $\delta_s$, so the invariant holds after adding the term.

At the end we would have $f(0)=1$, contradicting linearity. The equations are therefore consistent. A solution gives translations realizing an isomorphism to the normalized competitor by \eqref{rigid:adj}. Thus $h+2$ pebbles suffice against every nonisomorphic competitor, giving $\dim_{\mathrm{WL}}(G_b)\le h+1$. Together with the lower bound in Section~\ref{rigid:game} and Proposition~\ref{rigid:pins}, this proves Theorem~\ref{rigid:intro}.
\end{proof}

\subsection{Isomorphism within the family}

Given only the two graphs, we must test isomorphism without knowing the directions $\ell_s$ or the original coordinates.

Compute the fiber partition and its labels by the counts in Lemma~\ref{rigid:labels}. Order the marks by their numbers of changed directions, then repeatedly apply $P$ to triples of previously named fibers in lexicographic order, appending each new fiber when it first appears. All choices in this ordering are preserved by isomorphisms.

Choose an arbitrary origin $o_i$ in each fiber. Label $u\in F_i$ by the binary word whose $j$-th bit is the constant value of $R_u+R_{o_i}$ on $F_j$. These words are distinct within a fiber and form a linear space $C_i$, since in the original coordinates the word of a difference $x$ is $(a_i(j)\cdot x)_j$. Changing the origin permutes this set of words by translation. Consequently, corresponding spaces must agree in the two graphs.

Write $c_{ij}$ and $c'_{ij}$ for adjacency between the chosen origins in the two graphs. If the spaces agree, solve
\[
 u_i(j)+u_j(i)=c_{ij}+c'_{ij}\qquad(i\ne j),\qquad u_i\in C_i .
\]
Here $u_i$ is the word of the image of the first origin relative to the second. A solution maps every word $v$ in fiber $i$ to $v+u_i$. The displayed equations guarantee preservation of all adjacencies, and every isomorphism yields a solution. Computing the row sums, taking the closure under $P$, and solving this binary linear system all take polynomial time.
\section{Fixity of 2-closed elementary abelian groups}\label{fixity}

The elementary abelian group in Proposition~\ref{symplectic} acts on a strongly regular graph. We now drop the graph and ask what the orbits on ordered pairs alone can tell us about fixed points.

Recall from Section~\ref{sec:babai_fixed_points} that the fixity of a permutation group is the largest number of points fixed by a nonidentity element. The \emph{$2$-closure} of a group consists of the permutations preserving each of its orbits on ordered pairs. Equivalently, color each ordered pair by its orbit and take the group of all color-preserving permutations. A binary relation is invariant under the group precisely when it is a union of these orbits. We shall use this observation to force a permutation in the $2$-closure to satisfy a system of linear equations.

Why consider $2$-closed groups in connection with Conjecture~\ref{conj:babai2}? Let $H$ be an elementary abelian subgroup of $\Aut(X)$. Its $2$-closure still preserves $X$. Moreover, it is itself elementary abelian. Indeed, on each orbit of $H$ we may identify the points with the cosets of a point stabilizer. In these coordinates $H$ acts by translations, so the difference of two points on the same orbit is invariant. The $2$-closure preserves each orbit and all these differences. It is therefore a subgroup of the direct product of the translation groups. Passing to the $2$-closure can, however, increase the fixity. For a general characterization of $2$-closed abelian groups by the compatibility of permutations on pairs of orbits, see Grech and Kisielewicz \cite[Theorem~3]{gk}.

Babai \cite[Corollary~1.10]{BABAI2015560} showed that if a nontrivial, nongraphic strongly regular graph has at least $\exp(C(\log n)^4)$ automorphisms for a suitable constant $C$, then its automorphism group has fixity at most $n/\log n$. Problem~7.1 of \cite{BABAI2015560} asks, in the other direction, whether a sufficiently large $2$-closed elementary abelian group must have large fixity. We shall prove Theorem~\ref{thm:fixity_intro} by constructing an action in which every nonidentity element moves almost all points.

\subsection{Why polynomial evaluation alone does not suffice}

Take a finite field $\mathbb F_q$ of characteristic two and an integer $2\le d<q$. For each $t\in\mathbb F_q$ take a separate copy $M_t$ of the field. Let a polynomial $f$ of degree less than $d$ act on their disjoint union by
\[
 (t,x)\longmapsto(t,x+f(t)).
\]
The vectors of translations form a Reed--Solomon evaluation code \cite{rs}. A nonzero polynomial has at most $d-1$ roots, and therefore fixes at most $(d-1)q$ points. Taking $d=\sqrt q$ when $q$ is a square already gives a group of the desired order with few fixed points.

What can we learn about $f$ by observing just two points? Within a copy we see their difference. Across two different copies we can prescribe the two translation amounts arbitrarily, since a linear polynomial interpolates any two values. Thus \emph{independent} translations on the $q$ copies preserve every orbit on ordered pairs. Conversely, the diagonal orbits distinguish the copies, and preservation of differences forces a translation on each. The $2$-closure has order $q^q$, whereas the group we started with has order $q^d$. In the closure we can translate just one copy and fix all $q^2-q$ remaining points.

We need to record enough information about the evaluation of $f$ to make every translation a consequence of the same $d$ coefficients. Each additional point could contribute to the fixity, so the number of points used to record this information matters.

\subsection{Enforcing a sum by relations on pairs}

How can a relation on pairs enforce the three-bit equation $z=x+y$? Store $x$ and $y$ together on a single four-point set. This lets a relation between two sets compare the sum of those bits with a third bit. The four triples $(x,y,x+y)$ are precisely the even binary triples indexing the middle vertices of the graph $X_3$ of Cai, F\"urer and Immerman \cite[Section~6]{cfi}. Here we use the three coordinates as linear forms on one four-point set.

Let $A$ be a finite vector space over $\mathbb F_2$ acting on a disjoint union of labeled binary vector spaces $U$. On each $U$, an element $a\in A$ sends $x$ to $x+T_U(a)$ for a linear map $T_U\colon A\to U$.

\begin{lemma}[Consistency of translations]\label{lem:offsets}
Every permutation in the $2$-closure acts on each $U$ by a translation $x\mapsto x+h_U$. For linear forms $\alpha$ on $U$ and $\beta$ on $V$,
\[
 \alpha\circ T_U=\beta\circ T_V
 \quad\Longrightarrow\quad
 \alpha(h_U)=\beta(h_V).
\]
\end{lemma}

\begin{proof}
The diagonal of $U$ is invariant, so the permutation preserves $U$ setwise. Within $U$, it preserves the relation $y-x=c$ for every $c\in U$. Applying this to $(0,c)$ gives the translation formula with $h_U$ the image of $0$. Under the displayed hypothesis the relation $\alpha(x)=\beta(y)$ on $U\times V$ is invariant, since the two sides change by the same bit. Apply it to the two origins.
\end{proof}

We state the construction for inputs grouped into blocks. Write $A=\bigoplus_{j=1}^{h} B_j$ and let $L_i\colon A\to W_i$ be a finite list of linear maps to binary vector spaces with chosen coordinates. On the disjoint output copies $W_i$ the prescribed translations are $L_i(a)$. A calculation may start with any linear form on a single input block. Each subsequent step adds two available bits in $\mathbb F_2$. A bit may be used any number of times.

\begin{lemma}[Addition circuits]\label{lem:circuit}
If $s$ additions suffice to compute all coordinates of all $L_i$ together, the output action extends to a faithful $2$-closed action of $A$ by adding $\sum_j |B_j|+4s$ points. In particular, for $D$ individual input bits the cost is $2D+4s$ points.
\end{lemma}

\begin{proof}
Adjoin a copy of each $B_j$ translated by the corresponding input block. These copies ensure faithfulness. For an addition of bits $u(a)$ and $v(a)$, adjoin a copy of $\mathbb F_2^2$ translated by $(u(a),v(a))$. The linear form $(x,y)\mapsto x+y$ on this copy gives the sum as its increment.

Take a permutation in the $2$-closure. The offsets on the input copies specify an element $b\in A$. Proceed in the order of the calculation. Each incoming bit is a linear form on an input copy or the sum of the coordinates on an earlier addition copy. By Lemma~\ref{lem:offsets}, the two coordinates of the new offset must therefore be $u(b)$ and $v(b)$. The same comparison forces each output offset to equal $L_i(b)$. Thus the permutation is the action of $b$. The reverse inclusion holds by definition of the $2$-closure.
\end{proof}

No surjectivity is needed here. Even if two incoming bits coincide, the difference relations within their four-point copy still force a translation.

\subsection{Polynomial evaluation}\label{fix:poly}

We now specify the additions. The use of whole field elements as input blocks is useful here. Multiplying a single coefficient by a prescribed field element and reading one binary coordinate is already a linear form on that block.

\begin{proof}[Proof of Theorem~\ref{thm:fixity_intro}]
For a positive integer $m$ put
\[
 r=2m,\qquad q=2^r,\qquad d=2^m=\sqrt q.
\]
Let $G$ be the additive group of $\mathbb F_q^d$. Write $a=(a_0,\ldots,a_{d-1})$ and $f_a(t)=\sum_{j=0}^{d-1} a_j t^j$. Keep the $q$ output copies $M_t$ described above, with translations $f_a(t)$. Each coefficient $a_j$ supplies one input block, giving a copy $I_j$ of $\mathbb F_q$ translated by $a_j$.

Choose a basis $\mathcal L$ of the dual of $\mathbb F_q$ over $\mathbb F_2$. For each $t\in\mathbb F_q^\times$ and $\ell\in\mathcal L$, the coordinate $\ell(f_a(t))$ is a sum of $d$ bits. For this fixed pair $(t,\ell)$ write
\[
 y_j(a)=\ell(t^ja_j),\qquad
 S_j(a)=\sum_{i=0}^{j} y_i(a).
\]
Begin with $S_0=y_0$. At step $j$, for $1\le j<d$, use a separate copy $U_{t,\ell,j}$ of $\mathbb F_2^2$ with translation
\begin{equation}\label{eq:gate}
                 (S_{j-1}(a),y_j(a)).
\end{equation}
The sum of its coordinates has increment $S_j(a)$. In the last step this is $\ell(f_a(t))$. At $t=0$ the output equals $a_0$ and requires no addition. Since $\mathcal L$ separates field elements, these calculations give every output coordinate. Lemma~\ref{lem:circuit} proves faithfulness and $2$-closedness.

There are $s=(q-1)r(d-1)$ additions. The output copies contribute $q^2$ points, the input copies contribute $dq$, and the addition steps contribute $4s$. Thus
\[
 n=q^2+dq+4s\sim q^2,\qquad \log |G|=d\log q.
\]
A nonzero $a$ fixes at most $(d-1)q$ output points by the polynomial root bound. Even counting all additional points as fixed gives
\[
 \operatorname{fix}(G)\le (d-1)q+dq+4s.
\]
This estimate is asymptotically sharp. Take $a_{d-1}=1$ and all other coefficients zero. For this choice, $S_{j-1}=y_j=0$ whenever $j<d-1$. Thus every copy in~\eqref{eq:gate} before the last step is fixed pointwise, so
\[
 4(q-1)r(d-2)\le\operatorname{fix}(G).
\]
Consequently $\operatorname{fix}(G)\sim 4qrd$. Substitution of $q\sim\sqrt n$ gives both estimates in the theorem. For $0<\varepsilon<1/4$ we have $\log |G|/n^\varepsilon\to\infty$ and $\operatorname{fix}(G)/n^{1-\varepsilon}\to0$, as required.
\end{proof}

\subsection{The restriction imposed by strong regularity}

Why can we not realize this action by automorphisms of a nontrivial strongly regular graph? In the nongraphic case the order bound alone rules this out for large $n$. There is also a local obstruction that covers the graphic families and works for every $m$. Two points used in an addition can be distinguished by very few other points. We compare this with the adjacency test of Section~\ref{sec:restricted_walks_intro}.

\begin{lemma}[Vertices distinguishing a pair]\label{lem:distance}
Let $X$ be a nontrivial strongly regular graph of order $n>2$ and degree $k\le(n-1)/2$. For distinct vertices $x,y$,
\[
 \delta(x,y):=|N(x)\mathbin{\triangle}N(y)|>k/2\ge\sqrt{n-1}/2.
\]
\end{lemma}
\begin{proof}
Both orientations have diameter two, since in either graph a pair at distance two has a common neighbor and hence so does every nonadjacent pair. Thus $n\le1+k^2$. The mean of $\delta$ over distinct unordered pairs is $nk(n-k)/\binom n2>k$, by counting the pairs distinguished by each vertex. There are at most two distances, one on edges and one on nonedges. Keeping $\delta$ computed in $X$, take the orientation whose edges attain the smaller distance. The triangle inequality bounds the maximum by twice the minimum.
\end{proof}

\begin{proposition}\label{fix:exclusion}
For every $m\ge1$, no nontrivial strongly regular graph on the point set of Section~\ref{fix:poly} admits the constructed action by automorphisms.
\end{proposition}
\begin{proof}
Suppose otherwise and take the smaller degree. Let $m\ge2$, so $d\ge4$. In one copy $U=U_{t,\ell,2}$ take $x=(0,0)$ and $y=(1,0)$. We claim that outside $U$ only the copies immediately preceding and following this addition can distinguish $x$ and $y$.

Indeed, let $V$ be another copy. If the joint translation image on $U\oplus V$ contains $((1,0),0)$, some group element sends $x$ to $y$ while fixing $V$ pointwise. Otherwise a linear form annihilating the image takes value one on $((1,0),0)$. Its restriction to $U$ is the first coordinate or the sum of the two. Hence a linear form on $V$ has increment $S_1$ or $S_2$. These are the only two increments we need to look for, since the second coordinate of $U$ takes the same value at $x$ and $y$.

For the fixed $t\ne0$ these increments involve exactly the coefficients with indices $\{0,1\}$ and $\{0,1,2\}$, respectively. Neither occurs on an input or output copy. In an addition copy they can occur only as a partial sum. Restriction to $a_0,a_1$ determines $\ell,t$ uniquely, since $\ell(tz)=\ell(uz)$ for all $z$ implies $t=u$ for $\ell\ne0$. Outside $U$ the only possibilities are therefore the sum at step one and the first coordinate at step three. The copy $U$ and these two other copies contain just twelve points in all. Thus $\delta(x,y)\le 12$, whereas $n\ge1040$, contradicting Lemma~\ref{lem:distance}.

Finally $m=1$ gives $n=48$. Counting edges between the neighbors and nonneighbors of a vertex gives $k(k-\lambda-1)=(47-k)\mu>0$ for the usual common-neighbor counts. Since $47$ is prime and $k\le23$, this forces $47-k$ to divide $k-\lambda-1$, strictly between $0$ and $47-k$.
\end{proof}
\section{Further questions}

We return to the question with which we began. How much information about two vertices suffices to tell whether an automorphism maps one to the other? A common set of logarithmically many pins suffices for the nontrivial, nongraphic strongly regular graphs considered here, provided we can use the predicates in Theorem~\ref{universal}. This leaves open how much freedom we need in the choice of probes and how much time is required to decide isomorphism.

\topic{Which restrictions are necessary?}
Can one always make ordinary color refinement discrete by individualizing $O(\log n)$ vertices? Theorem~\ref{ir} and Corollary~\ref{param} give an affirmative answer in several ranges of the parameters. In the remaining cases we used sets definable with a bounded number of additional variables. Such sets need not be unions of the stable color classes obtained with the same pins. The lower bound of Section~\ref{rigid} limits how much one can reduce the number of pins, but leaves open whether these more general restrictions are necessary.

\topic{How many pins are necessary?}
Is $b(G)\le (1+o(1))\log_2 n$ for every graph in Theorem~\ref{thm:logarithmic_base}? The symplectic graphs in Proposition~\ref{symplectic} show that one cannot replace the coefficient one by any smaller constant. Our subsequence argument gives no useful numerical value for the constant in the upper bound.

\topic{Can one decide isomorphism in polynomial time?}
Section~\ref{rigid} gives a family on which the logarithmic dimension bound is sharp, yet isomorphism reduces to solving linear equations. A polynomial-time test for arbitrary strongly regular graphs would in particular give one for groups supplied by their multiplication tables. On a group of order $v$ take the $v^2$ cells of the table, joining distinct cells when they agree in row, column or product. These Latin square graphs are strongly regular. Isomorphism of these graphs recovers isomorphism of the groups for $v\ge5$ \cite[Theorem~3]{dv}. The procedure in Section~\ref{rigid} uses the special labeled fibers and does not extend automatically to this case.

\section*{AI Disclosure}
The background that propelled this investigation is due to the human-intellect-based work that we carried out in \cite{najem2026finding} and \cite{germany2026hierarchy} prior to this paper. The ideas behind this paper were developed over the course of the past two months through substantial back-and-forth with ChatGPT Astra 6, 6.2, and 6.3 via a plethora of human-injected ideas, directions, questions, conjectures, and demands. 

Our initial objective was to continue an investigation we had begun towards establishing a proof-of-concept result for a purely combinatorial quasipolynomial-time graph isomorphism and vertex-orbit identification algorithm for strongly regular graphs, using the signatures obtained from successive iterations of the line graph construction from \cite{germany2026hierarchy}. This exploration is not presented in the present paper. Noticing the limitations and expressive ceiling of our signatures to match the state-of-the-art worst-case time complexity for graph isomorphism problem and the absence of the mathematical understanding of SRGs required to advance it further, we noticed that the ``probing" framework presented the next frontier in our explorations. 

% We thus worked to mathematically formulate and push the probing framework in trying to answer whether we can find a set of probing apparatuses that can break large classes of graphs. But, SRGs continued to impose significant resistance, until.... 

Much of the subsequent investigation was devoted to developing a mathematical formulation of probing and understanding the extent to which suitably chosen probes could distinguish vertices in large classes of graphs. However, strongly regular graphs continued to impose significant resistance. In our attempts to understand how much information could be extracted from a small number of auxiliary vertices, we came back to a closely related line of investigation in the works of Babai \cite{BABAI2015560}, Spielman \cite{spielman1996faster}, and Babai, Chen, Sun, Teng and Wilmes \cite{babai2013faster} on individualization and refinement in strongly regular graphs. This prompted us to investigate the extent to which the intuition we had developed through our work on dynamic processes over graphs and probing could be brought to bear on the difficulties encountered in these earlier works. Thus, our attempt to establish theoretical guarantees for the probing framework of \cite{germany2026hierarchy} morphed into an investigation of two longstanding conjectures of Babai \cite{BABAI2015560} concerning the automorphism groups of strongly regular graphs.

In fact, the neighborhood deletion probe we had resorted to for \texttt{pp-9-2} in \cite{germany2026hierarchy} found its way into the proof of Theorem~\ref{universal} through the moment estimates of Section~\ref{produce}.

ChatGPT did significant heavy-lifting in the mathematical development to reach the finish line. The authors devoted considerable effort into understanding, scrutinizing, reframing, and rewriting the arguments into their current form. The authors take full responsibility for the content of this paper.
 
\appendix
\section{Identification and canonical forms}\label{logic}

Theorem~\ref{universal} gives a formula for each vertex once the pins have been named. To identify the graph, we must remove the names of the pins and ensure that a graph satisfying the resulting sentence is isomorphic to the original graph. In particular the competing graph need not be strongly regular.

\subsection{From predicates to individual definitions}

Write $C^b$ for counting logic with at most $b$ variable names. If constants for a tuple of pins have been added, these are counted separately. A unary formula may have bound variables in addition to its one free variable.

\begin{lemma}\label{logic:unary}
Suppose the initial colors of the vertices are given by membership in a finite family of unary $C^b$ predicates with the same $p$ pins. If color refinement becomes discrete, then $w(G,P)\le b+2$ for the tuple $P$ of these pins. Moreover, $G$ is identified by a counting sentence using at most $p+b+4$ names.
\end{lemma}

\begin{proof}
An initial cell is a Boolean combination of the predicates. If $\psi_j$ defines an old cell, a new color may prescribe, for each $j$, a condition
\[
          \exists^{=a_j} y\ \big(E(x,y)\land\psi_j(y)\big).
\]
Here $E$ is adjacency. Inside $\psi_j(y)$ we may bind $x$ anew. Only $y$ and the parameters need be free there. Thus two names besides those needed for the initial predicates suffice for arbitrarily many rounds.

Let $\phi_1,\ldots,\phi_n$ be the resulting singleton formulas. Require that the universe have size $n$, that each $\phi_i$ have a unique solution and that their solution sets be pairwise disjoint. For each $i,j$ require
\[
 \forall x\,\forall y\;
 ((\phi_i(x)\land\phi_j(y))\Rightarrow R_{ij}(x,y)),
\]
where $R_{ij}$ is adjacency or its negation according to the table of $G$. Replace the $p$ constants by fresh variables and existentially quantify them around the entire conjunction. In any model the $n$ solutions are distinct and exhaust the universe. In their prescribed order they have exactly the adjacency table of $G$. We did not require that the model have a geometry or that any sampling estimate hold in it.
\end{proof}

We use the convention of Section~\ref{sec:wl_dimension} in which all coordinate replacements in a list use the same vertex. For this convention, agreement in $d$-WL is equivalent to agreement in $C^{d+1}$ for $d\ge2$ \cite{cfi}. On a colored graph the initial tuple type also records each coordinate's color.

\subsection{The exceptional graphs}

\begin{proof}[Proof of the dimension bound in Corollary~\ref{wlall}]
For the graphs of Theorem~\ref{universal}, use their individual definitions in the second paragraph of the proof of Lemma~\ref{logic:unary}. With $p\le C\log_2 n$ pins and $w$ additional variable names, the identifying sentence uses at most $p+w+2$ names. It remains to identify the graphs excluded from the base theorem.

For a trivial graph, choose the orientation that is a union of cliques. The relation $x=y$ or $x\sim y$ is an equivalence relation whose classes have a prescribed common size. These conditions and the order can be expressed with three variables. Complementation costs no extra variables.

For the graphic graphs it suffices, apart from bounded orders, to prescribe the strongly regular parameters. These are expressible by three-variable counting sentences. Uniqueness for all sufficiently large orders is part of Seidel's classification \cite[Theorem~9.2.1]{bh}. We give the deduction from Section~\ref{geometry} as well. Suppose there are competitors of arbitrarily large orders. The triangular graphs have parameters
\[
 (\tbinom v2,2(v-2),v-2,4)
\]
and the square grids have parameters $(v^2,2(v-1),v-2,2)$. Take the indicated orientation, which has smaller degree for large $v$. The parameters ensure connectivity of both orientations, $h\to\infty$, $\lambda\asymp k$, and least eigenvalue $-2$. Thus Lemma~\ref{geo:large} applies also to the competitors. In Lemma~\ref{geo:two} we have $r=2$ and $\alpha=\mu/2$. Hence the type is forced, and so is its order. This contradicts the choice of the competitors. Finitely many small orders can be handled by naming every vertex.
\end{proof}

\subsection{The isomorphism test and canonical forms}

For two graphs on $n$ vertices, assign color numbers by sorting the records of both graphs together, keeping replacements within the graph of the tuple. There are $2n^d$ tuples altogether. Each round that changes the partition increases the number of classes. A record contains the old color and $n$ ordered lists of $d$ colors each, so sorting the lists and then the records takes $n^{O(d)}$ time, including the cost of manipulating the color numbers. The same bound holds for all rounds together. At any dimension sufficient for identification, equality of the two stable color histograms is equivalent to isomorphism. This proves the algorithmic assertion of Corollary~\ref{wlall}.

There is a small point concerning uniformity. Our proof does not supply a convenient numerical coefficient of $\log n$. The following version of the algorithm needs none.

\begin{corollary}\label{logic:canon}
A purely combinatorial deterministic algorithm computes a canonical form of any strongly regular graph in time $n^{O(\log n)}$. For the graphs of Theorem~\ref{thm:logarithmic_base} it also finds a base of size $O(\log n)$.
\end{corollary}
\begin{proof}
We first deal with the exceptions. For $n<64$ try all labelings. In this bounded range one can also find a minimum base by exhaustive search. Unions of equal cliques and their complements have immediate canonical forms. They are recognized by testing whether closed adjacency in either orientation is an equivalence relation.

\topic{Recognizing the graphic families.}
For $n\ge64$ try both orientations for each of the two graphic families of the given order. In the triangular graph the lines are the stars of $K_v$. In the grid they are the rows and columns. In both cases $r=2$ and the lines have size at least seven. Recover the proposed lines by applying the test of Lemma~\ref{geo:recognize} to each edge and discarding duplicate sets. In the triangular case label the $v$ lines arbitrarily and send a vertex to its pair of incident lines. In the grid case partition the lines into their two parallel classes by equality or disjointness, number each class arbitrarily, and send a vertex to its row and column. Check every required incidence, bijectivity, and the entire adjacency table against the prescribed model. If the check succeeds, output that fixed model in its standard order, complemented back if necessary. Trying the models in a fixed order makes the output unambiguous. These tests take polynomial time and recognize every graphic graph by Lemma~\ref{geo:recognize}.

\topic{Searching for a discrete coloring.}
It remains to treat the graphs of Theorem~\ref{thm:logarithmic_base}. For $t=2,3,\ldots$ try every ordered tuple of at most $\min(n,t\lceil\log_2 n\rceil)$ distinct pins. Mark them by distinct ordered colors and run $(t+3)$-dimensional refinement. A tuple succeeds if the stable colors of the diagonal tuples $(v,\ldots,v)$ separate all vertices. At the first $t$ with any success, order the vertices for each successful tuple by these colors. Return the lexicographically least resulting adjacency matrix and retain a tuple attaining it as a base.

In each round canonical color numbers may be assigned by sorting the distinct records. An isomorphism gives a bijection between the tuples tried, preserving their outputs. Thus the matrix is canonical. Every successful tuple is a base.

A constant in an atomic formula can be replaced locally by quantifying a variable of its designated singleton color. This takes at most two extra names in a binary language. Why must the stable colors of the diagonal tuples then be distinct?

The stable color of a $d$-tuple determines the truth at that tuple of every counting formula using the $d$ coordinate names. We argue by induction on the formula. The initial type determines the atomic formulas, and the Boolean operations are immediate. For a counting quantifier over the $i$th variable, project each joint replacement list onto its $i$th entry. The resulting multiset records how often each stable color occurs as we vary coordinate $i$. By induction we know which of these colors satisfy the subformula, so we can count the replacements that satisfy it. Thus for $t\ge\max\{2,C,w\}$ the pins from Theorem~\ref{universal} occur in the search and the singleton formulas distinguish all diagonal tuples in dimension $d=t+3$. The cost of trying all tuples for one $t$ is at most $n^{t\lceil\log_2 n\rceil+O(t)}$. Since the first successful $t$ is bounded by an absolute constant, the total running time is $n^{O(\log n)}$.
\end{proof}
\section{A direct proof of the geometric reduction}\label{directgeo}
We give a second proof of Lemma~\ref{geo:large}. The point of the argument is to pass from uniqueness of a large clique on each edge to equality in the clique bound on every line. The projection onto the least eigenspace first gives a bound on the line size. A rank argument then detects any failure of equality.

\begin{lemma}
Along a sequence of primitive strongly regular graphs with $h\to\infty$ and $\lambda\sqrt h/k\to\infty$, all sufficiently late graphs are point graphs of partial geometries $\mathrm{pg}(s,r-1,\alpha)$ with $s/r^2\to\infty$ and $\alpha\in\{r-1,r\}$.
\end{lemma}
\begin{proof}
The parameter identity gives $\mu=O(k/h)$. Hence $\lambda^2\gg k\mu$ in the sense that the ratio tends to infinity, $\lambda/\mu\to\infty$ and $\lambda/\sqrt k\to\infty$. Write $\theta,-r$ for the restricted eigenvalues. Their quadratic equation gives $\theta\sim\lambda$, $r\sim k/\lambda$ and $r/\lambda\to0$. Also $r>1$, since otherwise $A+I$ is a Gram matrix of unit vectors equal along every edge.

\topic{Lines through edges.}
The existence of a unique large clique on every edge under $k\mu=o(\lambda^2)$ follows from Metsch's theorem \cite{metsch}. We include the short asymptotic argument of Babai and Wilmes \cite[Theorem~1.5 and Section~3]{bwclique} to specify the line sizes used below.

Fix an edge $uv$ and set $C=N(u)\cap N(v)$. Inside the $\lambda$-regular graph on $N(u)$, a vertex outside $C\cup\{v\}$ is nonadjacent to $v$, hence has at most $\mu$ neighbors in $C$. Consequently
\[
 \sum_{z\in C}(\lambda-1-d_C(z))\le k\mu=o(\lambda^2).
\]
All but $o(\lambda)$ vertices of $C$ have $d_C(z)\ge0.9\lambda$. Any two of these have at least $0.8\lambda$ common neighbors, so are adjacent. Extend them together with $u,v$ to a maximal clique. Call any maximal clique of size greater than $0.8\lambda$ a line. Two distinct maximal cliques intersect in at most $\mu$ points, by a nonadjacent pair from their exclusive parts. If two lines shared an edge its endpoints would have more than $1.6\lambda-\mu-2>\lambda$ common neighbors. Thus each edge belongs to exactly one line.

\topic{All lines meet the clique bound.}
Write $H$ for the point by line incidence matrix, $b_v$ for the number of lines through $v$, and
\[
 Q=\frac{\theta I-A+(k-\theta)J/n}{\theta+r}
\]
for the orthogonal projector onto the $-r$ eigenspace. Testing $Q$ on a clique indicator gives
\[
 |L|\le\frac{n(\theta+1)}{n-k+\theta}=1+k/r,
\]
using $(k-\theta)(k+r)=n\mu$ and $\theta r=k-\mu$. Equality holds precisely when $Q\one_L=0$. Since $\sum_{L\ni v}(|L|-1)=k$, one has $r\le b_v=O(r)$. Every line through a vertex with $b_v=r$ attains equality.

Compare the incidence matrix argument of Koolen et al.\ \cite[Lemmas 3.1 and 3.2]{klmp}. Here we can bound the rank after projection by counting only lines on which the clique bound is strict.

Suppose that some line is too short. Then each of its points lies on more than $r$ lines. We will count the dimension of a single space in two ways. The short lines give an upper bound, while the points on more than $r$ lines give a lower bound.

Put $T=\{v:b_v>r\}$ and $\Delta=\operatorname{diag}(b_v-r)$. Unique coverage gives $HH^{\mathsf T}=A+rI+\Delta$, so
\[
 \operatorname{rank}(Q\Delta Q)=\operatorname{rank}(QH)
 \le \#\{L:|L|<1+k/r\}=O(|T|r/\lambda).
\]
Indeed, $QHH^{\mathsf T}Q=Q\Delta Q$ and $QH$ has a zero column for every line attaining the clique bound. Each remaining line contains more than $0.8\lambda$ points of $T$, and each point of $T$ is on $O(r)$ lines. This gives the upper bound. On the other hand the rank on the left equals the rank of the columns of $Q$ indexed by $T$, since $\Delta$ is strictly positive on $T$ and zero elsewhere. Their Gram matrix is the principal submatrix $Q[T,T]$ because $Q^2=Q$. Its eigenvalues are in $[0,1]$, so this rank is at least $\operatorname{tr}Q[T,T]=(1-o(1))|T|$. Indeed $Q$ has constant diagonal and the multiplicity of $\theta$ is at most $nk/\theta^2=o(n)$. Since $r/\lambda\to0$, we must have $T=\varnothing$.

\topic{The dual restriction.}
Now $r$ is an integer and all lines have size $s+1$ where $s=k/r\sim\lambda$. From $Q\one_L=0$ each point off $L$ sees exactly
\[
 \alpha=(k-\theta)(s+1)/n=\mu/r=s-\theta
\]
points on $L$, via distinct lines. Thus $1\le\alpha\le r$, and $s/(r^2\alpha)\to\infty$ by $\lambda^2/(k\mu)\to\infty$.

At this point Neumaier's bound \cite[Theorem~4.5]{neumaier}, stated as \cite[Theorem~2.3]{klmp}, finishes the proof. For $\alpha\le r-2$ it gives $s\le(r-\alpha)^2(2\alpha-1)$, contradicting the last limit. We include a direct argument using the absolute bound and a Krein inequality \cite[Section~9.1.8]{bh}.

If $\alpha\le r-2$ infinitely often, take the dual partial geometry $\mathrm{pg}(r-1,s,\alpha)$ on $M=r((r-1)s+\alpha)/\alpha$ lines. Its point graph has degree $(s+1)(r-1)$ and restricted eigenvalues $r-1-\alpha>0$ and $-(s+1)$ by Section~\ref{transfer}. It is connected since $\mu'=(s+1)\alpha>0$, and its complement is connected since complete multipartite graphs have no positive restricted eigenvalue. Put $u=r-1-\alpha$.

The absolute bound on the dual graph is useful when $\alpha$ is a large fraction of $r$. For small $\alpha$ we use a different consequence of positive semidefiniteness.

For $\alpha\le r/4$, use the projector formula above for the dual graph. Its numerator is $uI-A'+cJ$, where $A'$ is the dual adjacency matrix and $c=\alpha/r$. The entrywise square is positive semidefinite, since a Gram matrix squared entrywise is the Gram matrix of tensor squares. Its eigenvalue on the $-(s+1)$ eigenspace is
\[
   u^2+2cu-(s+1)(1-2c)\ge0 .
\]
Thus $s=O(r^2)$, a contradiction.

For $\alpha>r/4$ we have $M\asymp rs$. The trace of $(A')^2$ gives multiplicity $f\le M(r-1)/(s+1)=O(r^2)$ for $-(s+1)$. Lemma~\ref{sam:absolute} yields $rs=O(f^2)=O(r^4)$, contrary to $s/(r^2\alpha)\to\infty$. The two alternatives exhaust the possibilities.
\end{proof}
\section{Comparison with earlier refinement bounds}\label{comparison}

A time bound for isomorphism testing alone gives no bound on the dimension of Weisfeiler--Leman refinement. What is needed here is the number of vertices that the earlier proofs individualize. If individualizing $p$ vertices makes ordinary color refinement discrete, Lemma~\ref{logic:unary} gives dimension at most $p+O(1)$. We spell out how this observation applies to Spielman's work \cite{spielman1996faster} and to the combinatorial argument of Chen, Sun and Teng in \cite[Section~VIII]{babai2013faster}. The dimension bound from Spielman is also recorded by Vagnozzi \cite[p.~59]{vagnozzi}.

\topic{The common reduction.}
As before take $k\le(n-1)/2$. Trivial and graphic graphs were treated in Appendix~\ref{logic}. If $k\ge n/\log n$, the adjacency argument following \eqref{eq:babai_original_base} gives $O(\log^2 n)$ pins directly. Henceforth $k<n/\log n$, as in \cite[after Proposition I.5]{babai2013faster}, so $k=o(n)$. Under Neumaier's claw bound, Spielman's parameter estimates give $\lambda=o(k)$ and hence $\mu\sim k^2/n$ by \eqref{basic}. See \cite[Theorems~6.1.5 and 6.1.7]{wilmes}.

If the claw bound fails, Neumaier's classification gives the Steiner or transversal case, since conference graphs have degree $(n-1)/2$. In the notation of Section~\ref{transfer}, $\alpha=r$ or $r-1$, $\mu=r\alpha$, and the restricted eigenvalues are $s-\alpha$ and $-r$. Since the claw bound fails, $s-\alpha$ exceeds both terms in the maximum in \cite[Eq.~(6.1)]{wilmes}. In particular,
\[
 s-\alpha>\tfrac12 r(r-1)(\mu+1)-1.
\]
Thus $s/r^2\to\infty$ if $r$ grows, and also if $r$ stays bounded since $k=sr\to\infty$. Lemma~\ref{geo:two} supplies the logarithmic dimension estimate in these cases by interpreting the incidence structure. This step explains why mere polynomial-time reconstruction of a geometry would not suffice for the comparison.

\topic{Spielman's estimate.}
In the remaining range, when $k<\varepsilon n^{2/3}$ for a sufficiently small absolute $\varepsilon$, Spielman's refinement estimate \cite{spielman1996faster}, stated explicitly in \cite[Theorem~6.2.2]{wilmes}, gives
\[
                       p=\widetilde O(\sqrt{n/k}).
\]
Here $\lambda<\varepsilon k$ eventually. Since $k\ge\sqrt{n-1}$ this costs at most $\widetilde O(n^{1/4})$ pins. For $k\ge\varepsilon n^{2/3}$ the probability in \eqref{eq:adjacency_probability} is $\Omega(k/n)$, so $O((n/k)\log n)$ pins suffice. The polylogarithmic factor in the first range is absorbed by the gap between $1/4$ and $1/3$. In the second range $n/k=O(n^{1/3})$. Thus the two ranges together give dimension $O(n^{1/3}\log n)$.

\topic{The exponent $9/37$.}
For $k\le n^{19/37}$ use \cite[Lemma~VIII.2]{babai2013faster}. Its degree condition $k\le n^{7/13}/\log n$ holds for large $n$. The lemma gives a set of pins of size
\[
 p=O\!\left(k^{17/3}n^{-8/3}\log^5 n\right)
 = O\!\left(n^{9/37}\log^5 n\right).
\]
For $n^{19/37}<k<\varepsilon n^{2/3}$ Spielman's estimate is at most $\widetilde O(n^{9/37})$. To see where the cutoff comes from, write $k=n^a$ and compare just the powers of $n$. One exponent increases with $a$ and the other decreases. Their intersection is given by
\[
 \frac{17a-8}{3}=\frac{1-a}{2}
 \quad\Longleftrightarrow\quad a=\frac{19}{37},
 \qquad \frac{1-a}{2}=\frac9{37}\quad\text{at this value}.
\]

Finally, for $k\ge\varepsilon n^{2/3}$ with $k=o(n)$, Theorem I.3(c) and Lemma VI.1 of \cite{babai2013faster} give $\lambda=O(\sqrt{k\mu})$ and
\[
 p=O\!\left(\max\{1,\lambda/\mu\}\log^3 n\right)
   =\widetilde O(\sqrt{n/k})=\widetilde O(n^{1/6}).
\]
The hypothesis $\max\{\lambda,\mu\}=\omega(\log n)$ follows from $\mu\sim k^2/n$. The stabilization in these estimates uses ordinary color refinement \cite[Section~II]{babai2013faster}. For a detailed proof of the refinement estimate in the last range see also \cite[Theorem~6.4.1]{wilmes}. This gives the comparison bound $\widetilde O(n^{9/37})$ for dimension.

The faster canonical-form algorithm of \cite[Theorem~I.1]{babai2013faster} uses a group-theoretic step in the sparse range. Its running-time exponent $1/5$ does not by itself give a dimension estimate.

\bibliographystyle{amsplain}
\bibliography{Ref}

\end{document}